\documentclass[fleqn,usenatbib]{mnras}

\usepackage{newtxtext,newtxmath}
\usepackage{float}
\floatstyle{plaintop}
\restylefloat{table}
\usepackage{booktabs}
\usepackage{rotating}
\usepackage{array}
\usepackage{graphicx}
\usepackage{lipsum} % Only for filler text
\usepackage{multirow}
\usepackage{longtable}
\usepackage{mathtools, cuted}
\usepackage{lipsum, color}
\usepackage{amsmath}
\usepackage{lscape}
\usepackage[usenames,dvipsnames,svgnames,table]{xcolor}
\newcolumntype{P}[1]{>{\centering\arraybackslash}p{#1}}
\usepackage{ragged2e}
\usepackage{xcolor}
\usepackage{caption}
\usepackage{fix-cm}

\usepackage[T1]{fontenc}

\DeclareRobustCommand{\VAN}[3]{#2}
\let\VANthebibliography\thebibliography
\def\thebibliography{\DeclareRobustCommand{\VAN}[3]{##3}\VANthebibliography}

\title[Dwarf Galaxy Evolution in the IGIMF theory]{Stellar Mass-to-Light Ratios and Remnant Content of Dwarf Galaxies under the Integrated Galactic IMF Theory}
\author[M. A. Moradhaseli et al.]{
Mohammad Ali Moradhaseli,$^{1}$
Akram Hasani Zonoozi,$^{1,2}$\thanks{E-mail: md.moradhaseli@iasbs.ac.ir}
Hosein Haghi$^{1,2,3,4}$
and Pavel Kroupa$^{2,5}$
\\
$^{1}$Department of Physics, Institute for Advanced Studies in Basic Sciences (IASBS), PO Box 11365-9161, Zanjan, Iran\\
$^{2}$Helmholtz-Institut fur Strahlen-und Kernphysik (HISKP), Universitat Bonn, Nussallee 14-16, D-53115 Bonn, Germany\\
$^{3}$School of Astronomy, Institute for Research in Fundamental Sciences (IPM), PO Box 19395-5531, Tehran, Iran\\
$^{4}$Center for International Scientific Studies \& Collaboration (CISSC), Ministry of Science, Research and Technology of Iran, PO Box 1314983655, Tehran, Iran\\
$^{5}$Charles University in Prague, Faculty of Mathematics and Physics, Astronomical Institute, V Holešovickách 2, CZ-180 00 Praha 8, Czech Republic\\
}

\date{Accepted XXX. Received YYY; in original form ZZZ}

\pubyear{2015}
\begin{document}
\label{firstpage}
\pagerange{\pageref{firstpage}--\pageref{lastpage}}
\maketitle

% Abstract of the paper
\begin{abstract}
\justifying

We investigate the impact of the initial mass function (IMF) on the stellar-population mass-to-light ratio in the $X=B$, $V$, $R$, $I$, and $K$ photometric bands ($M_{\rm pop}/L_{\rm x}$), where $M_{\rm pop}=M_\star+M_{\rm rem}$ is the present-day mass in living stars and stellar remnants, and on the remnant content of dwarf galaxies (DGs) within the framework of the integrated galactic initial mass function (IGIMF) theory. Using stellar population synthesis (SPS) modelling, we generate more than one thousand synthetic DGs assuming both a canonical IMF and the IGIMF, spanning wide ranges of age, metallicity, star-formation timescale ($T_{\rm SF}$), and total stellar mass ($M_{\rm tot} = \int_{0}^{T_{\rm SF}} \mathrm{SFR}(t)dt$, where SFR is the star-formation rate). Comparison with observed DGs quantifies how galaxy-wide IMF (gwIMF) variability affects optical colors and $M_{\rm pop}/L_{\rm x}$. IGIMF models predict systematically higher $M_{\rm pop}/L_{\rm x}$ in massive DGs ($M_{\rm tot} > 10^8 M_\odot$) with short star-formation timescales, driven by the top-heavy gwIMF at high SFRs, which enhances the production of stellar remnants (white dwarfs, neutron stars, and black holes). In extreme cases, remnants contribute more than 80 per cent of $M_{\rm pop}$, implying additional baryonic mass not captured by fixed-IMF photometric estimates. Although $M_{\rm pop}/L_{\rm x}$ correlates with optical color, IGIMF models yield a steeper and more dispersed $M_{\rm pop}/L_{\rm x}$–colour relation than the canonical IMF, indicating that galaxies with similar colors can host different star-formation histories and gwIMFs, making single-band photometry insufficient for precise $M_{\rm pop}$ estimates. IMF variability is therefore essential for modelling DGs and may help explain elevated Newtonian dynamical mass-to-light ratios in tidal systems. We also provide updated $M_{\rm pop}/L_{\rm x}$–color calibrations for future surveys.

\end{abstract}

% Select between one and six entries from the list of approved keywords.
% Don't make up new ones.

%%%%%%%%%%%%%%%%%%%%%%%%%%%%%%%%%%%%%%%%%%%%%%%%%%
%\textcolor{ForestGreen}{}
%%%%%%%%%%%%%%%%% BODY OF PAPER %%%%%%%%%%%%%%%%%%
\section{Introduction}\label{sec:intro}

Dwarf galaxies (DGs) are the smallest and most numerous galaxies in the Universe, playing an important role in understanding cosmic structure and galaxy evolution. With $M_{\rm pop}$ values between $10^7$ and $10^9$ $M_{\odot}$ and luminosities far below that of the Milky Way, DGs provide valuable laboratories for studying star formation and feedback in low-metallicity, nearly pristine environments \citep{mateo1998dwarf, dunn2010evolution}. Their simplicity compared to giant spirals makes them ideal for probing fundamental processes in galaxy evolution.

DGs are generally defined by low luminosity, though the precise threshold varies: galaxies fainter than absolute magnitude $M_{\rm V} = -18$ or $M_{\rm B} = -16$ mag in the photometric $V-$ and $B-$band, respectively, are commonly classified as dwarfs \citep{tammann1980cosmology}, with typical ranges of $ -14 \le M_{\rm B} \le -10$ mag \citep{sabatini2003dwarf}. The most luminous dwarfs approach $M_{\rm B} = -18$ mag, overlapping with the faintest giants \citep{kormendy1985families, gallagher1986ubv}.

Among DG types, dwarf irregulars (dIs) have total $M_{\rm pop}$ values of $ 10^7-10^9 M_{\odot}$ \citep{lin1994star}, while dwarf ellipticals (dEs) are typically fainter than $ M_{\rm V} = -17$ mag with $M_{\rm pop}$ below $ 10^9 M_{\odot}$ \citep{grebel2001star}. The least massive systems, dwarf spheroidals (dSphs) and ultra-faint dwarfs (UFDs), exhibit very high $M_{\rm dyn, N}/L_{\rm X}$ ratios, up to a few $100$ $M_{\odot}/L_{\odot}$, where $M_{\rm dyn, N}$ is the dynamical mass based on their velocity dispersions and assuming they are virialised in Newtonian gravitation. Although often attributed to dominant dark matter content, alternative explanations such as tidal heating, disruption (e.g., \citealt{kuhn1989dwarf, kroupa1997dwarf}), or modified gravity models (e.g., \citealt{milgrom1983modification, mcgaugh2010local}) have also been proposed.

DGs are thought to form through two main channels. In the first, they originate in primordial DM halos that arose from early-universe density fluctuations and later merged hierarchically into larger systems \citep{peebles1993principles, peacock1999cosmological, coleman2004shell}. In the second, they emerge from tidal debris during interactions or mergers of massive spirals, forming tidal dwarf galaxies (TDGs) \citep{mirabel1992genesis, duc2000formation, braine2000formation}. Since galaxy encounters were more frequent at high redshift, TDG formation was likely common in the early universe. Simulations suggest such systems can survive for several hundred Myr and evolve into present-day dSphs \citep{kroupa1997dwarf, kroupa1998dynamical, metz2007dwarf, kroupa2015galaxies}.

%, or through large-scale Jeans instabilities that collapse into self-bound objects

Massive condensations in tidal tails form either via local gravitational instabilities in gas-rich regions, producing several low-mass TDGs or massive star clusters \citep{elmegreen1993interaction, kroupa1998dynamical, bournaud2010tidal}. Typically more massive TDGs ($\approx 10^8 - 10^9 M_{\odot}$) from near the tips of tidal tails or within gas bridges between interacting galaxies \citep{bournaud2004kinematics, koribalski2004neutral, hancock2009candidate}.

Simulations show that dark matter (DM) does not participate in the formation of TDGs \citep{wetzstein2007dwarf, duc2000formation, bournaud2006tidal}. In both cold and warm dark matter scenarios \citep{navarro1996structure, bullock2001angular}, DM forms extended spheroidal halos around galaxies, well beyond their stellar disks, leaving TDGs embedded within and sometimes not bound to these halos. The escape velocity of TDGs with only a few to a few-tens of km.s$^{-1}$ is far lower than the typical $\approx$200 km.s$^{-1}$ DM particle velocity in MW-scale halos \citep{moore1999survival}, preventing DM from being retained \citep{bournaud2010tidal, haslbauer2019galaxies}.

TDGs are thus expected to be DM-free, implying that their Newtonian-dynamical mass ($M_{\rm dyn, N}$) should match their visible mass. However, observations reveal discrepancies: the three massive TDGs in the collisional ring of NGC~5291 show higher dynamical than visible masses \citep{bournaud2007missing}. Spectroscopic studies of ionized and neutral gas confirm that these are rotating, self-gravitating systems \citep{bournaud2004kinematics, bournaud2007missing}. Their dynamical-to-visible mass ratios, typically 2–3, are much lower than the $\approx$10 seen in classical DGs but still suggest additional unseen matter. Possible explanations include hidden molecular gas \citep{pfenniger1993dark}, modified gravity \citep{gentile2007tidal}. %, or dark disks in progenitor galaxies \citep{read2008thin, purcell2009dark}.

An alternative explanation for the mass discrepancy in TDGs is a higher-than-expected $M_{\rm pop}/L_{\rm X}$ ratio compared to predictions from simple stellar population (SSP) models, which estimate stellar mass and remnant contributions from the integrated galaxy light.  An important element of SPS models is the stellar initial mass function, sIMF, describing the stellar mass distribution at birth in a molecular cloud clump; i.e., an embedded cluster \citep{Kroupa2026, gjergo2026massive, jerabkova2025cosmic}. Various sIMFs such as Salpeter \citep{salpeter1955luminosity}, Kroupa \citep{kroupa2001variation}, and depending on the physical conditions \citep{marks2012evidence, gjergo2026massive} have been proposed and widely tested \citep{bell2003optical, portinari2004mass, zibetti2009resolved, dabringhausen2009top, into2013new, zonoozi2016possible}. Observations indicate that the galaxy-wide IMF (gwIMF) is not universal but varies with environment \citep{hoversten2008evidence, gunawardhana2011galaxy, weidner2013galaxy, yan2021downsizing}. Starburst systems show a top-heavy gwIMF \citep{hoversten2008evidence, gunawardhana2011galaxy}, whereas low-surface-brightness galaxies tend to be top-light \citep{ubeda2007young, lee2009comparison, watts2018star}.

To link the gwIMF to galaxy-scale properties, \citet{kroupa2003galactic} proposed the integrated galactic initial mass function (IGIMF), which depends on SFR and metallicity. Since all stars form in embedded clusters \citep{kroupa1995inverse, kroupa1995dynamical, lada2003embedded, megeath2015spitzer}, the IGIMF represents the sum of cluster sIMFs. SPS studies based on this approach reproduce observations well \citep{weidner2013galaxy, jevrabkova2018impact, zonoozi2019milky}, including the high $M_{\rm pop}/L_{\rm X}$ ratios in ultra-compact dwarf galaxies (UCDs) \citep{mahani2021ultracompact}.  The goal of this study is to test whether the IGIMF framework can also explain the elevated $M_{\rm dyn, N}/L_{\rm X}$ ratios observed in DGs. 

The primary goal of this work is to investigate how variations in the galaxy-wide initial mass function (gwIMF), as described by the IGIMF theory, influence the
remnant content and thus the stellar $M_{\rm pop}/L_{\rm X}$ ratios of dwarf galaxies. By constructing a large grid of stellar population synthesis models, we aim to quantify how these gwIMF variations affect observable properties such as colors and luminosities, and to assess their impact on the inferred stellar masses. In particular, we explore whether the inclusion of a variable gwIMF and the resulting enhanced remnant population can help explain the elevated $M_{\rm dyn, N}/L_{\rm X}$ ratios often inferred for dwarf galaxies, thereby providing a more physically motivated interpretation of their baryonic mass budget.

%%%%%%%%%%%%%%%%%%%%%%%%%%%%%%%%%%%%%%%%%%%

\section{Method}\label{sec:meth}

We employ the stellar population synthesis (SPS) method to study the physical properties of DGs. Modeling both simple stellar populations (SSPs) and composite stellar populations (CSPs) involves several uncertainties, including incomplete isochrones, limitations of stellar libraries, and uncertainties in late evolutionary phases such as the supergiant and asymptotic giant branch (AGB) stages, which strongly affect integrated spectra \citep{charlot1996uncertainties, sukyoung2003uncertainties}. 

A major source of uncertainty stems from the choice of the sIMF or gwIMF. Different versions, especially those that are top-heavy, can significantly alter the mass distribution and the proportion of stellar remnants (white dwarfs [WDs], neutron stars [NSs], and black holes [BHs]). Since the sIMF determines the mass-distribution of low- and high-mass stars, it plays a crucial role in defining evolutionary timescales of the stellar population, luminosity, and the final stellar mass. The variation of the gwIMF emerging from the sIMF and as formulated in the IGIMF theory (see below) is not arbitrary but is constrained by observed stellar populations and elemental abundance patterns of these \citep{yan2021downsizing, haslbauer2024effect}. 

We use the SPS-VARIMF code \footnote{\url{https://github.com/ahzonoozi/SPS-VARIMF}}, developed to model the spectral and photometric evolution of stellar populations over a wide range of parameters. This code allows us to examine how gwIMF variations influence the spectral energy distribution (SED), total luminosity, stellar mass, and remnant content. It incorporates several sIMF models, including the canIMF, IGIMF, and top-heavy sIMF, enabling a systematic investigation of how environmental factors such as metallicity and gas density affect gwIMF variation and, consequently, galaxy evolution.

To model stellar evolution, we adopt the PAdova TRieste Stellar Evolutionary Code (PARSEC) tracks \citep{bressan2012parsec, chen2015parsec}, which cover stellar masses from $0.09 - 350 M_{\odot}$ and metallicities between $Z=0.0001$ and $Z=0.04$. The masses of stellar remnants are calculated following \citet{spera2015mass}, where lower metallicities produce more massive BHs due to weaker stellar winds, resulting in higher $M_{\rm pop}/L_{\rm X}$ ratios in metal-poor galaxies.

The spectral synthesis employs the Basel library, which provides theoretical stellar spectra for a wide range of metallicities ($Z=0.0001 - 0.04$), temperatures ($3000 - 50000$ K), and surface gravities ($\rm log_{10}~g(cms^{-2}) = 0-5$). It includes spectra for main-sequence stars, giants, and WDs, ensuring realistic SED modeling across stellar populations.  

To compute the SED of a stellar population at any given time, the SPS-VARIMF code constructs SSPs which are idealized systems formed in a single burst with the same age and metallicity and integrates the stellar spectra weighted by the gwIMF and evolutionary tracks to obtain their SEDs: 

%%%%%%%%%%%%%%%%%%%%%%%%%%%%%%%%%%%%%%%%%%%%%%%%%%%%%%%  equation 1
\begin{equation}\label{eq1}
    F_{\rm SSP}(\lambda:t, Z)=\int_{m_{\rm low}}^{m_{\rm up}}f_\star[\lambda: T_{\rm eff}(m,Z,t), g(m,Z,t), Z]~\xi_{gw}(m)dm,
\end{equation}
%%%%%%%%%%%%%%%%%%%%%%%%%%%%%%%%%%%%%%%%%%%%%%%%%%%%%
where, $F_{\rm SSP}$ represents the SSP spectrum, and $f_{\star}$ is the stellar spectrum, determined by the star's mass, $m$, effective temperature ($T_{\rm eff}$), surface gravity ($g$), and metallicity ($Z$). The $\xi_{gw}(m)$ describes the galaxy-wide stellar mass distribution, with integration performed over the mass range from $m_{\rm low}$ = 0.08 $M_\odot$ to $m_{\rm up} = 150$ $M_\odot$. These SSPs are then integrated over a range of ages, metallicities, and star formation histories (SFHs) to construct CSPs, which more accurately reflect the  populations found in real galaxies.
%%%%%%%%%%%%%%%%%%%%%%%%%%%%%%%%%%%%%%%%%%%%%%%%%%%%%%% equation 
\begin{equation}\label{eq100}
    \begin{split}
              F_{\rm CSP}  (t)=\int_0^t  SFR(t-t^{\prime})~   F_{\rm SSP}(t^{\prime},Z(t^{\prime}))~\times~e^{-\tau_{\rm d}(t^{\prime})}~dt^{\prime},
    \end{split}
\end{equation} 
Here, the time-dependent dust attenuation is expressed as $e^{-\tau_{\rm d}(t^{\prime})}$, where $\tau_{\rm d}(t^{\prime})$ represents the effective dust optical depth \citep{zonoozi2025stellar}. 
In the SPS-VARIMF code, the stellar metallicity can either remain constant or evolve through self-enrichment from stellar winds and supernovae. In the present work, however, we do not model chemical evolution self-consistently; instead, a fixed stellar metallicity is adopted.
%The stellar metallicity may remain constant or evolve through self-enrichment from stellar winds and supernovae. 
Although galaxies' SFHs can be complex, simplified models are often used.  
%This chemical evolution is modeled assuming a closed-box system, where metals accumulate as stars return enriched material to the interstellar medium.
Here, we adopt a constant $\rm SFR$ \citep{Kroupa2020}, $\rm SFR_0$, and explore different $T_{\rm SF}$ values, which strongly affect stellar population evolution. The total stellar mass of all stars born is then given by:
%%%%%%%%%%%%%%%%%%%%%%%%%%%%%%%%%%%%%%%%%%%%%%%%%%%%%%% equation 
\begin{equation}
M_{\rm tot} = \int_{0}^{T_{\rm SF}} SFR(t) \, dt=SFR_0.T_{\rm SF}. \label{eq101} \\
\end{equation}

Although dwarf galaxies are known to exhibit bursty and intermittent star formation histories, observational reconstructions indicate that, when averaged over Gyr timescales, the star formation rate remains approximately constant for many systems \citep{Kroupa2020, Massana2022, Yang2024, Gallart2024, Ratcliffe2026}. We therefore adopt a constant SFR as an effective, time-averaged approximation.

Our models additionally include free parameters for the onset, duration, and truncation of star formation, allowing us to capture a wide range of evolutionary scenarios. In particular, assuming a short star formation duration (e.g., $\approx$10 Myr) effectively corresponds to a burst-like episode, consistent with the typical timescales of star formation events in dwarf galaxies.

Within the IGIMF framework, such bursty episodes would lead to temporarily elevated SFRs and more top-heavy gwIMFs, enhancing the formation of massive stars and increasing the number of stellar remnants. Therefore, the constant SFR assumption is expected to provide a conservative estimate of the remnant contribution and the resulting mass-to-light ratios.

%%%%%%%%%%%%%%%%%%%%%%%%%%%%%%%%%%%%%%%%%%%%%%%%%

%%%%%%%%%%%%%%%%%%%%%%%%%%%%%%%%%%%%%%%%%%%%%%%%%%%     Initial mass function
  \subsection{Stellar IMF} \label{subsec:IMF}

The sIMF determines the initial mass distribution of the stars that form within an embedded  cluster. Variations in the sIMF, influenced by the density of the molecular cloud clump that forms the embedded cluster and metallicity, lead to distinct evolutionary outcomes. Here, we review the different sIMF formulations adopted in this study.

%%%%%%%%%%%%%%%%%%%%%%%%%%%%%%%%%%%%%%%%%%%%%%%%%%%   Canonical IMF
  \subsubsection{CanIMF} \label{subsec:CanIMF}

The invariant canIMF, commonly represented by the Kroupa formulation \citep{kroupa2001variation, kroupa2002initial}, is a two-segment power law: it follows a Salpeter-like slope for $m > 0.5~M_{\odot}$ and a flatter slope at lower masses.
%%%%%%%%%%%%%%%%%%%%%%%%%%%%%%%%%%%%%%%%%%%%%%%%%%%%  equation 
\begin{equation}\label{eq3a}
		 \xi_{\rm can}(m) = \left\{ \begin{array}{rcl}
K_1 ~~ m^{-1.3},  & ~~~0.08\le m/M_\odot <0.5,
\\ K_2~~ m^{-2.3},  &~~~ 0.50\le m/M_\odot <150, 
\end{array}\right.
\end{equation} 
%%%%%%%%%%%%%%%%%%%%%%%%%%%%%%%%%%%%%%%%%%%%%%%%%%%%
where $\xi_{\rm can}(m)$ represents the number of stars per unit stellar mass interval and $ K_1$ and $K_2$ are normalization factors ensuring continuity. Here $\xi_{gw}(m)=\xi_{can}(m)$  is invariant.

%%%%%%%%%%%%%%%%%%%%%%%%%%%%%%%%%%%%%%%%%%%%%%%%%%%%%%   IGIMF
  \subsubsection{IGIMF} \label{subsec:IGIMF}

The IGIMF represents the gwIMF obtained by integrating the sIMFs of all embedded clusters formed during a star formation epoch, and depends on the galaxy’s SFR and metallicity \citep{kroupa2003galactic, jevrabkova2018impact}. It is defined as
%%%%%%%%%%%%%%%%%%%%%%%%%%%%%%%%%%%%%%%%%%%%%%%%%%%%%  
\begin{equation}
\resizebox{\columnwidth}{!}{$
  \xi_{\rm IGIMF}(m,SFR,Z) = 
  \int_0^{\infty} \xi_\star(m,M_{\rm ecl},Z)
  \xi_{\rm ecl}(M_{\rm ecl},{SFR}) d M_{\rm ecl}
$},
\end{equation}%
%%%%%%%%%%%%%%%%%%%%%%%%%%%%%%%%%%%%%%%%%%%%%%%%%%%%%
where $\xi_\star$ is the sIMF, which describes the mass distribution of individual stars in a cluster, $\xi_{\rm ecl}$ is the embedded cluster mass function (ECMF), and $M_{\rm ecl}$ is the embedded cluster mass in stars. Here $\xi_{gw}(m)$ is $\xi_{IGIMF}(m)$.
It is assumed that all stars form in embedded clusters \citep{kroupa1995inverse, kroupa1995dynamical, lada2003embedded}.
The sIMF within each embedded cluster follows a  distribution function depending on the clump's density, $\rho_{\rm cl}$, and metallicity \citep{gjergo2026massive}.
%%%%%%%%%%%%%%%%%%%%%%%%%%%%%%%%%%%%%%%%%%%%%%%%%%%%  equation 
\begin{equation}\label{eq3}
		\xi_{\star}(m,M_{\rm ecl},Z) = \left\{ \begin{array}{rcl}
2K m^{-\alpha_1},  & 0.08\le m/M_\odot <0.50,~~~~~~~~~~~~ 
\\K m^{-\alpha_2}, ~ & 0.50\le m/M_\odot <1.00, ~~~~~~~~~~~~
\\K m^{-\alpha_3}, ~ &  1.00\le m/M_\odot <m_{\rm max}(M_{\rm ecl}).
\end{array}\right.
\end{equation} 
%%%%%%%%%%%%%%%%%%%%%%%%%%%%%%%%%%%%%%%%%%%%%%%%%%%% 
%the high-mass slope $\alpha_3$ is given by:
The slope of sIMF for low- and intermediate-mass stars depends on metallicity and is determined empirically by \cite{yan2020chemical} as: 
%%%%%%%%%%%%%%%%%%%%%%%%%%%%%%%%%%%%%%%%%%%%%%%%%%%%  equation 
\begin{equation} \label{eq4}
\begin{array}{rcl}
%\begin{array}{rcl}
\alpha_1 = 1.3+ c_1 (Z-Z_{\rm MW}),
\\\alpha_2 = 2.3+ c_1 (Z-Z_{\rm MW}),
\end{array}
\end{equation}  
%%%%%%%%%%%%%%%%%%%%%%%%%%%%%%%%%%%%%%%%%%%%%%%%%%%%
Here, $c_1$ is an empirical coefficient, with a best-fit value of 79.4 \citep{yan2024variation}, and $Z_{\rm MW}$ denotes the metallicity of the Milky Way, representing the mean metal mass fraction of field stars in the solar neighborhood, such that $\log_{10}(Z_{\rm MW}/Z_{\odot}) = -0.10 \pm 0.05$.
%%%%%%%%%%%%%%%%%%%%%%%%%%%%%%%%%%%%%%%%%%

The high-mass end of the sIMF is sensitive to both the density and metallicity of the star-forming environment. Throughout this work, logarithmic metallicity is defined as $[Z]\equiv \log_{10}(Z/Z_\odot)$.
%%%%%%%%%%%%%%%%%%%%%%%%%%%%%%%%%%%%%%%%%%%%%%%%%%%%  Equation 
\begin{align}
\alpha_3 &= 
\begin{cases}
2.3, & x < -0.87, \\
-0.41x + 1.94, & x \geq -0.87,
\end{cases} \label{eq5} \\
x &= -0.14[Z] + 0.99 \log_{10}\left( \frac{\rho_{\rm cl}}{10^6  M_\odot\,\mathrm{pc}^{-3}} \right), \label{eq6}
\end{align}
%%%%%%%%%%%%%%%%%%%%%%%%%%%%%%%%%%%%%%%%%%%%%%%%%%%%  
By assuming a star formation efficiency of  33\% such that the embedded cluster mass in stars is $M_{\rm ecl} = 0.33~M_{\rm cl}$ ($M_{\rm cl}$ is the total mass of the molecular cloud clump) and adopting the empirical relation  
($r_{\rm h}[{\rm pc}] = 0.1 M_{\rm ecl}^{0.13}$) from \cite{marks2012inverse},  $x$ can be expressed as a function of metallicity and $M_{\rm ecl}$ as follows:
%%%%%%%%%%%%%%%%%%%%%%%%%%%%%%%%%%%%%%%%%%%%%%%%%%%%  equation 
\begin{equation}\label{eq7}
		x=-0.14[Z]+0.6 \log_{10}(\frac{M_{\rm ecl}}{10^6 {M_\odot}}) +2.83.
\end{equation} 
%%%%%%%%%%%%%%%%%%%%%%%%%%%%%%%%%%%%%%%%%%%%%%%%%%%%
The normalization constant $K$ and the upper stellar mass limit ($m_{\rm max}$) in Eq. \ref{eq3} are determined by simultaneously solving the integral over the all stars formed in the embedded cluster (Eq \ref{eq9} ) and the relation setting the maximum stellar mass that can form in the cluster (Eq \ref{eq10}), 
%%%%%%%%%%%%%%%%%%%%%%%%%%%%%%%%%%%%%%%%%%%%%%%%%%%%  equation 
\begin{align}
M_{\rm ecl} &= \int_{0.08  M_\odot}^{m_{\rm max}} m \, \xi_\star(m) \, dm, \label{eq9} \\
1 &= \int_{m_{\rm max}}^{150  M_\odot}  \xi_\star(m) \, dm. \label{eq10}
\end{align}
%%%%%%%%%%%%%%%%%%%%%%%%%%%%%%%%%%%%%%%%%%%%%%%%%%%%
Eq. \ref{eq9} enforces mass conservation within the embedded cluster.
Meanwhile, Eq. \ref{eq10} applies the optimal sampling condition \citep{Kroupa2013, schulz2015mass}, ensuring that only one star with the maximum mass forms within each embedded cluster.   That  the  sIMF  is  an  optimally  sampled  distribution  function  is argued  to  follow  from  the  Maximum  Entropy  principle  \citep{Gjergo2026a}.
%%%%%%%%%%%%%%%%%%%%%%%%%%%%%%%%%%%%%%%%%%%%%%%%%%%%  
The ECMF is modeled as a power law:
%%%%%%%%%%%%%%%%%%%%%%%%%%%%%%%%%%%%%%%%%%%%%%%%%%%%  equation 
\begin{equation} \label{eq11}
\xi_{\rm ecl}(M_{\rm ecl}, \text{SFR}) = 
\begin{cases}
0, & M_{\rm ecl} < M^{\min}_{\rm ecl}, \\
 K_{\rm ecl} M_{\rm ecl}^{-\beta}, &M^{\min}_{\rm ecl} \leq M_{\rm ecl} < M^{\max}_{\rm ecl}(\text{SFR}), \\
0, & M_{\rm ecl} \geq M^{\max}_{\rm ecl}(\text{SFR}),
\end{cases}
\end{equation}
%%%%%%%%%%%%%%%%%%%%%%%%%%%%%%%%%%%%%%%%%%%%%%%%%%%
Here, $M^{\min}_{\rm ecl} = 5\,M_{\odot}$ is taken as the lower mass limit for embedded clusters, roughly corresponding to the smallest observed stellar groups \citep{ kroupa2003dynamical, kirk2012variations}. The slope $\beta$ is SFR-dependent \citep{Yan2017}:
%%%%%%%%%%%%%%%%%%%%%%%%%%%%%%%%%%%%%%%%%%%%%%%%%%%  equation 
\begin{equation} \label{eq12}
\beta = -0.106 \log_{10}(\text{SFR}) + 2.
\end{equation}
%%%%%%%%%%%%%%%%%%%%%%%%%%%%%%%%%%%%%%%%%%%%%%%%%%%

The total stellar mass formed in embedded clusters, over a star formation epoch $\delta t = 10 \ {\rm Myr}$ is given by:
%%%%%%%%%%%%%%%%%%%%%%%%%%%%%%%%%%%%%%%%%%%%%%%%%%%  equation
\begin{equation} \label{eq15}
\rm M_{\text{tot},\delta t} = \text{SFR} \cdot \delta t, 
\end{equation}
%%%%%%%%%%%%%%%%%%%%%%%%%%%%%%%%%%%%%%%%%%%%%%%%%%%
where $\rm \delta t = 10 Myr$ is the characteristic lifetime of molecular clouds and the emergence of new embedded star clusters in disk galaxies \citep{egusa2004offsets, egusa2009determining, fukui2010molecular, meidt2015short}. 
This total mass corresponds to the integrated mass of all embedded clusters formed over the time interval $\delta t$,  and is used to determine both   $K_{\rm ecl}$ and $M^{\max}_{\rm ecl}$ by simultaneously solving the following equations:
%%%%%%%%%%%%%%%%%%%%%%%%%%%%%%%%%%%%%%%%%%%%%%%%%%%  equation
\begin{align}
M_{\rm tot,\delta t} &=  \int_{M^{\min}_{\rm ecl}}^{M^{\max}_{\rm ecl}} M_{\rm ecl} \, \xi_{\rm ecl} \, dM_{\rm ecl}, \label{eq13} \\
1 &= \int_{M^{\max}_{\rm ecl}}^{10^9 M_\odot} \xi_{\rm ecl} \, dM_{\rm ecl}. \label{eq14}
\end{align}
%%%%%%%%%%%%%%%%%%%%%%%%%%%%%%%%%%%%%%%%%%%%%%%%%%%  
In Eq. \ref{eq14}, the upper integration limit of $ 10^9\, M_{\odot}$ represents the physically assumed maximum mass for embedded clusters, marking the upper boundary of stellar-dynamical systems of star cluster type \citep{dabringhausen2008star}.

%%%%%%%%%%%%%%%%%%%%%%%%%%%%%%%%%%%%%%%%%%%%%%%%%%%%
%%%%%%%%%%%%%%%%%%%%%%%%%%%%%%%%%%%%%%%%%%%%%%%%%%%  figure 1
\begin{figure}
	% To include a figure from a file named example.*
	% Allowable file formats are eps or ps if compiling using latex
	% or pdf, png, jpg if compiling using pdflatex
	\includegraphics[width=0.85\columnwidth]{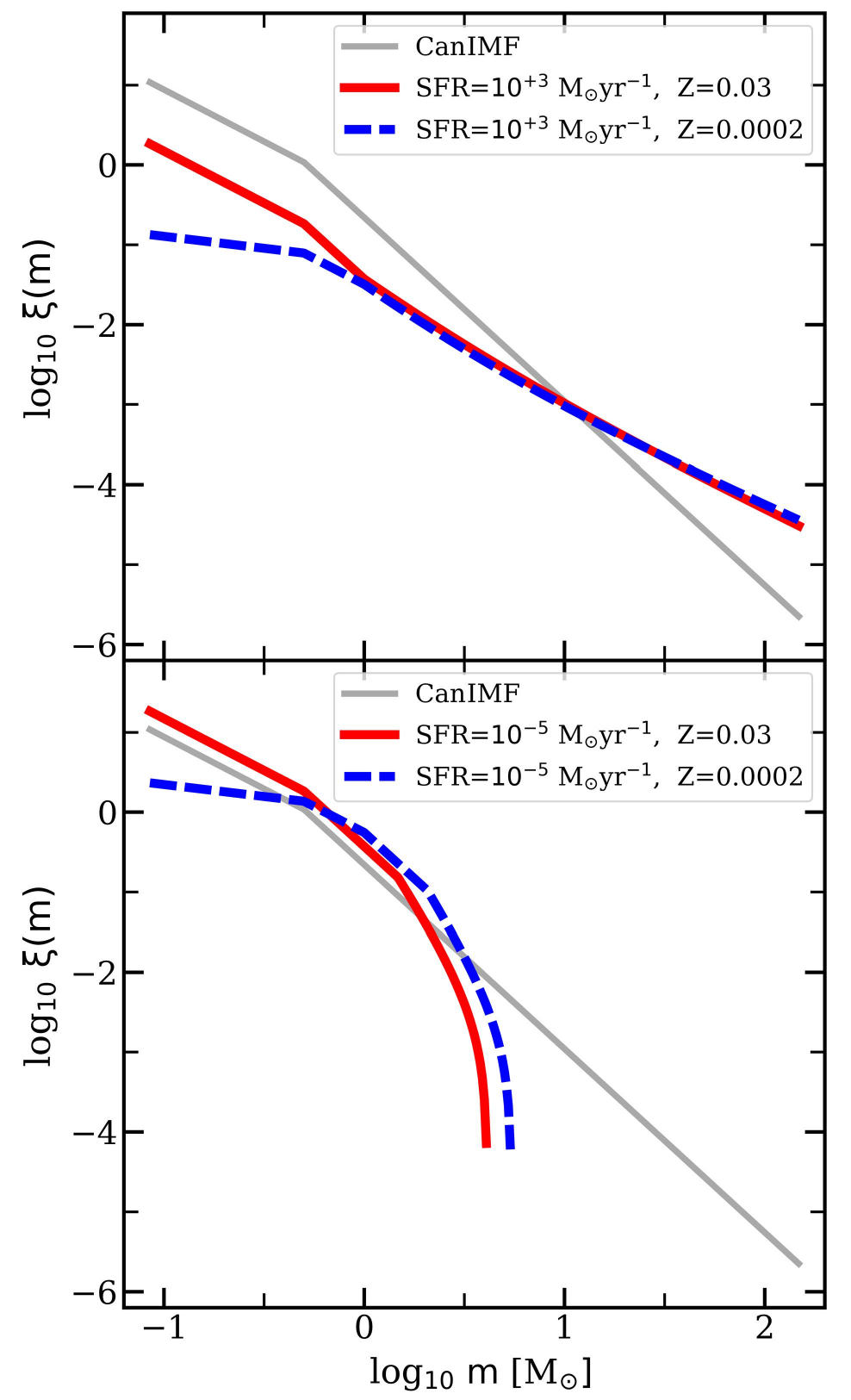}
        \caption{\textbf{Upper panel:} gwIMFs in the IGIMF framework for DG models with $\rm SFR=10^3$~$M_\odot$/yr. The solid red and blue dashed curves correspond to metallicities of $Z = 0.03$ and $0.0002$, respectively.  \textbf{Lower panel:} Same as above, but for $\rm SFR=10^{-5}$~$M_\odot$/yr. In both panels, the thin gray curve shows the canIMF.}
    \label{fig1}
\end{figure}

%%%%%%%%%%%%%%%%%%%%%%%%%%%%%%%%%%%%%%%%%%%%%%%%%%%%   Evolution of M/L
\begin{figure*}
	% To include a figure from a file named example.*
	% Allowable file formats are eps or ps if compiling using latex
	% or pdf, png, jpg if compiling using pdflatex
	\includegraphics[width=0.85\linewidth]{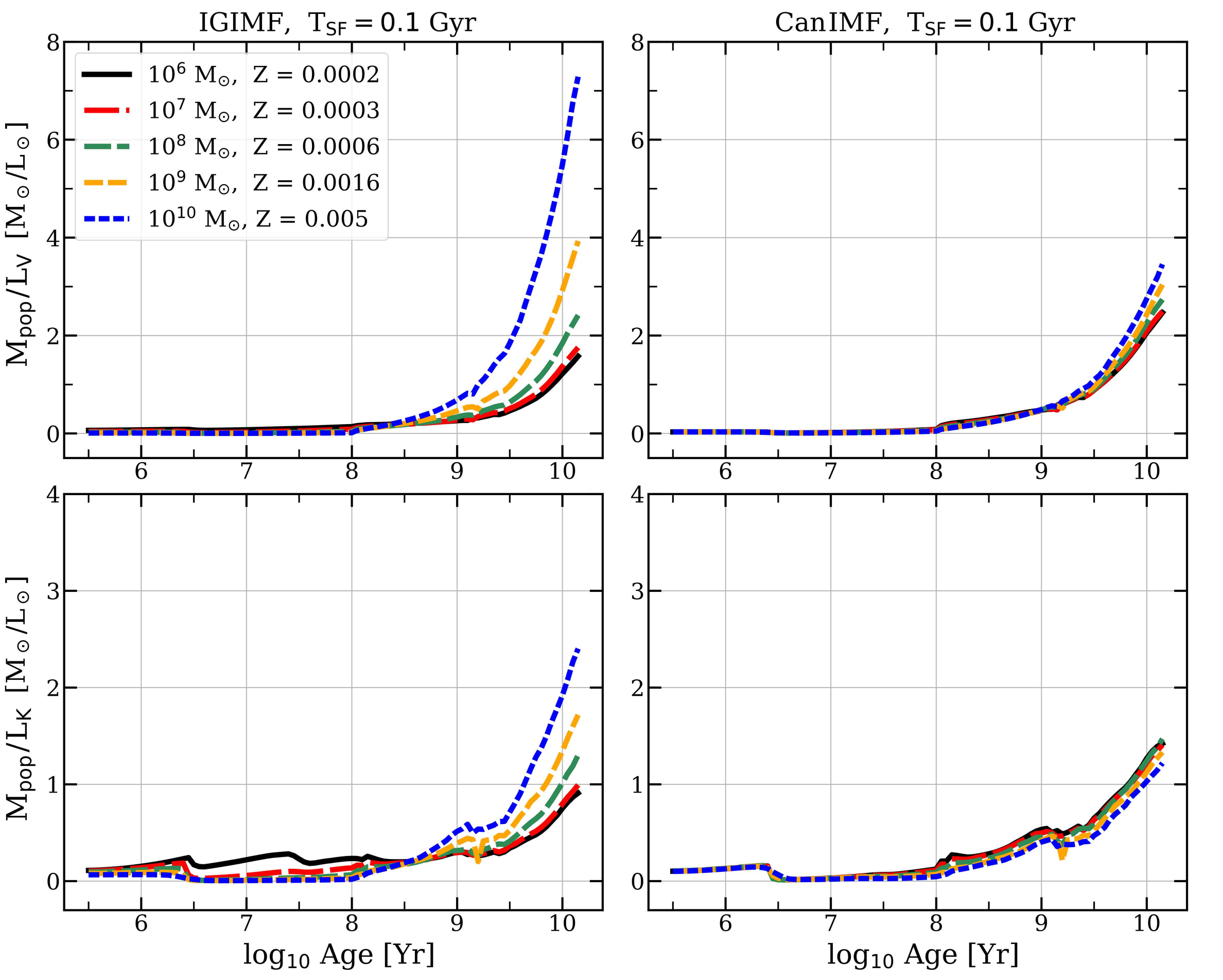}
    \caption{Evolution of $M_{\rm pop}/L_{\rm V}$ and $M_{\rm pop}/L_{\rm K}$ as a function of time for five DGs, modeled using the CanIMF (right panel) and IGIMF (left panel). All galaxies have the same $T_{\rm SF} = 0.1$ Gyr. However, they differ in $M_{\rm tot}$, which ranges from 10$^6$ to 10$^{10}$ $M_\odot$.}
    \label{fig2}
\end{figure*}

%%%%%%%%%%%%%%%%%%%%%%%%%%%%%%%%%%%%%%%%%%%%%%%%%%%%% Figure 3
\begin{figure*}
	% To include a figure from a file named example.*
	% Allowable file formats are eps or ps if compiling using latex
	% or pdf, png, jpg if compiling using pdflatex
	\includegraphics[width=0.85\linewidth]{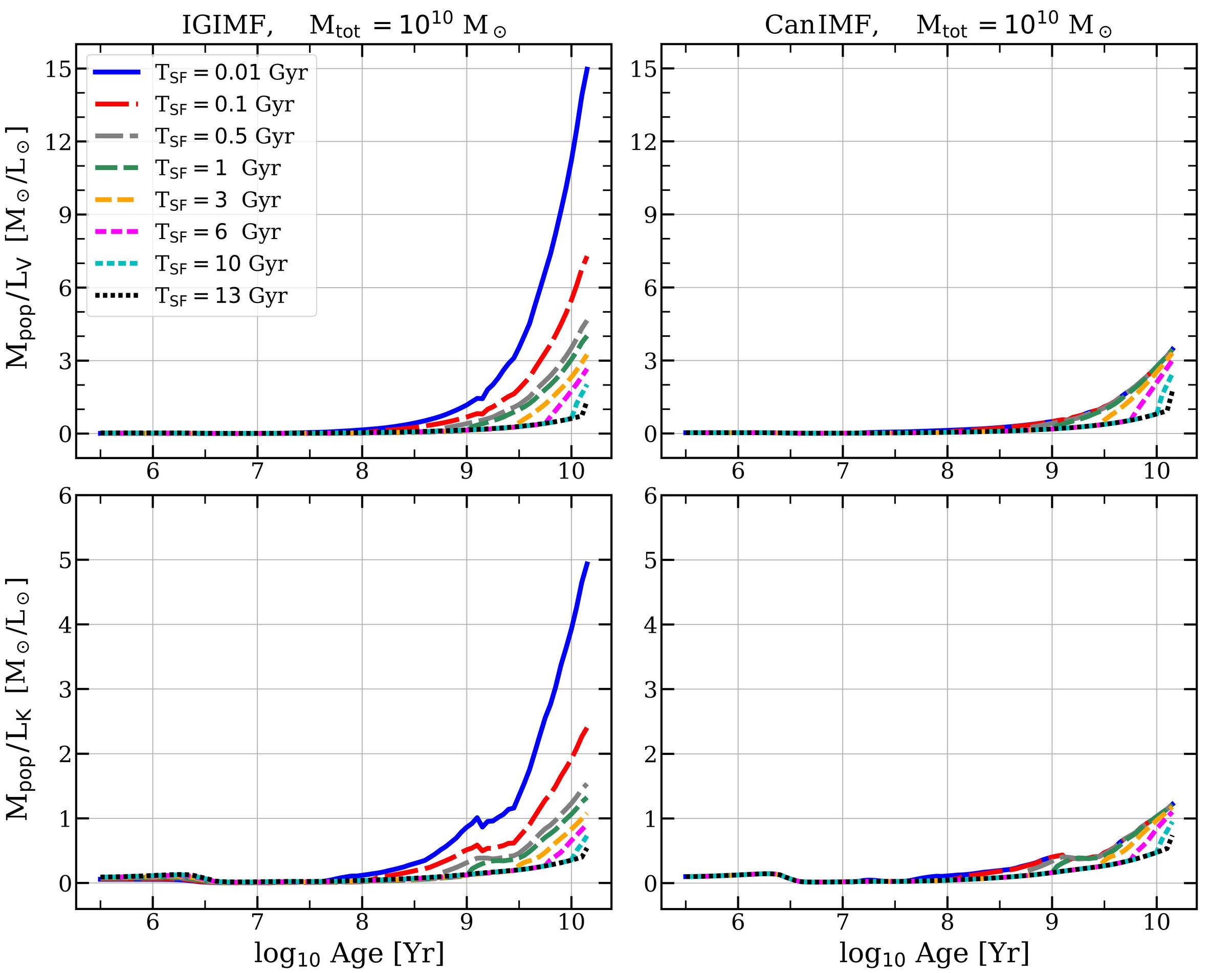}
    \caption{Evolution of $M_{\rm pop}/L_{\rm V}$ (upper panel) and $M_{\rm pop}/L_{\rm K}$ (lower panel) as a function of time for eight DGs (rows 7–14 of Table~\ref{tab2}). All galaxies have the same total mass ($M_{\rm tot} = 10^{10} \, M_\odot$) but differ in $T_{\rm SF}$, ranging from 0.01 to 13 Gyr. Results for the IGIMF and canIMF models are shown in the left and right panels, respectively.}
    \label{fig3}
\end{figure*}

%%%%%%%%%%%%%%%%%%%%%%%%%%%%%%%%%%%%%%%%%%%%%%%%%%%
In Figure \ref{fig1}, we compare IGIMFs of four DG models covering extreme SFRs of $10^{-5}$ and  $10^3$ $M_\odot$/yr and metallicities of 0.0002 and 0.03, computed using the GWIMF package\footnote{\url{https://github.com/ahzonoozi/GWIMF}} \citep{zonoozi2019milky} and contrasted with the canIMF.

As shown in Figure \ref{fig1}, galaxies with very low SFRs ($\ll 1$~$M_\odot$/yr) exhibit a top-light gwIMF in the IGIMF framework, reflecting suppressed high-mass star formation. In these models, the low-metallicity case is bottom-light, producing only a small number of low-mass stars. Conversely, high-SFR ($\gg 1$~$M_\odot$/yr) galaxies display a top-heavy gwIMF. In this regime as well, the gwIMF corresponding to the low-metallicity model remains bottom-light. Further discussion of the variation of the gwIMF as calculated using the IGIMF theory can be found in \citet{jevrabkova2018impact, haslbauer2024effect, zonoozi2025stellar, Gjergo2026a}.

It should be noted that, the IGIMF framework depends on several physical inputs, including the SFR, metallicity, and the properties of embedded star cluster (e.g. cluster mass function and maximum cluster mass). These dependencies introduce systematic uncertainties, as different assumptions may lead to variations in the resulting gwIMF (e.g. \citealt{Haas-Anders2010, gjergo2026massive}). However, modern IGIMF formulations (e.g. \citealt{yan2021downsizing, yan2020chemical}) show that the variation of the gwIMF with SFR and environmental conditions follows well-defined and physically motivated trends. While these uncertainties may affect the quantitative normalization of predicted stellar population properties, they do not alter the fundamental behavior of the IGIMF. Therefore, the main conclusions of this work are robust within the currently accepted range of IGIMF parameter space. A discussion of the IGIMF theory, its relation to observed galaxies and uncertainties is also available in \citet{Kroupa2026}.

%As shown in Figure \ref{fig1}, galaxies with very low SFRs ($\ll 1$~$M_\odot$/yr) show top-light IGIMF (high-mass star formation is suppressed), while low-metallicity models are bottom-light, lacking low-mass stars. Conversely, high-SFR ($\gg 1$~$M_\odot$/yr) galaxies exhibit a top-heavy IGIMF. In these models as well, the IGIMF associated with the low-metallicity model remains bottom-light.
%%%%%%%%%%%%%%%%%%%%%%%%%%%%%%%%%%%%%%%%%%   RESULTS
\section{RESULTS} \label{sec:result}

Using the SPS technique, we build a reference catalog of DG physical properties, including $M_{\rm pop}$, luminosity, color, metallicity, and $M_{\rm pop}/L_{\rm X}$ ratios by simulating 1,135 model galaxies. The models cover $M_{\rm tot}$ values from $10^6-10^{10} M_{\odot}$ and ages from $0.1 - 13$ Gyr, assuming constant SFRs and two gwIMFs (canIMF and IGIMF). $T_{\rm SF}$ span 0.01–13 Gyr, starting at $t=0$. For each model galaxy, the metallicity is fixed using the empirical mass–metallicity relation given by Eq. \ref{eq200} of \citet{ma2016origin} as follows:
%%%%%%%%%%%%%%%%%%%%%%%%%%%%%%%%%%%%%%%%%%%%%%%%%%%%%%%
\begin{equation}\label{eq200}
		\rm log_{10} (\frac{Z_{\star}}{Z_\odot})=0.40[\log_{10}(\frac{M_{\star}}{M_\odot})-10]+0.67 \exp(-0.50~z)-1.04.
\end{equation} 
%%%%%%%%%%%%%%%%%%%%%%%%%%%%%%%%%%%%%%%%%%%%%%%%%%%%%
Since the present study aims to construct stellar population models and $M_{\rm pop}/L_{\rm X}$ calibrations for DGs in the local Universe, the redshift in Eq.~\ref{eq200} is taken to be $z=0$ throughout this work.
To further constrain the model, we assume an integrated star formation efficiency of $F=0.3$, which governs the rate at which gas is converted into stars throughout the galaxy's history.

\subsection{Evolution of the $M_{\rm pop}/L_{\rm X}$ ratios} \label{subsec:result-3}

The gwIMF, particularly its dependence on SFR and metallicity, strongly affects a galaxy’s $M_{\rm pop}/L_{\rm X}$ ratio. Luminosity is dominated by massive, short-lived stars, while low-mass stars and stellar remnants (WDs, NSs, and BHs) contribute mainly to mass, especially in older massive galaxies. In the IGIMF framework, where the gwIMF varies with SFR, these effects become more pronounced \citep{zonoozi2025stellar}.

%Figure \ref{fig2} shows the evolution of $M/L_{\rm V}$ and $M/L_{\rm K}$ for galaxies of $\rm 10^{6}$ to $10^{10}\,M_{\odot}$ with the same $T_{\rm SF}=0.1$ Gyr.

Figure \ref{fig2} shows the evolution of $M_{\rm pop}/L_{\rm V}$ and $M_{\rm pop}/L_{\rm K}$ for galaxies with $M_{\rm tot}$ values ranging from $\rm 10^{6}$ to $10^{10} M_{\odot}$, with the same $T_{\rm SF}=0.1$ Gyr.
Under a canIMF,  $M_{\rm pop}/L_{\rm X}$ evolves similarly across all masses. 
This is because, under such a gwIMF, the total mass or SFR influences the stellar population’s mass and luminosity in such a way that the $M_{\rm pop}/L_{\rm X}$ ratio remains roughly unchanged.
However, with the IGIMF, higher SFRs in massive galaxies yield top-heavier gwIMFs, producing more remnants and higher present-day  $M_{\rm pop}/L_{\rm X}$ ratios (up to $\approx 8 ~ M_\odot/L_\odot$ in V-band, 3 $M_\odot/L_\odot$ in K-band). In contrast, in lower-mass galaxies (with SFR $ \leq 1 M_\odot/{\rm yr}$), the gwIMF becomes top-light (Fig. \ref{fig1}), suppressing the formation of massive stars (an explicit example is provided by DDO154, \citealt{watts2018star}). This leads to fewer remnants and correspondingly lower $M_{\rm pop}/L_{\rm X}$ ratios compared to predictions based on the CanIMF. The present-day properties of these galaxies are listed in Table \ref{tab2}.

Low-mass galaxies, with lower metallicities and weaker K-band luminosities, temporarily exhibit higher $M_{\rm pop}/L_{\rm K}$ ratios during the early star-forming phase (first 100 Myr; see Figure \ref{fig2}). After star formation stops, stellar remnants dominate the $M_{\rm pop}/L_{\rm K}$ evolution, and massive galaxies gradually reach higher $M_{\rm pop}/L_{\rm K}$ values.

%Figure \ref{fig3} shows the evolution of $M/L_{\rm V}$ and $M/L_{\rm K}$ for galaxies of $M_{\rm tot} = 10^{10} M_\odot$ with $T_{\rm SF}$ from 0.01$-$13 Gyr.

Figure \ref{fig3} shows the evolution of $M_{\rm pop}/L_{\rm V}$ and $M_{\rm pop}/L_{\rm K}$ for galaxies with $M_{\rm tot} =$ $10^{10} \, M_\odot$ and $T_{\rm SF}$ ranging from 0.01 to 13 Gyr. Under a canIMF, present-day $M_{\rm pop}/L_{\rm V}$ ratios range from 2$-$4 $ M_\odot/L_\odot$, as shorter $T_{\rm SF}$ produces more WDs. In the IGIMF model, rapid star formation leads to much higher $M_{\rm pop}/L_{\rm X}$ values, reaching up to $\approx$15 $ M_\odot/L_\odot$ in the V-band for $T_{\rm SF} < 0.1$ Gyr.

%%%%%%%%%%%%%%%%%%%%%%%%%%%%%%%%%%%%%%
\subsection{Stellar Remnants and their Influence on $M_{\rm pop}/L_{\rm X}$}\label{subsec:result-1}

\begin{figure*}
	\includegraphics[width=0.75\linewidth]{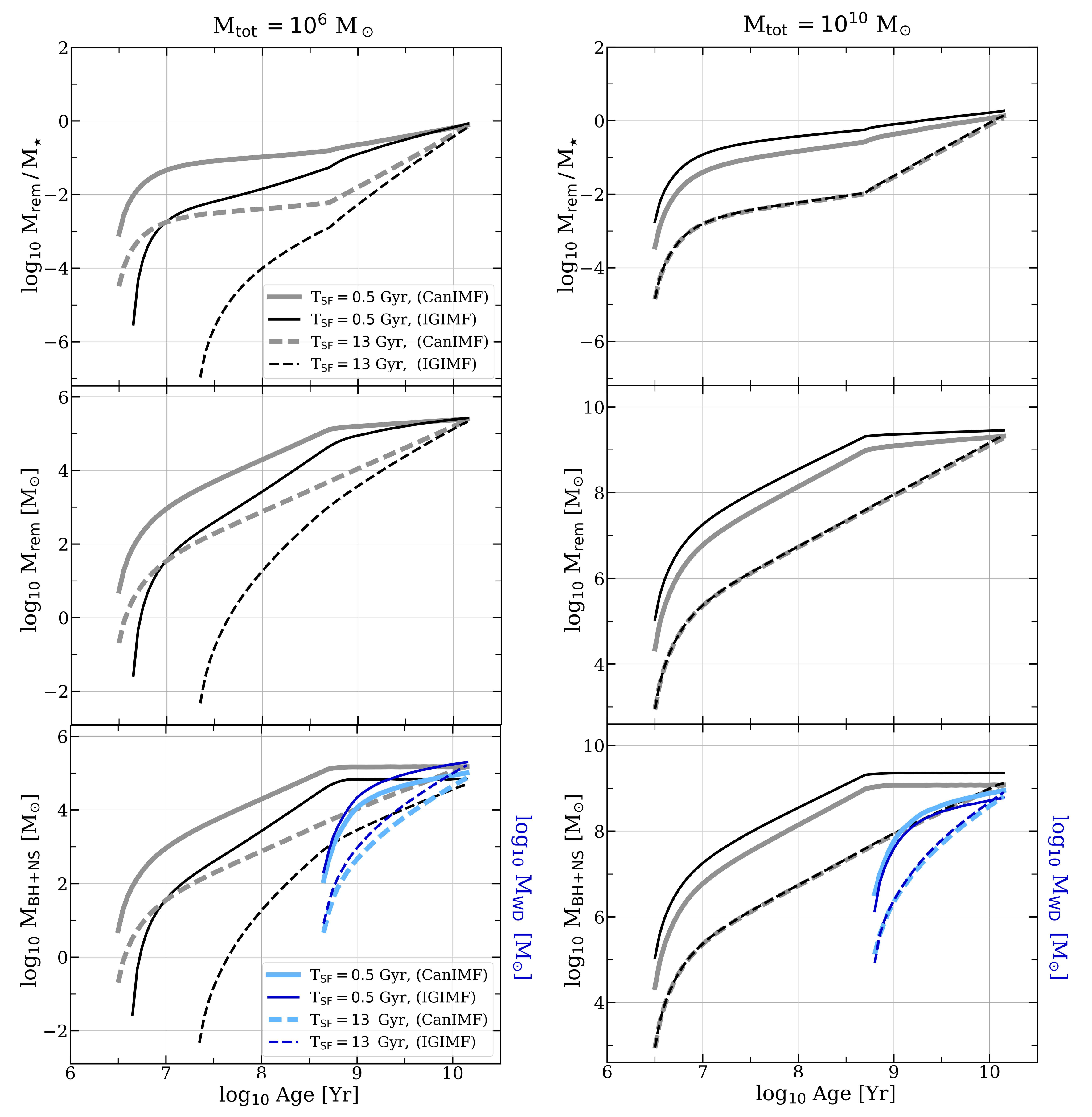}
    \caption{Evolution of $M_{\rm rem}$ over 13 Gyr for DGs modeled with the IGIMF (thin bold lines) and the canIMF (thick faint lines). The left and right panels correspond to $M_{\rm tot}$ values of $10^6$ and $10^{10}$ $M_\odot$, respectively. Solid curves represent a short star-formation episode (0.5~Gyr), while dashed lines indicate extended star formation over 13~Gyr. The upper panels show the evolution of the remnant-to-stellar mass ratio, $M_{\rm rem}/M_{\star}$. The middle panels present the absolute evolution of $M_{\rm rem}$, and the lower panels display the mass evolution of individual compact remnant components, with $M_{\rm BH+NS}$ shown on the left axis and $M_{\rm WD}$ on the right axis.} 
    \label{fig4}
\end{figure*}

Figure~\ref{fig4} illustrates the evolution of stellar remnant mass ($M_{\rm rem}$) over 13 Gyr for four model DGs. The left panel shows results for low-mass DGs ($M_{\rm tot} = 10^6 \, M_{\odot}$) with $T_{\rm SF}$ of 0.5 and 13 Gyr, while the right panel presents the corresponding evolution for massive DGs ($M_{\rm tot} = 10^{10} \, M_{\odot}$). The upper panels compare the evolution of $M_{\rm rem}/M_{\star}$ ratio evolution obtained using the IGIMF and canIMF, the middle panels show the evolution of $M_{\rm rem}$, and the lower panels separate the remnant types BHs + NSs, and WDs.

%The upper panels compare the $M_{\rm rem}$ obtained using the IGIMF and canIMF, and the lower panels separate the remnant types BHs + NSs, and WDs.

In low-mass galaxies, $M_{\rm BH+NS}$ is smaller in the IGIMF model than in the canIMF due to the top-light nature of the IGIMF, which suppresses massive star formation. Conversely, $M_{\rm WD}$ is higher in the IGIMF because it predicts more intermediate-mass stars ($0.5 - 3 \, M_\odot$), leading to a larger WD population. This trend is supported by the bottom panel of Figure\ \ref{fig1}. For massive DGs with $T_{\rm SF}=0.5$ Gyr, $M_{\rm BH+NS}$ is higher in the IGIMF, reflecting its top-heavy character at high SFRs, while $M_{\rm WD}$ is lower since fewer low- and intermediate-mass stars are formed. When $T_{\rm SF}=13$ Gyr, the SFR is modest ($\approx1 ~ M_\odot \mathrm{yr}^{-1}$), causing the IGIMF to resemble the canIMF, and the remnant evolution becomes nearly identical.

In low-mass DGs within the IGIMF framework, remnant formation is delayed by about 4.5 and 22 Myr (for DGs with $T_{\rm SF}$ = 0.5, 13 Gyr, respectively), since low SFRs reduce the maximum stellar mass which has a longer lifetime (see Eqs. \ref{eq9} and \ref{eq13}). In other models, remnants begin forming roughly 3 Myr after star formation starts.

%%%%%%%%%%%%%%%%%%%%%%%%%%%%%%%%%%%%%%%%%%%%%

%%%%%%%%%%%%%%%%%%%%%%%%%%%%%%%%%%%%%%%%%%%%%%%  Figure 4

%\textcolor{ForestGreen}{}
%%%%%%%%%%%%%%%%%%%%%%%%%%%%%%%%%%%%%%%%%%%%%%%%%%%%%
%%%%%%%%%%%%%%%%%%%%%%%%%%%%%%%%%%%%%%%%%%%%%%%%%%%%%%%%%  figure 5
\begin{figure*}
	\includegraphics[width=0.85\linewidth]{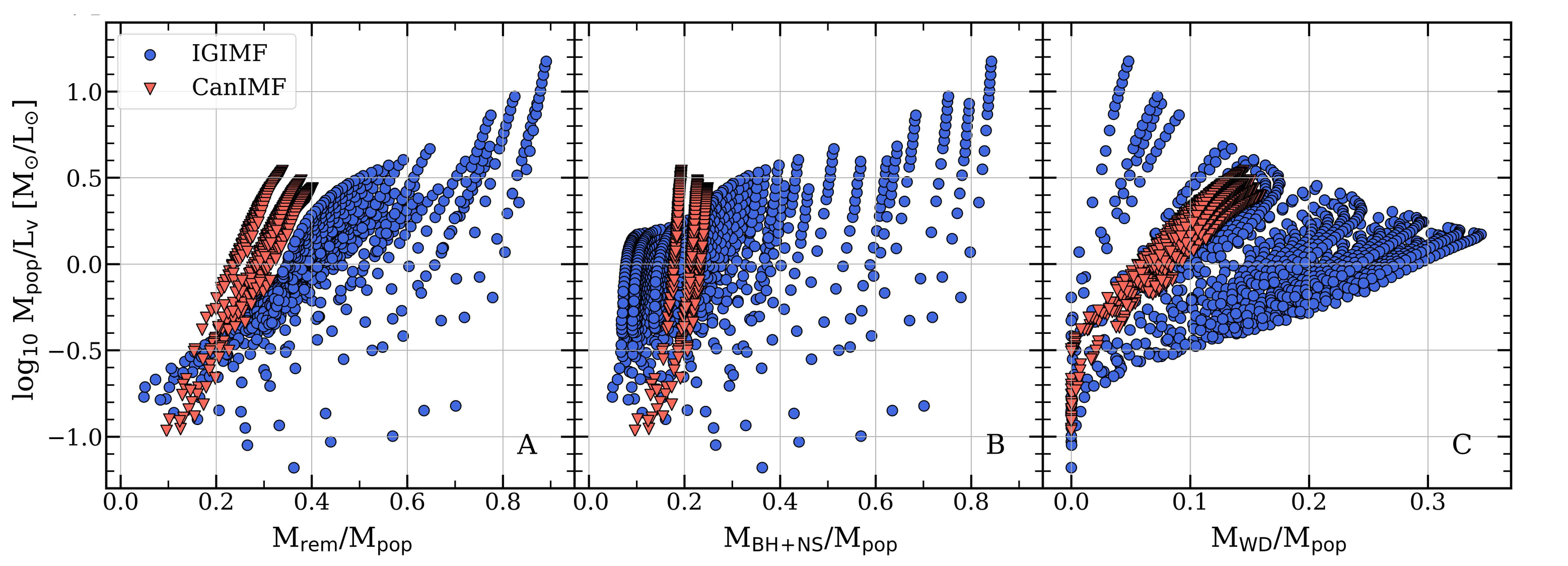}
    \caption{The $M_{\rm pop}/L_{\rm V}$ on a logarithmic scale as a function of $M_{\rm rem}/M_{\rm pop}$ (A), $M_{\rm BH+NS}/M_{\rm pop}$ (B), and $M_{\rm WD}/M_{\rm pop}$ (C)  for 1135 DGs models. Blue circles represent results from applying the IGIMF, while orange triangles correspond to the CanIMF models.}
    \label{fig5}
\end{figure*}

%%%%%%%%%%%%%%%%%%%%%%%%%%%%%%%%%%%%%%%%%%%%%%%%%%%%%%%
%%%%%%%%%%%%%%%%%%%%%%%%%%%%%%%%%%%%%%%%%%%%%%%%%%%%%       

Figure~\ref{fig5} examines the connection between $M_{\rm pop}/L_{\rm V}$ and the contribution of various remnant types to $M_{\rm pop}$. Panel $\rm A$ shows $M_{\rm pop}/L_{\rm V}$ versus the $M_{\rm rem}/M_{\rm pop}$ ratio. Under the IGIMF, the oldest, most massive galaxy (with the age of 13 Gyr, $T_{\rm SF}=0.01$ Gyr) reaches $M_{\rm pop}/L_{\rm V}\approx15$ and $ M_{\rm rem}/M_{\rm pop}=0.89$, with $3.08\times10^9 \ M_\odot$ in BHs+NSs and $ 1.76\times10^8 \ M_\odot$ in WDs. Panels B and C show $M_{\rm pop}/L_{\rm V}$ versus the mass fractions of BHs$+$NSs and WDs, respectively. In canIMF models, $M_{\rm BH+NS}/M_{\rm pop}$ remains nearly constant, suggesting their contribution is insensitive to $M_{\rm tot}$, age, or SFR, whereas $M_{\rm WD}/M_{\rm pop}$ shows a greater variation.

These findings underscore a crucial difference between the CanIMF and IGIMF models: in the CanIMF models, the remnant mass contribution from BHs and NSs is largely constant across different systems, while variations in $M_{\rm pop}/L_{\rm V}$ are mainly governed by the WD population and different metallicities. In contrast, the IGIMF models allow for substantial variation in both components, driven by differences in the star formation history and initial conditions, leading to a broader range of $M_{\rm pop}/L_{\rm V}$ values. 

In summary, the IGIMF framework predicts significantly enhanced stellar remnant fractions compared to the canonical IMF, particularly in systems with high star formation rates and short star formation timescales. This results from the formation of a larger number of massive stars, which evolve into compact remnants such as black holes and neutron stars. As a consequence, a substantial fraction of the total stellar mass can be locked in remnants, contributing to the baryonic mass without adding to the luminosity. This effect has direct implications for the interpretation of mass-to-light ratios and the baryonic mass budget of dwarf galaxies. 

%%%%%%%%%%%%%%%%%%%%%%%%%%%%%%%%%%%%%%%%%%%%%%%%%%% figure 6
\begin{figure*}
	\includegraphics[width=0.85\linewidth]{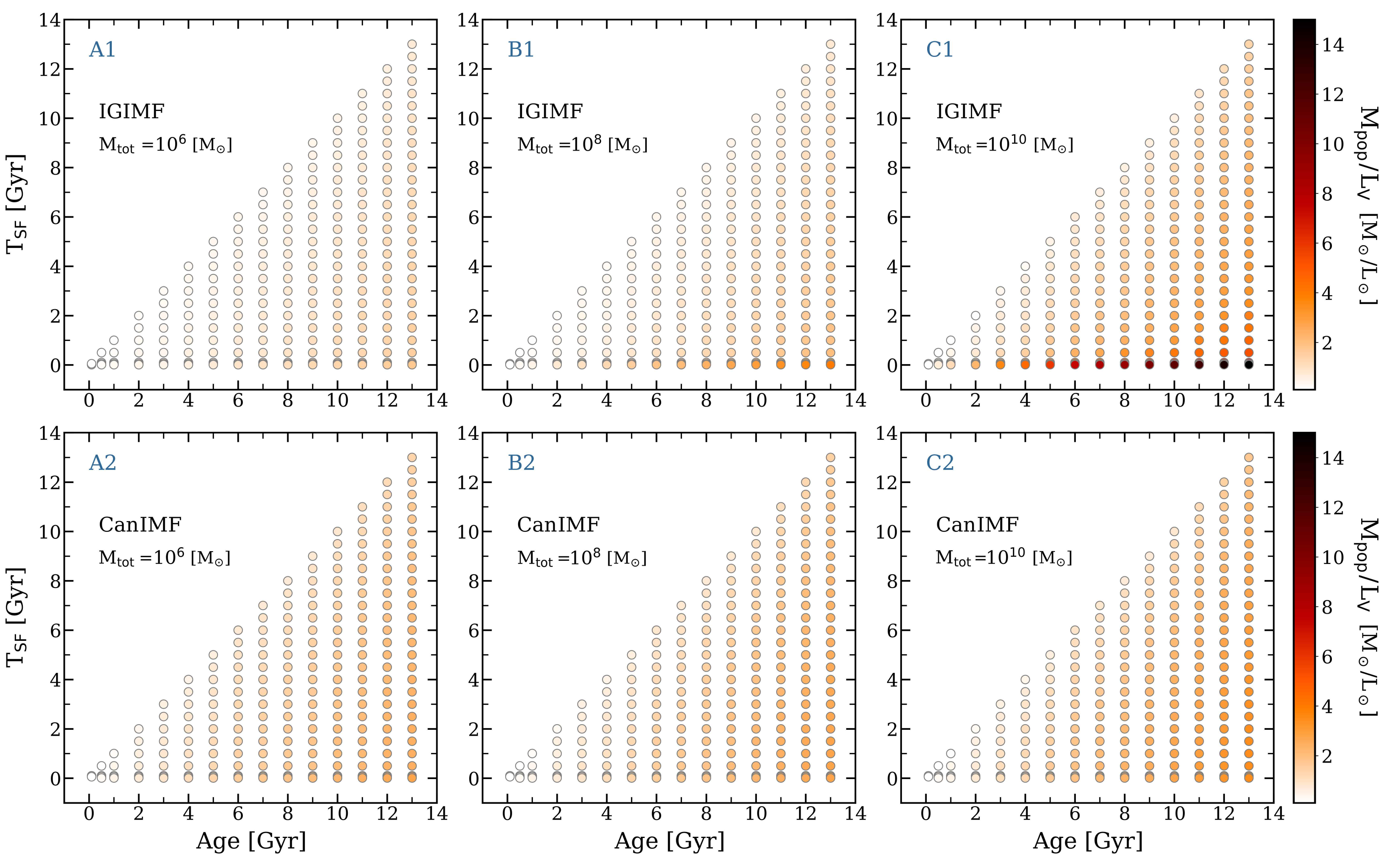}
    \caption{The $M_{\rm pop}/L_{\rm V}$ (color-coded), as a function of galaxy age (x-axis), and $T_{\rm SF}$ (y-axis) for 681 DG models. Results are shown for two different gwIMFs: IGIMF (top panel) and canIMF (bottom panel). The $M_{\rm tot}$ values are $10^6\,M_{\odot}$ (left panel, A), $10^8\,M_{\odot}$ (middle panel, B), and $10^{10}\,M_{\odot}$ (right panel, C).}
    \label{fig6}
\end{figure*}

%%%%%%%%%%%%%%%%%%%%%%%%%%%%%%%%%%%%%%%%%%%%%%%%%%% figure 7
\begin{figure*}
	\includegraphics[width=0.8\linewidth]{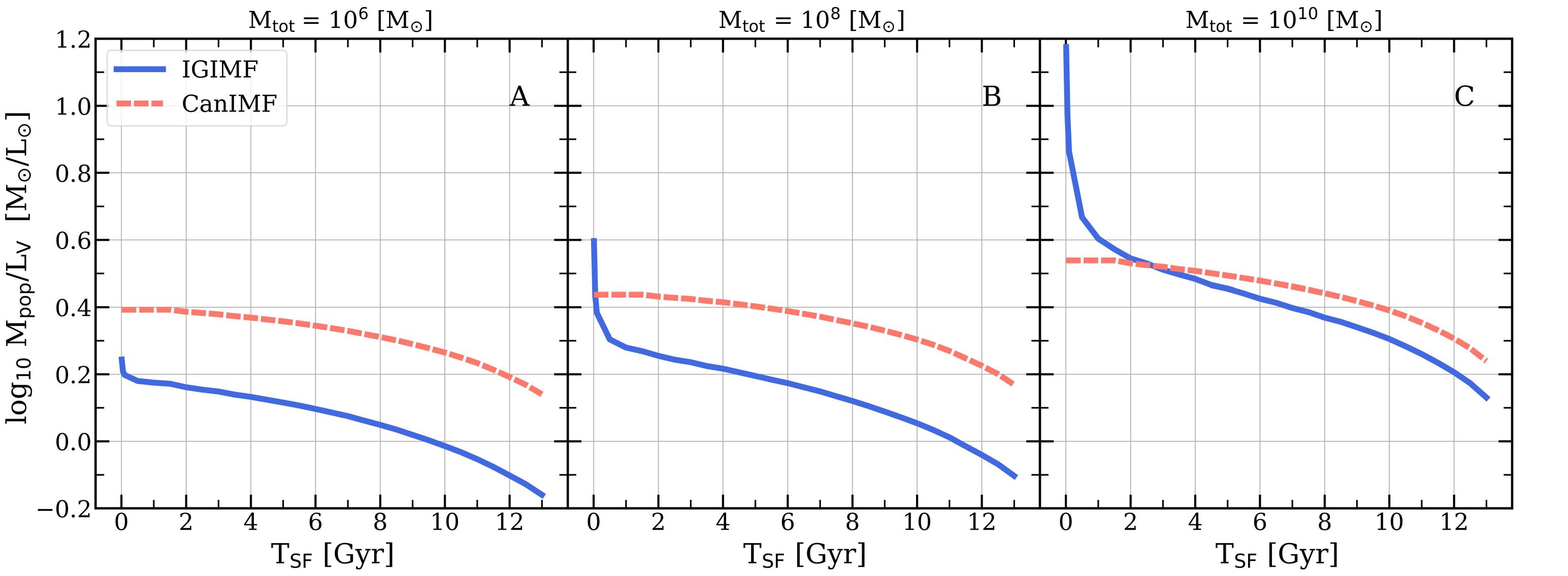}
    \caption{The $M_{\rm pop}/L_{\rm V}$ as a function of $T_{\rm SF}$ for the 13 Gyr old galaxies shown in Figure \ref{fig6}. The blue curves represent results from the IGIMF models, while the orange curves correspond to the CanIMF models.}
    \label{fig7}
\end{figure*}

%%%%%%%%%%%%%%%%%%%%%%%%%%%%%%%%%%%%%%%%%%%%%%%%%%%
%%%%%%%%%%%%%%%%%%%%%%%%%%%%%%%%%%%%%%  Relation between M/L and three parameters

\subsection{ The $M_{\rm pop}/L_{\rm X}$ ratio and galaxy parameters} \label{subsec:result-4}

The $M_{\rm pop}/L_{\rm X}$ ratio---particularly $M_{\rm pop}/L_{\rm V}$---is a fundamental parameter in galaxy evolution studies, linking stellar populations to observable luminosity and influencing $M_{\rm pop}$ estimates. It depends mainly on four physical properties: $T_{\rm SF}$, age, $M_{\rm tot}$, and the adopted gwIMF. In our models, metallicity is derived from mass and is therefore not treated as an independent variable. Figure~\ref{fig6} illustrates how $M_{\rm pop}/L_{\rm V}$ varies with $T_{\rm SF}$, age, mass, and IMF across 681 modeled DGs. In both gwIMF frameworks, $M_{\rm pop}/L_{\rm V}$ rises with increasing age and shorter $T_{\rm SF}$, reflecting the accumulation of long-lived, low-mass stars as galaxies evolve.

The two gwIMF formulations, however, diverge in their mass dependence. Under the IGIMF, $M_{\rm pop}/L_{\rm V}$ increases with galaxy mass because the gwIMF becomes top-heavy at high SFRs, boosting the formation of massive stars and altering the luminosity evolution. In contrast, the CanIMF shows only minor sensitivity to mass, consistent with its invariant stellar mass distribution.  Figure~\ref{fig7} further explores how $M_{\rm pop}/L_{\rm V}$ depends on $T_{\rm SF}$ in 13 Gyr old galaxies of different $M_{\rm tot}$ values. In massive systems with short $T_{\rm SF}$, the IGIMF predicts significantly higher $M_{\rm pop}/L_{\rm V}$ ratios than the CanIMF, demonstrating the combined influence of rapid star formation and IMF variation on stellar population aging and remnant buildup.

Galaxy mass estimates often integrate dynamical methods (based on velocity dispersion or rotation) with SPS modeling. Newtonian-dynamical approaches constrain the total (baryonic + dark) mass, while SPS techniques derive the stellar-population component from luminosity, color, and spectral energy distribution \citep{mateo1998dwarf, bournaud2007missing, bell2003optical, portinari2004mass, zibetti2009resolved, dabringhausen2009top, into2013new, mcgaugh2014color}.

In both $\Lambda$CDM and alternative frameworks such as Modified Newtonian Dynamics (MOND), the $M_{\rm pop}/L_{\rm X}$ ratio plays a crucial role. In the dark matter paradigm, $M_{\rm pop}/L_{\rm X}$ helps isolate the baryonic mass and refine halo models \citep{bell2001stellar, mcgaugh2012baryonic}, whereas in MOND, it directly determines the baryonic gravitational potential \citep{milgrom1983modification,sanders2002modified,famaey2012modified}. In either case, uncertainties in $M_{\rm pop}/L_{\rm X}$ translate into substantial ambiguity in galaxy mass distribution and dynamics.

\begin{figure}
	\includegraphics[width=\columnwidth]{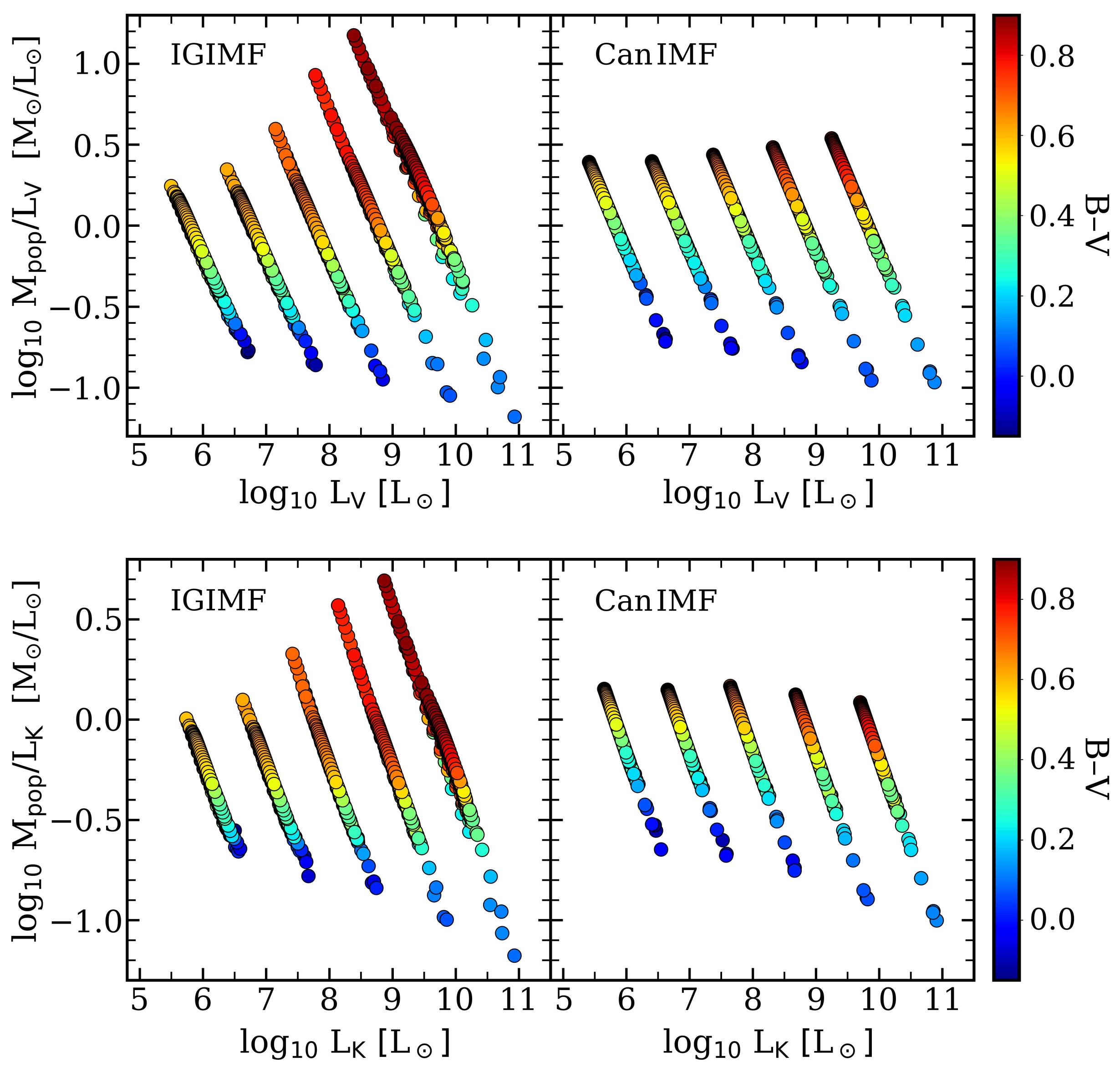}
    \caption{The $M_{\rm pop}/L_{\rm X}$ ratio as a function of luminosity  and $B-V$ color (color-coded) for 1135 models. \textbf{Upper panels:} $V-$band results. \textbf{Lower panels:} $K-$band results. \textbf{Left panels:} IGIMF models. \textbf{Right panels:} canIMF models.}
    \label{fig8}
\end{figure}

Figure~\ref{fig8} presents the predicted $M_{\rm pop}/L_{\rm V}$ and $M_{\rm pop}/L_{\rm K}$ ratios versus absolute luminosity, color-coded by $B-V$, for the calculated galaxies. These relations provide a practical tool for estimating $M_{\rm pop}$ values from observed photometry and serve as diagnostics linking stellar population properties to galaxy dynamics. Extending the model grid to encompass more diverse SFHs, ages, and gwIMF prescriptions would further refine these predictive relations and enhance their observational applicability. However, as emphasized by \citep{Kroupa2026}, any assumed variation of the gwIMF is already strongly constrained by observational data to be essentially as formulated by the IGIMF theory. 

%%%%%%%%%%%%%%%%%%%%%%%%%%%%%%%%%%%%%%%%%%%%%%%%%%% figure 8

%%%%%%%%%%%%%%%%%%%%%%%%%%%%%%%%%%%%%%%%%%%%%%%%%%%
%%%%%%%%%%%%%%%%%%%%%%%%%%%%%%%%%%%%%%%%%%%%%%%%%%% figure 9
\begin{figure*}
	\includegraphics[width=0.85\linewidth]{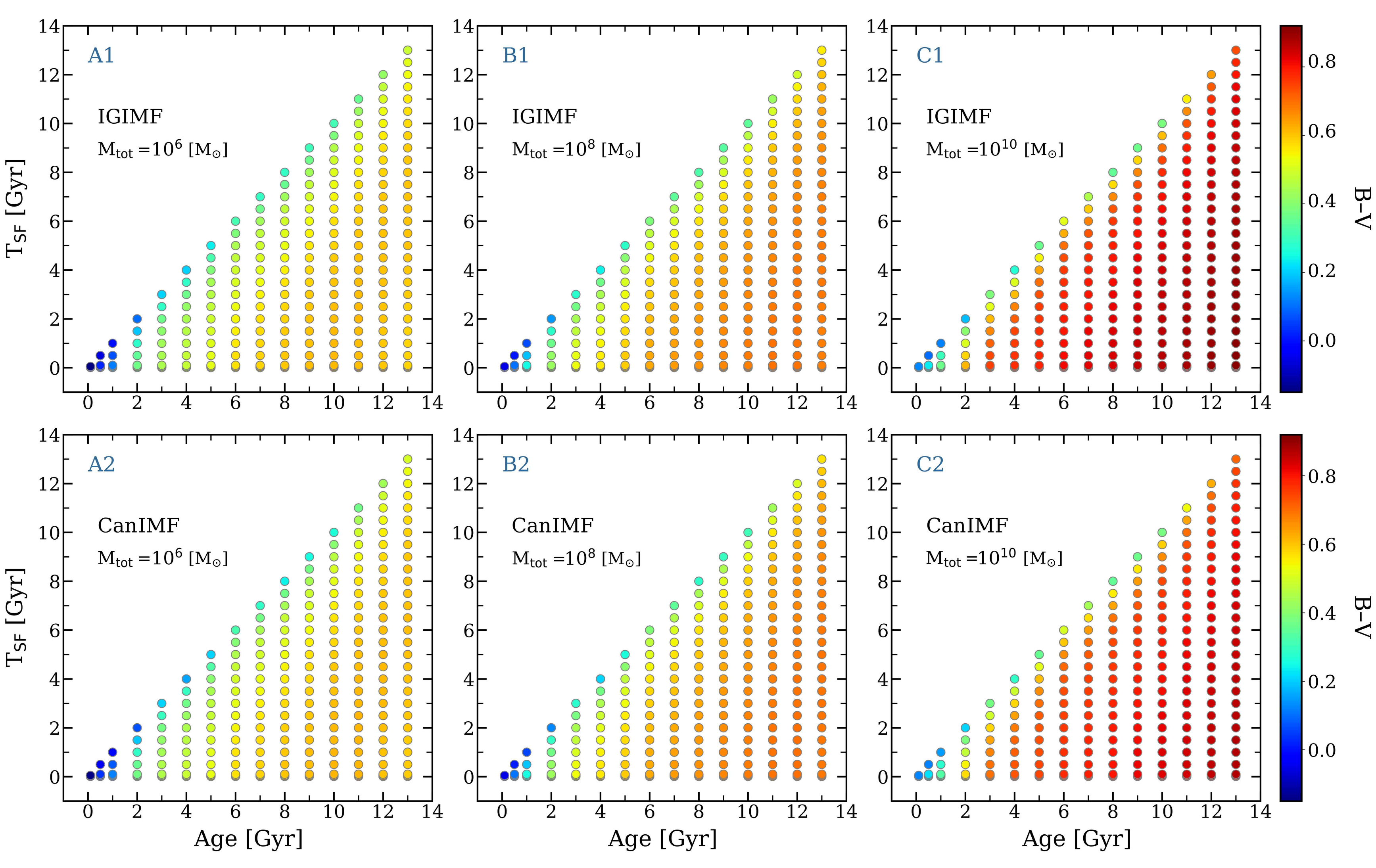}
    \caption{The $B-V$ color index (color-coded) for 681 models as a function of age and $T_{\rm SF}$. Results for  IGIMF and canIMF models are presented in the upper and lower panels, respectively. The $M_{\rm tot}$ values are $10^6$ $M_{\odot}$ (left panel, A), $10^8$ (middle panel, B), and $10^{10}$ (right panel, C).}
    \label{fig9}
\end{figure*}

%%%%%%%%%%%%%%%%%%%%%%%%%%%%%%%%%%%%%%%%%%%%%%%%%%% 
%%%%%%%%%%%%%%%%%%%%%%%%%%%%%%%%%%%%%%%%%%%%%%%%%%% figure 
\begin{figure*}
	\includegraphics[width=0.75\linewidth]{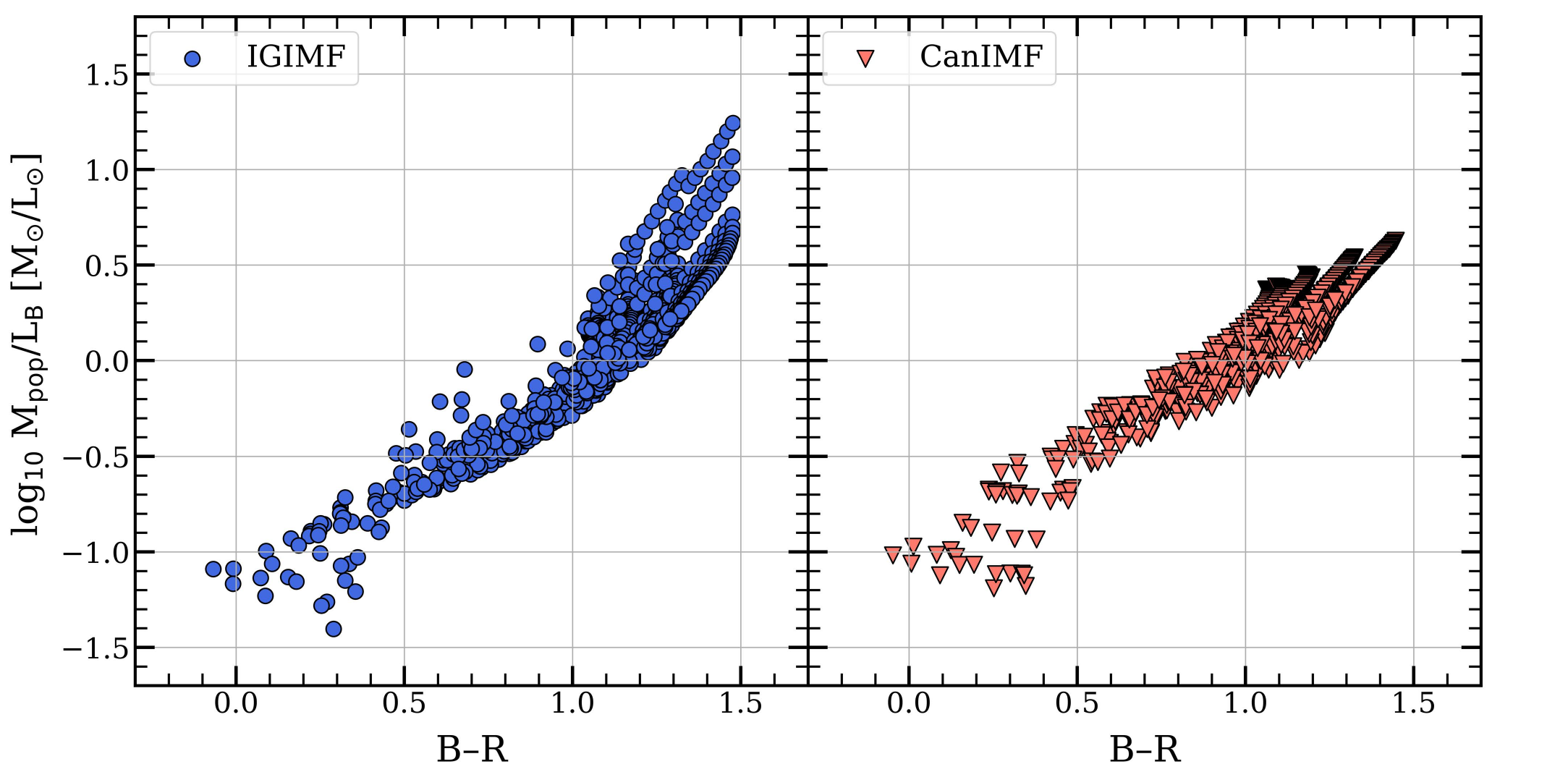}
    \caption{ $\rm log_{10} \, M_{\rm pop}/L_{\rm B}$ ratio versus $B-R$ color for 1,135 DG models covering a wide range of ages, $M_{\rm tot}$, $T_{\rm SF}$, and implicitly metallicities. Left panel: IGIMF results (blue circles). Right panel: canIMF results (orange triangles).}
    \label{fig12}
\end{figure*}

%%%%%%%%%%%%%%%%%%%%%%%%%%%%%%%%%%%%%%%%%%%%%%%%%%%%
%%%%%%%%%%%%%%%%%%%%%%%%%%%%%%%%%%%%%%%%%%%%%%%%%%% figure 
\begin{figure*}
	\includegraphics[width=0.75\linewidth]{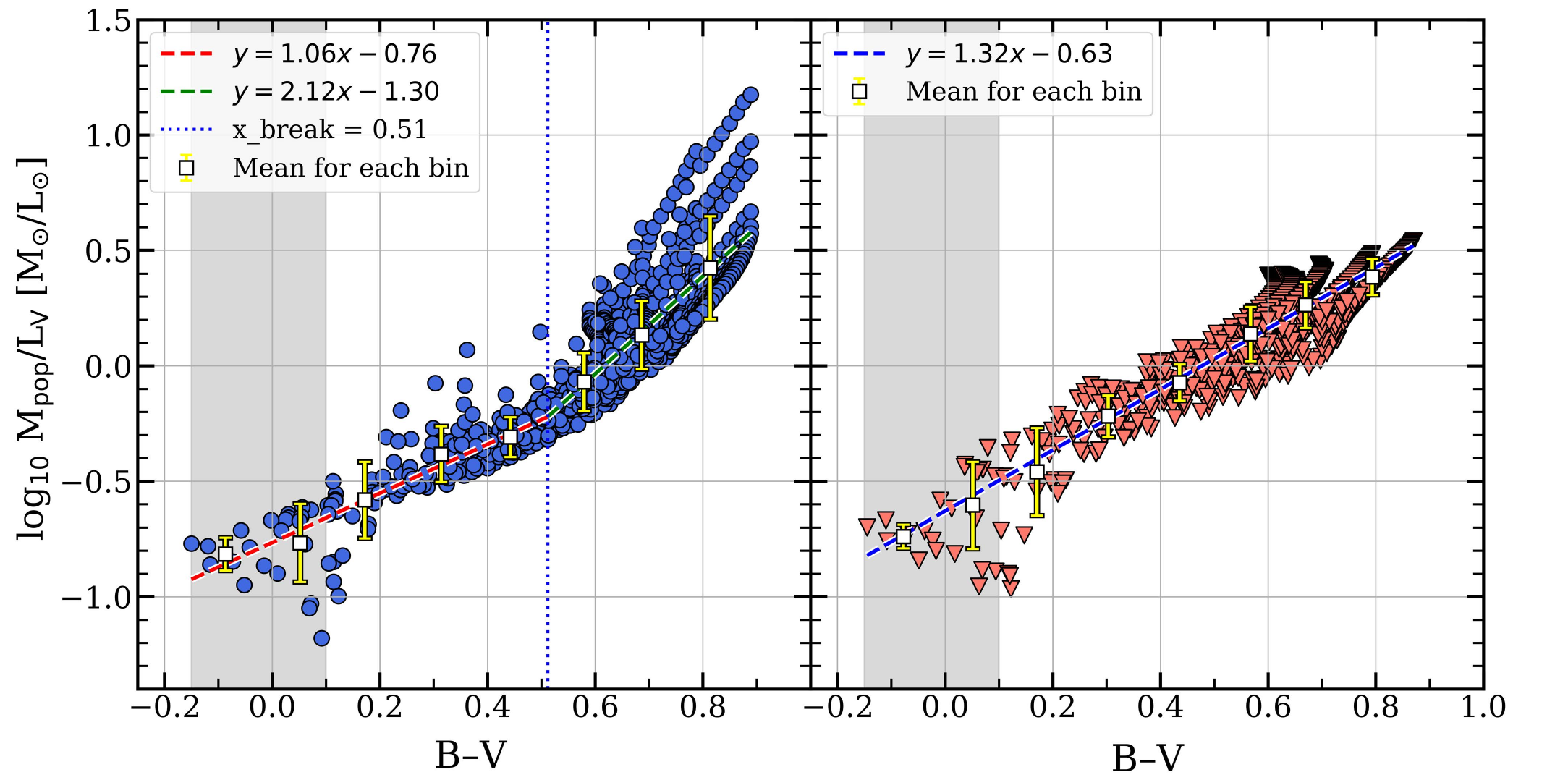}
    \caption{$\rm log_{10} \, M_{\rm pop}/L_{\rm V}$ versus $(B-V)$ color for two gwIMF models. The shaded gray region marks colors beyond the observed DG range in Table~\ref{tab4}. The left panel (IGIMF; blue circles) shows a broken linear fit with two segments (red and green dashed lines) separated at the break point $(B-V)_{\rm break}=0.51$ (blue dotted line). The right panel (canIMF; orange triangles) shows a single linear fit (blue dashed line). White squares with yellow error bars denote mean values and standard deviations in each $(B-V)$ color bin.}
    \label{fig10}
\end{figure*}

%%%%%%%%%%%%%%%%%%%%%%%%%%%%%%%%%%%%%%%%%%%%%%%%%%%

%\subsection{Relationship Between M/L Ratio and Color Index} \label{subsec:result-7}  
%%%%%%%%%%%%%%%%%%%%%%%

\subsection{The $M_{\rm pop}/L_{\rm X}$-colour correlation} \label{subsec:result-6}

Figure~\ref{fig9} shows how the $B-V$ color index varies with galaxy age and $T_{\rm SF}$ for galaxies of different $M_{\rm tot}$ values. As galaxies age, massive blue stars evolve into remnants, while intermediate and long-lived low-mass stars (such as K- and M-type dwarfs) dominate the light, producing progressively redder spectra. A shorter $T_{\rm SF}$ accelerates this reddening by allowing intermediate-mass stars to evolve into red giants, so galaxies with briefer star formation episodes appear redder.

The gwIMF strongly influences the color evolution, particularly through its dependence on mass. In the canIMF models (bottom panel of Figure~\ref{fig9}), the redder colors of more massive galaxies mainly reflect the mass–metallicity relation: higher metallicity yields cooler, redder stars. Under the IGIMF modelling (top panel of Figure~\ref{fig9}), metallicity plays a similar role, but additional reddening arises from the gwIMF’s SFR dependence. The top-heavier gwIMF (i.e., the high-mass slope, $\alpha_3$, of the IGIMF becomes shallower) in high-SFR galaxies favors massive stars that evolve and fade quickly, enhancing the build-up of redder, evolved stellar populations. Consequently, massive galaxies appear even redder in the IGIMF framework than under a canIMF.

%A nearly linear $M_{\rm pop}/L_{\rm B}-(B-R)$ relation emerges, showing only a weak dependence on metallicity, age, $T_{\rm SF}$, or $M_{\rm tot}$. This insensitivity makes the relation a robust photometric tool for estimating $M_{\rm pop}$ from observed colors.

Figures~\ref{fig12} and \ref{fig10} examine how color correlates with the $M_{\rm pop}/L_{\rm X}$ ratio. A nearly linear $M_{\rm pop}/L_{\rm B}-(B-R)$ relation emerges, largely insensitive to metallicity, age, $M_{\rm tot}$, or $T_{\rm SF}$, making it a reliable photometric proxy for $M_{\rm pop}$. To compare with earlier work, we reproduce the approach of \citet{bell2001stellar}, who adopted a Salpeter IMF, using exponentially declining SFHs characterized by different $\tau$ values and a canIMF (Figure~\ref{fig15}). To extend the comparison to redder colors, we supplemented the model grid with 227 high-metallicity models, ensuring coverage up to the maximum $B-R$ values reported by \citet{bell2001stellar}. This extended plot (Figure~\ref{fig11}) provides a consistent benchmark for evaluating the agreement between our models and previous empirical calibrations.

We also explore the wavelength dependence using the $M_{\rm pop}/L_{\rm V}-(B-V)$ relation (Figure~\ref{fig10}). Although the trend persists, the dispersion increases, particularly at blue colors. Among the observed DGs in our sample (Table~\ref{tab4}), the bluest $B-V$ color is about 0.1 mag, defining the lower observational limit. Models show that $B-V$ values below this threshold correspond to very young ($\rm <1\ Gyr$) systems with short $T_{\rm SF}$, a regime where real galaxies are rarely found (gray region in Figure~\ref{fig10}). The absence of such blue DGs aligns with expectations, as classical DGs are long-lived systems. If formed as TDGs during major interactions, they must persist for at least $\rm \approx 1\ Gyr$ to remain bound or evolve independently—consistent with numerical simulations \citep{bournaud2010tidal}.

\begin{figure}
	\includegraphics[width=0.9\columnwidth]{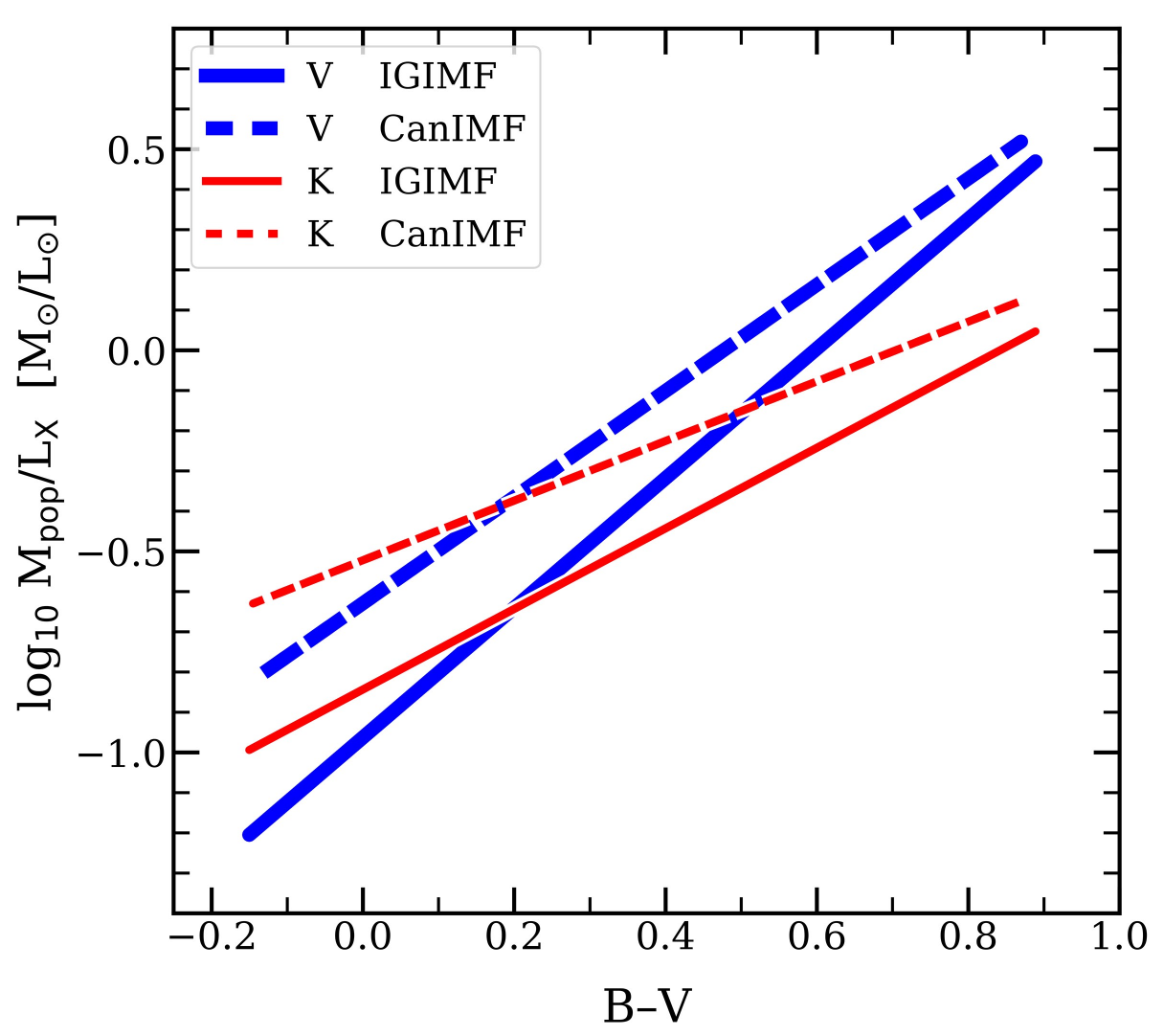}
    \caption{Comparison of the fitted $M_{\rm pop}/L_{\rm X}-(B-V)$ relations in the $V$ and $K$ bands. Blue and red lines show the $M_{\rm pop}/L_{\rm V}$ and $M_{\rm pop}/L_{\rm K}$ fits (Table \ref{tab3}), respectively, with solid lines for the IGIMF and dashed lines for the canIMF models.} 
    \label{fig17}
\end{figure}

Using a maximum likelihood estimator (MLE), we derived best-fitting linear relations between the $M_{\rm pop}/L_{\rm X}$ ratios and colour indices across multiple photometric bands. A similar MLE-based approach has been applied in previous astrophysical studies \citep[e.g.,][]{moradhaseli2021empirical}, though our analysis involves a different context and dataset. Figure~\ref{fig10} illustrates the $M_{\rm pop}/L_{\rm V}-(B-V)$ fit, while Table~\ref{tab3} lists the full set of coefficients. To examine the wavelength dependence, we compared $M_{\rm pop}/L_{\rm X}$–color relations from optical to near-infrared bands. Figure~\ref{fig17} shows that $M_{\rm pop}/L_{\rm V}-(B-V)$ relations (blue lines) have steeper slopes than $M_{\rm pop}/L_{\rm K}-(B-V)$ (red lines), reflecting the higher sensitivity of optical light to stellar aging and recent star formation, while NIR emission traces longer-lived, low-mass stars.  Comparing gwIMF models, the IGIMF produces systematically steeper $M_{\rm pop}/L_{\rm X}-(B-V)$ slopes than the canIMF. This arises because higher SFRs in massive galaxies yield top-heavier gwIMFs, leading to rapid evolution of massive stars and a stronger rise in $M_{\rm pop}/L_{\rm X}$ with color as the massive stars fade away, stellar populations being increasingly dominated by long-lived, low-mass stars.

\begin{figure*}
	\includegraphics[width=0.62\linewidth]{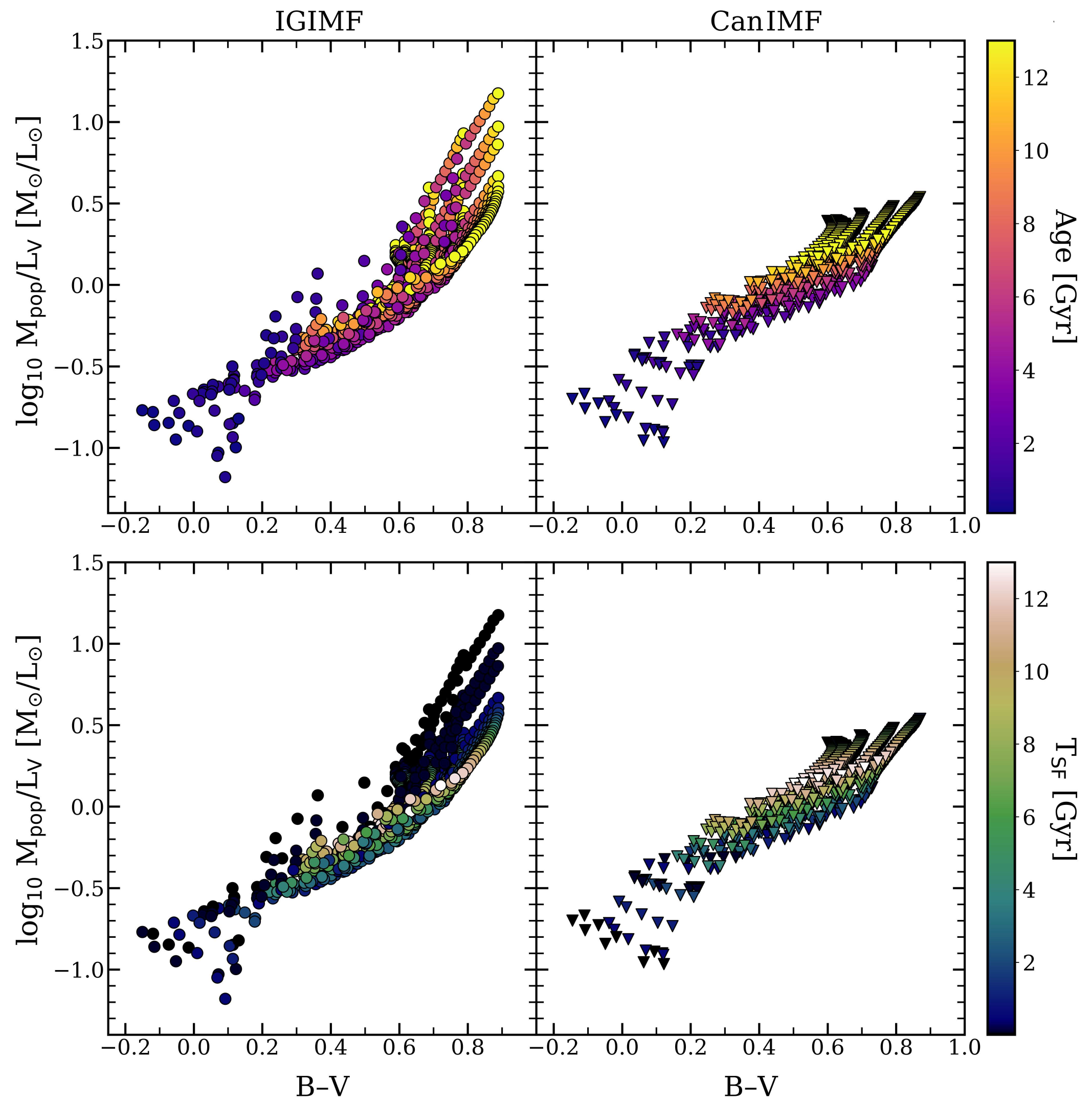}
    \caption{Color-coded $M_{\rm pop}/L_{\rm V}-(B-V)$ relations showing dependencies on galaxy age (top) and $T_{\rm SF}$ (bottom). Left panels display IGIMF results; right panels show canIMF results.}
    \label{fig16}
\end{figure*}

Figure~\ref{fig16} explores how the $M_{\rm pop}/L_{\rm V}-(B-V)$ relation varies with galaxy age and $T_{\rm SF}$. Older models show the highest $M_{\rm pop}/L_{\rm V}$ and reddest colors, while younger systems occupy the bluer, lower-$M_{\rm pop}/L_{\rm X}$ region. Short $T_{\rm SF}$ values lead to redder colors and higher $M_{\rm pop}/L_{V}$ ratios due to rapid star formation quenching, whereas extended $T_{\rm SF}$ values produce intermediate colors and $M_{\rm pop}/L_{\rm V}$ ratios consistent with prolonged star formation. Galaxies that are both old and have experienced short-duration star formation exhibit the largest $M_{\rm pop}/L_{\rm V}$ and $B-V$ values—typically associated with the most massive galaxies. The IGIMF introduces greater scatter in this relation, as $M_{\rm pop}/L_{\rm X}$ becomes more sensitive to variations in star formation history, making color alone a less reliable proxy for $M_{\rm pop}/L_{\rm X}$ under this framework.

In summary, the $M_{\mathrm{pop}}/L_{\rm X}$ ratios show a clear and systematic dependence on galaxy color, with redder systems exhibiting higher values due to the aging of stellar populations and the increasing contribution of faint stellar remnants. Compared to the canonical IMF, the IGIMF framework predicts systematically higher $M_{\mathrm{pop}}/L_{\rm X}$ ratios and a larger intrinsic scatter, reflecting its sensitivity to star formation history and environmental conditions. As a result, galaxies with similar colors may host significantly different stellar mass distributions under a variable gwIMF. These findings highlight the importance of accounting for IMF variability when interpreting color-based mass-to-light ratio estimates.

%%%%%%%%%%%%%%%%%%%%%%%%%%%%%%%%%%%%%%%%%%%%%%%%%%%%%%%%%%% figure 13

%%%%%%%%%%%%%%%%%%%%%%%%%%%%%%%%%%%%%%%%%%%%%%%%%%%
%%%%%%%%%%%%%%%%%%%%%%%%%%%%%%%%%%%%%%%%%%%%%%%%%%% figure 14

%%%%%%%%%%%%%%%%%%%%%%%%%%%%%%%%%%%%%%%%%%%%%%%%%%%
%%%%%%%%%%%%%%%%%%%%%%%%%%%%%%%%%%%%%%%%%%%%%%%%%%%%%%%%%%%%  Table 3

\begin{table*}[t]
\renewcommand{\arraystretch}{1.25}
\centering
\begin{tabular}{ll|ccc|ccc|ccc|ccc}
\toprule\toprule
Color & Segment 
& \bf{$x_{\rm break}$} & \bf{$a_{\rm V}$} & \bf{$b_{\rm V}$} & \bf{$x_{\rm break}$} & \bf{$a_{\rm I}$} & \bf{$b_{\rm I}$} & \bf{$x_{\rm break}$} & \bf{$a_{\rm K}$} & \bf{$b_{\rm K}$} & \bf{$x_{\rm break}$} & \bf{$a_{\rm B}$} & \bf{$b_{\rm B}$} \rule[-0.1ex]{0pt}{1.5ex}\\

(mag) & 
& (mag) &  &  & (mag) &  &  & (mag) &  &  & (mag) &  &  \rule[-1.5ex]{0pt}{0.1ex}\\

\specialrule{0.7pt}{1pt}{1.5pt} % 
\multicolumn{14}{c}{\textbf{IGIMF}}\\
\specialrule{0.7pt}{1.5pt}{1pt} % 

\multirow{2}{*}{$B-V$}  & $<$ $x_{\rm break}$ & \multirow{2}{*}{0.51} & $-0.76$ & 1.06 & \multirow{2}{*}{0.49} & $-0.64$ & 0.73 & \multirow{2}{*}{0.46} & $-0.71$ & 0.58 & \multirow{2}{*}{0.51} & $-1.02$ & 1.46 \\
 & $\ge$ &      & $-1.30$ & 2.12 &     & $-1.15$ & 1.76 &      & $-1.02$ & 1.26 &     & $-1.56$ & 2.52 \rule[-3ex]{0pt}{3.5ex}\\ 
       
\multirow{2}{*}{$V-I$} & $<$  & \multirow{2}{*}{0.74} & $-1.31$ & 1.35 & \multirow{2}{*}{0.74} & $-1.03$ & 0.95 & \multirow{2}{*}{0.71} & $-1.02$ & 0.78 & \multirow{2}{*}{0.72} & $-1.76$ & 1.83 \\
 & $\ge$ &      & $-2.05$ & 2.34 &      & $-1.76$ & 1.94 &      & $-1.45$ & 1.38 &    & $-2.47$ & 2.80 \rule[-3ex]{0pt}{3.5ex}\\
       
\multirow{2}{*}{$B-R$} & $<$ & \multirow{2}{*}{0.91} & $-0.88$ & 0.72 & \multirow{2}{*}{0.87} & $-0.72$ & 0.48 & \multirow{2}{*}{0.82} & $-0.77$ & 0.39 & \multirow{2}{*}{0.90} & $-1.19$ & 0.99 \\
 & $\ge$ &     & $-1.54$ & 1.44 &      & $-1.34$ & 1.19 &       & $-1.16$ & 0.86 &      & $-1.84$ & 1.71 \rule[-1.4ex]{0pt}{3.5ex} \\
 
\specialrule{0.7pt}{1pt}{1.5pt} % 
\multicolumn{14}{c}{\textbf{CanIMF}}\\
\specialrule{0.7pt}{1.5pt}{1pt} % 

$B-V$ &  & -- & $-0.63$ & 1.32 & -- & $-0.51$ & 1.02 & -- & $-0.52$ & 0.74 & -- & $-0.89$ & 1.72 \rule[-1.5ex]{0pt}{3.5ex}\\

$V-I$ &  & -- & $-1.30$ & 1.68 & -- & $-1.01$ & 1.28 & -- & $-0.86$ & 0.90 & -- & $-1.77$ & 2.20 \rule[-1.5ex]{0pt}{3.5ex}\\

$B-R$ &  & -- & $-0.79$ & 0.91 & -- & $-0.63$ & 0.70 & -- & $-0.61$ & 0.51 & -- & $-1.09$ & 1.18 \rule[-1.4ex]{0pt}{3.5ex}\\

\bottomrule\bottomrule
\end{tabular}
\caption{\justifying Linear fit coefficients for the $M_{\rm pop}/L_{\rm X}$--color relations in the $V$, $I$, $K$, and $B$ bands using the color indices ($B-V$, $V-I$, $B-R$). Results are shown for both the canIMF (single linear fit) and the IGIMF (piecewise linear fit). For the IGIMF model, $x_{\rm break}$(mag) denotes the color break point that separates the two linear segments, with the corresponding coefficients listed for each side of the break}. The coefficients correspond to Eq.~\ref{eq18}.
\label{tab3}
\end{table*}
%%%%%%%%%%%%%%%%%%%%%%%%%%%%%%%%%%%%%%%%%%%%%%%%%%%%%%%%%%%%%

\subsection{Estimating stellar population masses in DGs} \label{subsec:result-8}

$M_{\rm pop}$ values for the observed galaxies in Table~\ref{tab4} were estimated using the modeled $M_{\rm pop}/L_{\rm V}$–color relation, whereby observed colors were inserted into Eq.~\ref{eq18}, which defines a linear relation between $M_{\rm pop}/L_{\rm X}$ and color $X_2-X_1$ as
\begin{equation}\label{eq18}
		 log_{10}(M_{\rm pop}/L_{\rm X_{\rm i}}) = a_{\rm i} + b_{\rm i}(m_{\rm X_2} - m_{\rm X_1}),
\end{equation}
where the coefficients $a_{\rm i}$ and $b_{\rm i}$ from Table~\ref{tab3} were applied. 

The modeled galaxies reach a maximum $B-V$ color of about 0.9, linked to the highest metallicity ($Z_{\text{max}} = 0.005$), while several observed DGs show even redder colors. For these cases, the $M_{\rm pop}/L_{\rm X}-$color relation was extrapolated beyond the model grid. 

\begin{figure*}
	\includegraphics[width=0.68\linewidth]{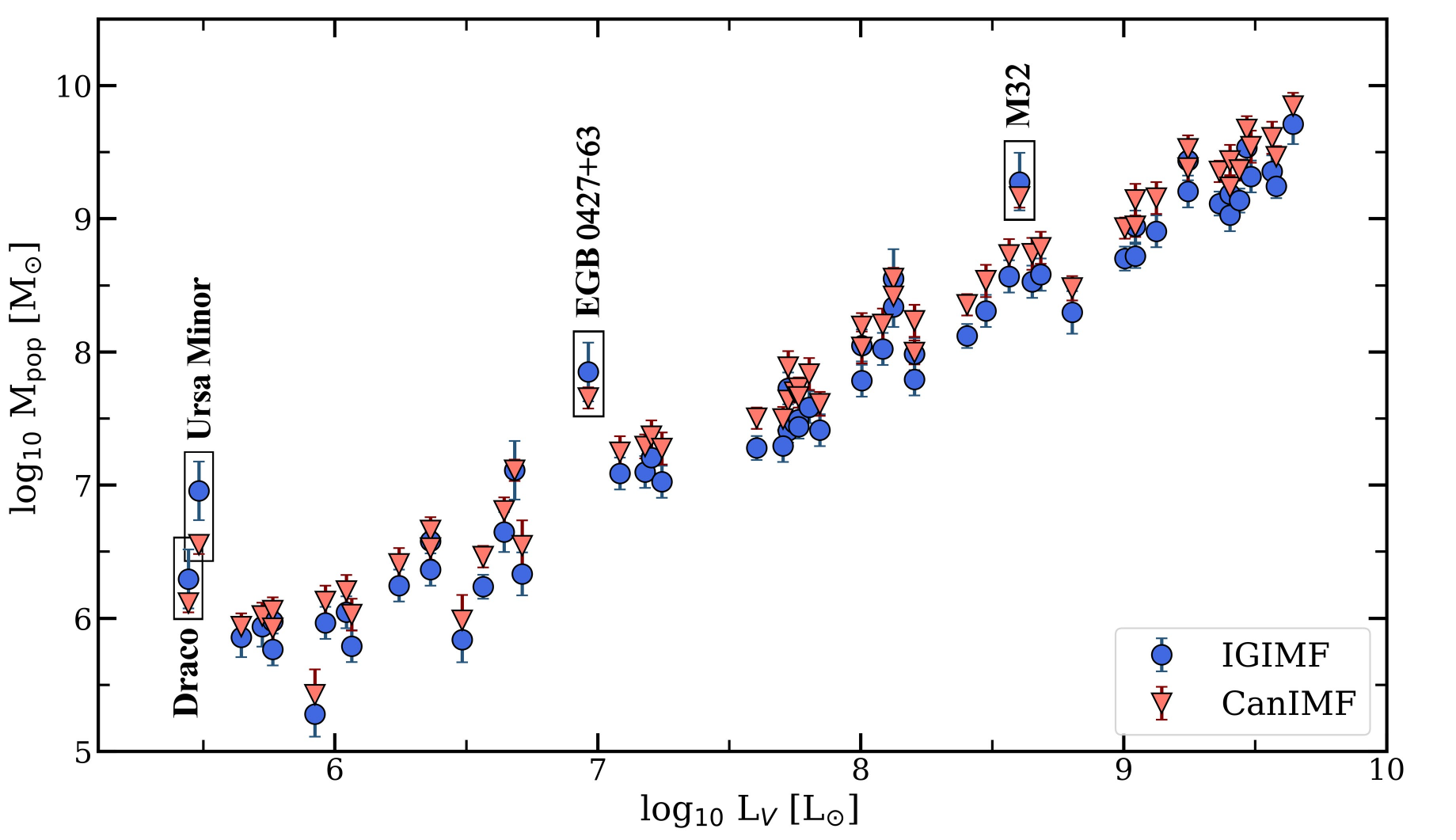}
    \caption{$M_{\rm pop}$ versus $V-$band luminosity for observed DGs. Blue circles show IGIMF-based estimates, orange triangles correspond to canIMF results, and open black rectangles highlight galaxies with higher IGIMF-derived masses.}
    \label{fig14}
\end{figure*}

As shown in Figure~\ref{fig14}, observed DGs with higher IGIMF-based masses than canIMF ones, highlighted with open black rectangles, correspond to those with the reddest observed $B-V$ colors.
As shown in Figure~\ref{fig9}, redder (higher $B-V$) colors indicate older galaxies with shorter $T_{\rm SF}$. Therefore, the DGs highlighted in Figure~\ref{fig14} likely represent evolved systems with brief SFHs that yield higher IGIMF-based stellar-population masses. 

We provide a brief overview of the observed properties of the four galaxies exhibiting the largest discrepancies in $M_{\rm pop}$ estimates, where the IGIMF yields higher values than the canIMF.

\subsubsection{Ursa Minor} 

Ursa Minor, a Milky Way satellite, is among the most phantom dark matter–dominated dwarf spheroidals, with a dynamical mass of $1.5 \times 10^7$ $M_\odot$ within the half-light radius ($\approx 0.28$ kpc) and an exceptionally high $M_{\rm dyn, N}/L_{\rm V}$ $\approx 75$ $M_\odot/L_{\odot}$ \citep{walker2010erratum}. Its stellar population formed in a single major burst about 14 Gyr ago, lasting roughly 2 Gyr \citep{mighell1999wfpc2}, resulting in a metal-poor, old system. Based on its luminosity ($L_{\rm V} \approx 3 \times 10^5$ $L_\odot$), traditional $M_{\rm pop}/L_{\rm V}$ estimates ($\approx 1- 2$ $M_\odot/L_\odot$) give a $M_{\rm pop}$ of $(3-6) \times 10^5 \, M_\odot$, while color-based calibrations for a canIMF and $B-V$ = 1.3 yield $M_{\rm pop}/L_{\rm V} = 12.19 ~^{+2.13}_{-1.81} \, M_\odot/L_\odot$ and a $M_{\rm pop}$ of $3.72~^{+0.65}_{-0.55} \times 10^{6}\, M_\odot$, consistent with \citet{bell2001stellar}. Under the IGIMF framework, which accounts for the SFR-dependent IMF variation, the inferred mass increases to $8.71~^{+5.74}_{-3.46} \times 10^{6}\, M_\odot$, reflecting the effects of its old age and short $T_{\rm SF}$.

\subsubsection{Draco} 

The Draco dSph galaxy is a low-luminosity, metal-poor Milky Way satellite composed predominantly of an ancient stellar population, with about 75–90\% of its stars formed over 10 Gyr ago \citep{aparicio2001star}. Its exceptionally high $M_{\rm dyn, N}/L_{\rm X}$, estimated at 92–146 $M_{\odot}/L_{\odot}$ from stellar velocity dispersion measurements \citep{odenkirchen2001new}, indicates that Draco is overwhelmingly dominated by dark matter.

Previous studies estimated Draco’s $M_{\rm pop}$ at $3.2 \times 10^5 \, M_\odot$  assuming a CanIMF, increasing to $6.2 \times 10^5 \, M_\odot$ with a Salpeter IMF \citep{martin2008comprehensive}. Using our $M_{\rm pop}/L_{\rm X}-$color relation, we obtain a higher value of $1.36~^{+0.24}_{-0.20} \times 10^{6}\, M_\odot$ under the canIMF, which rises further to $1.84~^{+1.21}_{-0.73} \times 10^{6}\, M_\odot$ when the IGIMF is applied.

The discrepancy likely stems from methodological differences: integrated light analyses measure total flux and apply an $M_{\rm pop}/L_{\rm X}$ ratio to infer $M_{\rm pop}$, whereas star-count methods resolve individual stars to a magnitude limit and extrapolate $M_{\rm pop}$ using population models. \citet{martin2008comprehensive} relied on star counts due to Draco’s very low surface brightness and limited number of bright stars, cautioning that integrated light estimates can be affected by contamination from foreground and background sources. However, incompleteness in faint SDSS detections (e.g. apparent $r-$ band magnitude $\approx 22.5$) can cause star-count methods to underestimate $M_{\rm pop}$ by missing faint stars or remnants. In contrast, integrated light captures their cumulative flux, which likely explains our higher mass estimate.

\subsubsection{EGB 0427+63}

EGB 0427+63 is a metal-poor dwarf irregular (dIrr) galaxy in the Local Group with an oxygen abundance of about 1/12 solar \citep{mateo1998dwarf}. Limited observations make its stellar age and mass uncertain, but the low metallicity indicates a short $T_{\rm SF}$ for this old galaxy, typical of chemically unevolved DGs.
Using its total visual luminosity ($L_{\rm V} \approx 9 \times 10^6 \, L_\odot$),  $M_{\rm pop}$ of EGB 0427+63 is estimated at $(0.9 - 1.8) \times 10^7 \, M_\odot$ for a typical $M_{\rm pop}/L_{\rm V}$ of $1-2$. Applying the $M_{\rm pop}/L_{\rm X}-$color relation for a canIMF with $B-V = 1.0$, yields $M_{\rm pop}/L_{\rm V} = 4.90~^{+0.99}_{-0.82} \, M_\odot/L_\odot$, giving a higher mass of $M_{\rm pop}=4.51^{+0.91}_{-0.76}\times10^{7}\,M_{\odot}$, while the IGIMF framework increases the $M_{\rm pop}/L_{\rm V}$ ratio to $6.61~^{+4.36}_{-2.63} \,  M_\odot/L_\odot$, resulting in a correspondingly higher $M_{\rm pop}$ estimate of $6.08~^{+4.01}_{-2.42} \times 10^7 \, M_\odot$, reflecting its sensitivity to the assumed  gwIMF.

\subsubsection{M32}

M32 (NGC 221) is a compact dwarf elliptical galaxy in the Local Group and a satellite of M31, composed mainly of old stars formed $8-10$ Gyr ago \citep{monachesi2011deepest}. Its low metallicity ($[{Fe/H}] \approx -0.2$) indicates a short, early burst of star formation. Newtonian-dynamical measurements estimate M32’s total dynamical mass at about $2 \times 10^9 \, M_\odot$ \citep{mateo1998dwarf}. Using its V-band luminosity ($4 \times 10^8 \, L_\odot$) and $B-V = 0.9$, the $M_{\rm pop}/L_{\rm V}-$color relation gives a $M_{\rm pop}$ of $1.45^{+0.29}_{-0.24} \times 10^9 \, M_\odot$ for a canIMF corresponding to $M_{\rm pop}/L_{\rm V} = 3.61~^{+0.73}_{-0.61} \, M_\odot/L_\odot$. The IGIMF model yields a slightly higher value of $1.63^{+1.07}_{-0.65} \times 10^9  \, M_\odot$ corresponding to $4.06~^{+2.67}_{-1.61} \, M_\odot/L_\odot$. The $M_{\rm pop}$ inferred from the $M_{\rm pop}/L_{\rm V}-$color relation closely matches M32’s $M_{\rm dyn, N}$, indicating that stars dominate the gravitational potential there. The absence of cold gas further supports this, implying that no additional mass component is needed to explain its dynamics.

\subsubsection{Further comments}

Given the scatter in the $M_{\rm pop}/L_{\rm V}-(B-V)$ relation caused by variations in SFHs, $M_{\rm pop}$ values were also estimated using the full range of $M_{\rm pop}/L_{\rm V}$ values at each color (Figure~\ref{fig10}), with the mean adopted as $M_{\rm pop}$ and the range as its uncertainty. This approach shows that the IGIMF generally predicts higher $M_{\rm pop}$ values than the canIMF for several galaxies, including Leo I, Carina, Sextans, Tucana, Sculptor, NGC 185, NGC 147, and F561-1 (Table~\ref{tab5}), highlighting the tendency for elevated $M_{\rm pop}/L_{\rm X}$ ratios in old, short-$T_{\rm SF}$ systems.

The predicted  $M_{\mathrm{pop}}/L_X$–color relations (Fig. 11) allow a direct observational diagnostic of the IGIMF framework. In particular, the IGIMF models predict $M_{\mathrm{pop}}/L_{\rm X}$ values with larger intrinsic scatter compared to the canonical IMF, reflecting their sensitivity to star formation history and environmental conditions. 

These predictions can be tested observationally in several ways. Resolved stellar population studies in nearby dwarf galaxies can constrain star formation histories and stellar mass distributions. Integrated photometry and spectral energy distribution analyses can be used to derive color-dependent $M/L_{\rm X}$ ratios and compare them with the predicted relations. In addition, dynamical mass estimates from stellar kinematics provide an independent benchmark for testing the inferred stellar masses.

The systematically higher  $M_{\rm pop}$ values inferred under the IGIMF for several galaxies (Table 2) suggest that discrepancies between dynamical and stellar population-based mass estimates may provide indirect constraints on IMF variations and the contribution of stellar remnants.

\begin{table}[h]
\centering
\small
\renewcommand{\arraystretch}{1.4}
\begin{tabular}{@{}l c c@{}}
\toprule
\textbf{Galaxy} & \textbf{CanIMF ($M_\odot$)} & \textbf{IGIMF ($M_\odot$)} \\
\midrule
Leo I & $1.18 \pm 0.07 \times 10^{7}$ & $2.43 \pm 1.62 \times 10^{7}$ \\
Carina & $8.43 \pm 3.70 \times 10^{5}$ & $1.11 \pm 0.67 \times 10^{6}$ \\
Sextans & $1.01 \pm 0.44 \times 10^{6}$ & $1.33 \pm 0.81 \times 10^{6}$ \\
Tucana & $1.11 \pm 0.48 \times 10^{6}$ & $1.46 \pm 0.89 \times 10^{6}$ \\
Sculptor & $4.42 \pm 1.94 \times 10^{6}$ & $5.81~^{+4.18}_{-3.54} \times 10^{6}$ \\
NGC 185 & $3.24 \pm 0.20 \times 10^{8}$ & $6.68~^{+4.52}_{-4.47} \times 10^{8}$ \\
NGC 147 & $2.54 \pm 1.11 \times 10^{8}$ & $3.35 \pm 2.04 \times 10^{8}$ \\
F561-1 & $3.32 \pm 1.56 \times 10^{9}$ & $4.34 \pm 2.71 \times 10^{9}$ \\
\bottomrule
\end{tabular}
\caption{\justifying $M_{\rm pop}$ values of DGs with enhanced mass estimates in the IGIMF approach compared to the canIMF.}
\label{tab5}
\end{table}

%%%%%%%%%%%%%%%%%%%%%%%%%%%%%%%%%%%%%%%%%%%%%%%%%%% figure 15

%%%%%%%%%%%%%%%%%%%%%%%%%%%%%%%%%%%%%%%%%%%%%%%%%%%

%%%%%%%%%%%%%%%%%%%%%%%%%%%%%%%%%%%%%%%%%%%%%%%%%
\section{Conclusion} \label{sec:Conclu}

In this study, we used an SPS approach to build a comprehensive reference catalog of DG properties under two different models for the galaxy-wide initial mass function of stars (gwIMF): the invariant canIMF and the IGIMF in which the gwIMF varies with the changing physical conditions of star formation in a galaxy. More than a thousand synthetic galaxies were modeled within each framework to systematically assess how the IMF variation affects observable characteristics and derived physical parameters of observed DGs. To test the validity of our models, we derived $M_{\rm pop}$ values for a subset of observed DGs from their broadband colors and luminosities, enabling a direct comparison with theoretical predictions. Five main factors were identified as governing the $M_{\rm pop}/L_{\rm X}$ ratio of galaxies:

\begin{itemize}
    \item The gwIMF defines the newly formed stellar mass distribution throughout the galaxy. The CanIMF is fixed, whereas the IGIMF varies with a galaxy’s SFR and metallicity, leading to different stellar and remnant populations and thus distinct $M_{\rm pop}/L_{\rm X}$ ratios.

    \item \textbf{Stellar population age:} Older populations contain more faint stellar remnants, adding mass without light and increasing the $M_{\rm pop}/L_{\rm X}$ ratios.

    \item \textbf{$T_{\rm SF}$:} In  canIMF models, the stellar evolution and luminosity and the remnant masses only depend on metallicity. Under the IGIMF theory, the metallicity dependence of the stellar population remains, and a short $T_{\rm SF}$ implies a high SFR, flattening the gwIMF slope and yielding more massive stars and remnants, enhancing $M_{\rm pop}/L_{\rm X}$.

    \item \textbf{$M_{\rm tot}$:} Within the IGIMF framework, a larger $M_{\rm tot}$ implies a higher SFR, which consequently flattens the high-mass end of the gwIMF and leads to an increase in the $M_{\rm pop}/L_{\rm X}$ ratio. In contrast, within the CanIMF framework, the influence of galaxy mass on $M_{\rm pop}/L_{\rm X}$ arises mainly through its correlation with metallicity.

    \item \textbf{Metallicity:} In CanIMF models, metallicity alters stellar luminosity and evolution, affecting $M_{\rm pop}/L_{\rm X}$ values. In IGIMF models, it directly reshapes the gwIMF, modifying the stellar mass distribution and remnant fraction, and thus impacting $M_{\rm pop}/L_{\rm X}$.
\end{itemize}

Our analysis demonstrates that the choice of IMF strongly affects the derived $ M_{\rm pop}/L_{\rm X}$ ratios, especially in massive DGs ($M_{\rm tot} > 10^8 \, M_\odot$) with short $T_{\rm SF}$. In these systems, the IGIMF predicts higher $M_{\rm pop}/L_{\rm X}$ ratios than the CanIMF due to enhanced remnant production driven by high SFRs. This effect is particularly relevant for TDGs, where rapid gas loss and brief star formation episodes, caused by stellar feedback and their shallow gravitational potential wells, naturally produce elevated $M_{\rm pop}/L_{\rm X}$ values.

We find that, for models with the canIMF, the combined BH+NS mass fraction remains nearly constant, largely independent of parameters such as $M_{\rm tot}$, SFR, $T_{\rm SF}$, age, or metallicity, while WD fractions vary with $T_{\rm SF}$ and age, reflecting the slower evolutionary pathways of intermediate-mass stars. In contrast, the IGIMF yields remnant fractions that depend strongly on SFR and metallicity, with the $M_{\rm rem}$ sometimes exceeding 80\% of the $M_{\rm pop}$. This reflects the IGIMF’s greater efficiency in forming compact remnants, especially in systems with brief, intense star formation.

The optical $M_{\rm pop}/L_{\rm X}$ ratios of DGs show a tight correlation with color, steepening toward redder populations. Both $M_{\rm pop}/L_{\rm V}$ and $M_{\rm pop}/L_{\rm B}$ increase steeply with redder colors due to the fading of massive stars, while $M_{\rm pop}/L_{\rm K}$ evolves more gradually, reflecting the increasing contribution of long-lived, low-mass stars in older populations. The IGIMF produces a systematically steeper and more scattered $M_{\rm pop}/L_{\rm X}-$color relation than the canIMF, implying that galaxies with similar colors can host very different SFHs. Consequently, multi-band photometry or spectroscopy is required to accurately constrain $M_{\rm pop}$ values under a variable gwIMF.

For older DGs with short $T_{\rm SF}$ that typically have red optical colors, the IGIMF yields substantially higher $M_{\rm pop}$ values than the canIMF. This highlights the importance of incorporating physically correct IMF variability when modeling evolved or tidally formed DGs. Our models predict that TDGs experiencing brief, intense star formation should systematically show elevated $M_{\rm pop}/L_{\rm X}$ ratios under the IGIMF theory. Future spectroscopic and multi-band photometric studies of TDGs, combined with deep imaging of their environments, will be essential to test this prediction and explore links between $M_{\rm pop}/L_{\rm X}$ ratios and bursty or truncated SFHs.

Although the SPS models in this study offer valuable insights, they rely on simplified SFHs and fixed metallicities, whereas real DGs likely undergo more complex evolution influenced by chemical enrichment, feedback, and episodic star formation. Future work will extend the parameter space to include evolving metallicities, feedback processes, and more realistic SFHs, supported by constraints from integral field spectroscopy and resolved stellar populations. Overall, our results emphasize the importance of the gwIMF choice in modeling DGs and introduce a new $M_{\rm pop}/L_{\rm X}-$color relation calibrated for the IGIMF framework, providing an improved tool for $M_{\rm pop}$ estimation from photometry. Expanding our reference catalog with broader and more realistic conditions will further enhance its applicability to forthcoming deep surveys and spectroscopic studies.

The enhanced stellar remnant population predicted by the IGIMF framework has important implications for the interpretation of dynamical $M/L_{\rm X}$ ratios in dwarf galaxies. Since stellar remnants contribute to the baryonic mass without adding to the luminosity, they can partially explain the elevated dynamical  $M/L_{\rm X}$ ratios observed in some systems and reduce the discrepancy between luminous and dynamical mass estimates.

While this effect is unlikely to fully account for the highest observed $M/L_{\rm X}$ values, it represents an additional baryonic component that is relevant in both dark matter and modified gravity frameworks. We note that the dynamical impact of stellar remnants also depends on their spatial distribution and kinematics, which are beyond the scope of the present work and will be explored in future studies (cf., e.g., \citet{Zhang2026a}, for an analogous discussion in the context of galaxy clusters).
%(cf to galaxy clusters in general, \citet{Zhang2026a})

As a final note, we reemphasis that the IGIMF theory applied here to calculate the gwIMFs of galaxies is not arbitrary but has been formulated based on the well constrained variation of the sIMF using a large amount of independent data \citep{Kroupa2026, gjergo2026massive}.

\section*{Acknowledgements}

HH is grateful to the staff at the Helmholtz-Institut f{\"u}r Strahlen- und Kernphysik (HISKP) and Argelander Institut f{\"u}r Astronomie (AIfA) for their hospitality and acknowledges financial support from the Stellar Populations and Dynamics (SPODYR) group at the University of Bonn. AHZ acknowledges support from the Alexander von Humboldt Foundation. PK thanks the Deutscher Akademischer Austauschdienst (DAAD) Bonn-Prague Eastern European Exchange Program. PK acknowledges support through grant 26-21774S from the Czech Grant Agency. HH also acknowledges support from the Center for International Scientific Studies \& Collaboration (CISSC),  Ministry of Science, Research and Technology of Iran.

\section*{Data Availability}
The data underlying this paper are available in the paper.
%%%%%%%%%%%%%%%%%%%%%%%%%%%%%%%%%%%%%%%%%%%%%%%%%%%%%%%%%%%%%%%%%%%
%%%%%%%%%%%%%%%%%%%% REFERENCES %%%%%%%%%%%%%%%%%%

% The best way to enter references is to use BibTeX:

\bibliographystyle{mnras}
\bibliography{example} % if your bibtex file is called example.bib

% Alternatively you could enter them by hand, like this:
% This method is tedious and prone to error if you have lots of references
%\begin{thebibliography}{99}
%\bibitem[\protect\citeauthoryear{Author}{2012}]{Author2012}
%Author A.~N., 2013, Journal of Improbable Astronomy, 1, 1
%\bibitem[\protect\citeauthoryear{Others}{2013}]{Others2013}
%Others S., 2012, Journal of Interesting Stuff, 17, 198
%\end{thebibliography}

%%%%%%%%%%%%%%%%% APPENDICES %%%%%%%%%%%%%%%%%%%%%

%\appendix

%\section{Some extra material}

%%%%%%%%%%%%%%%%%%%%%%%%%%%%%%%%%%%%%%%%%%%%%%%%%%

% Don't change these lines
\bsp	% typesetting comment
\label{lastpage}
\appendix
\section{$M_{\rm pop}/L-$Colour relations: comparison with previous Studies}
\begin{figure*}
	\includegraphics[width=0.65\linewidth]{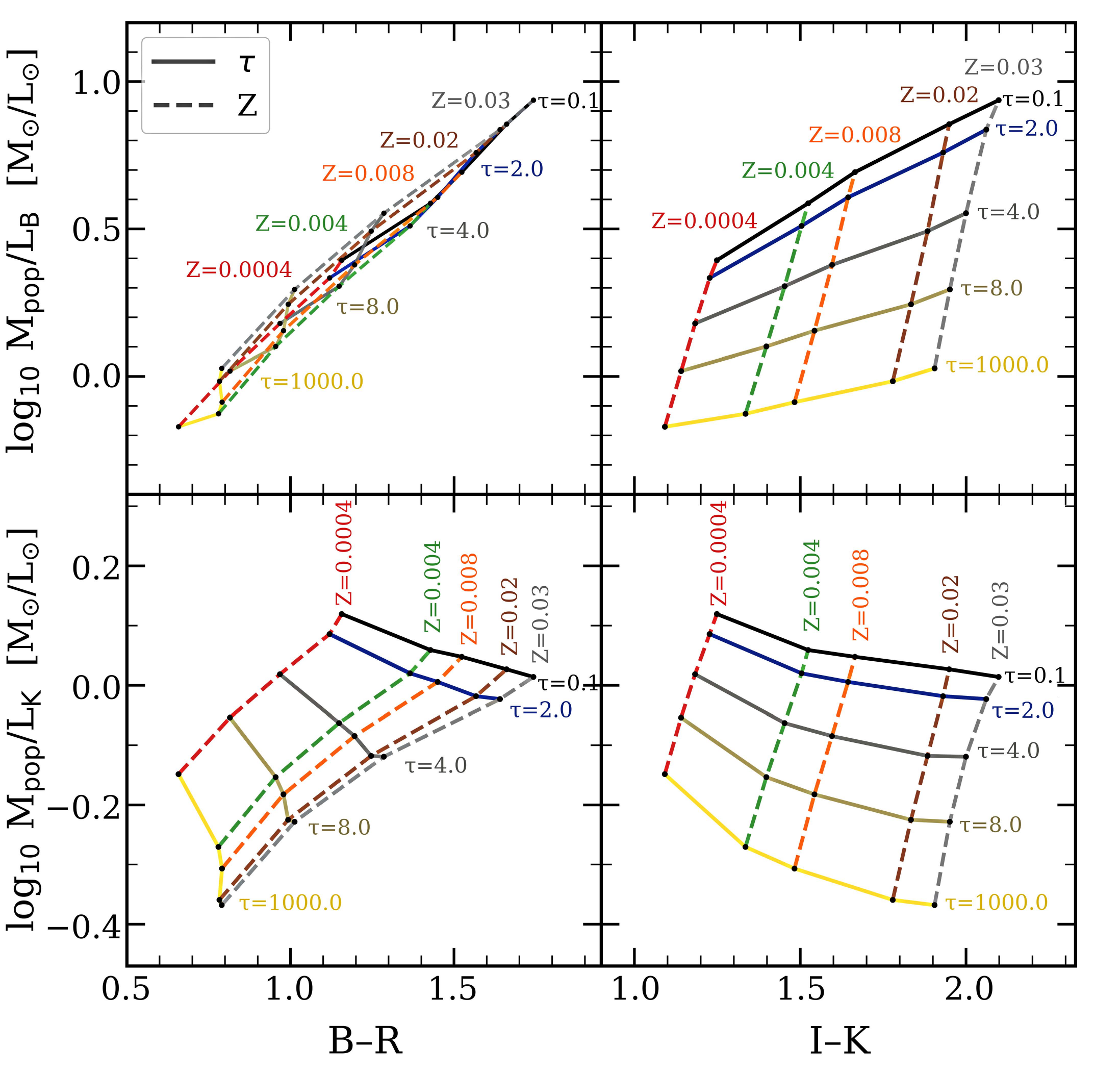}
    \caption{The $M_{\rm pop}/L_{\rm B}$ and $M_{\rm pop}/L_{\rm K}$ ratios as a function of color indices ($B-R$ and $I-K$), assuming a canIMF. The models adopt exponentially declining SFHs with e-folding timescales ($\tau$) of 0.1, 2, 4, 8, and 1000 Gyr. Metallicity is held constant within each model, with values of $Z =$ 0.0004, 0.004, 0.008, 0.02, and 0.03. Solid lines connect models with the same $\tau$, while dashed lines connect models with the same $Z$.}
    \label{fig15}
\end{figure*}

\justifying
\citet{bell2001stellar} examined the relation between galaxy colour and $M_{\rm pop}/L_{\rm X}$ ratio using exponentially declining star-formation histories with varying $\tau$, a range of metallicities, and a Salpeter IMF, deriving
$M_{\rm pop}/L_{\rm X}-$colour relations at a fixed age of 12 Gyr. Figure~\ref{fig15} reproduces their model grid with a canIMF, showing excellent agreement. The resulting strong correlation between $M_{\rm pop}/L_{\rm B}$ and $B-R$ is largely insensitive to $\tau$ and metallicity.

\begin{figure*}
    \centering
    \includegraphics[width=0.8\linewidth]{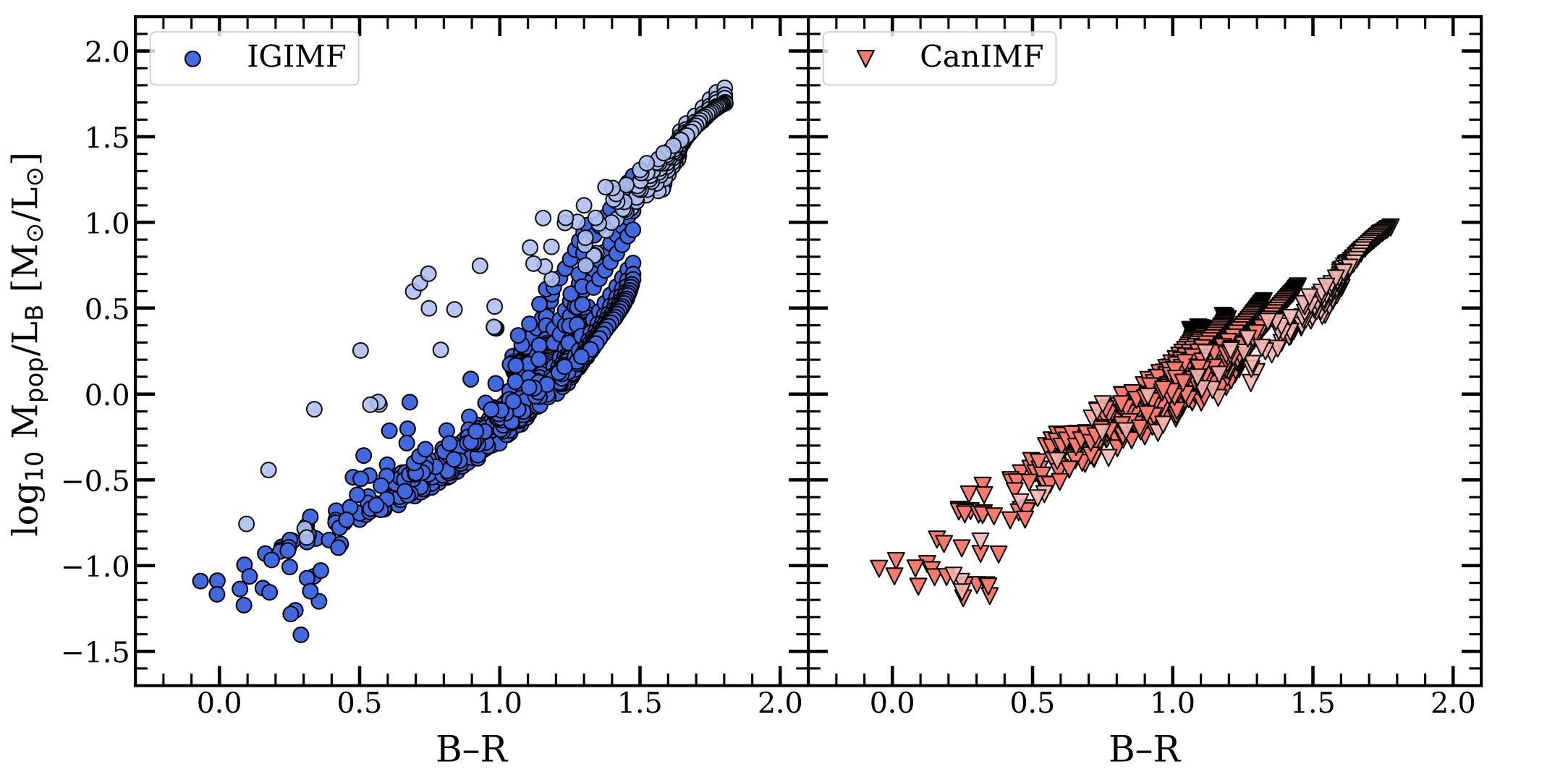}
    \caption{ $M_{\rm pop}/L_{\rm B}$ ratio (log scale) versus $B-R$ color for 1,135 DGs spanning a range of ages, $M_{\rm tot}$, $T_{\rm SF}$, and metallicities, plus 227 high-metallicity models ($Z=0.03$,  $M_{\rm tot}=10^{10} \, M_\odot$). Upper panel: CanIMF results (orange triangles: main grid; light-orange triangles: high-metallicity). Lower panel: IGIMF results (blue circles: main grid; light-blue circles: high-metallicity).}
    \label{fig11}
\end{figure*}

Figure~\ref{fig11} shows the $M_{\rm pop}/L_{\rm B}-(B-R)$ relation for 1,135 DG models, supplemented by 227 high-metallicity cases to match the maximum $B-R$ colour of \citet{bell2001stellar}. In both IMF prescriptions, the correlation remains robust against variations in metallicity, age, $M_{\rm tot}$, and $T_{\rm SF}$.

%%%%%%%%%%%%%%%%%%%%%%%%%%%%%%%%%%%%%%%%%%%%%%%%%%% figure 
%\vspace*{\fill}

%\begin{figure*}[t!]
	%\includegraphics[width=0.65\linewidth]{fig-15.pdf}
    %\caption{The $M_{\rm pop}/L_{\rm B}$ and $M_{\rm pop}/L_{\rm K}$ ratios as a function of color indices ($B-R$ and $I-K$), assuming a canIMF. The models adopt exponentially declining SFHs with e-folding timescales ($\tau$) of 0.1, 2, 4, 8, and 1000 Gyr. Metallicity is held constant within each model, with values of $Z =$ 0.0004, 0.004, 0.008, 0.02, and 0.03. Solid lines connect models with the same $\tau$, while dashed lines connect models with the same $Z$.}
    %\label{fig15}
%\end{figure*}
%%%%%%%%%%%%%%%%%%%%%%%%%%%%%%%%%%%%%%%%%%%%%%%%%%% figure 
%\begin{figure*}[t!]
	%\includegraphics[width=0.7\linewidth]{fig-11.pdf}
    %\caption{ $M_{\rm pop}/L_{\rm B}$ ratio (log scale) versus $B-R$ color for 1,135 DGs spanning a range of ages, $M_{\rm tot}$, $T_{\rm SF}$, and metallicities, plus 227 high-metallicity models ($Z=0.03$,  $M_{\rm tot}=10^{10} \, M_\odot$). Left panel: IGIMF results (blue circles: main grid; light-blue circles: high-metallicity). Right panel: CanIMF results (orange triangles: main grid; light-orange triangles: high-metallicity).}
    %\label{fig11}
%\end{figure*}

%%%%%%%%%%%%%%%%%%%%%%%%%%%%%%%%%%%%%%%%%%%%%%%%%%%%

%%%%%%%%%%%%%%%%%%%%%%%%%%%%%%%%%%%%%%%%%%%%%%%%%%% figure 

%%%%%%%%%%%%%%%%%%%%%%%%%%%%%%%%%%%%%%%%%%%%%%%%%%% figure 

%%%%%%%%%%%%%%%%%%%%%%%%%%%%%%%%%%%%%%%%%%%%%%%%%%%%
%%%%%%%%%%%%%%%%%%%%%%%%%%%%%%%%%%%%%%%%%%%%%%%%%%%%%
%%%%%%%%%%%%%%%%%%%%%%%%%%%%%%%%%%%%%%%%%%%%%%%%%%%%%
%%%%%%%%%%%%%%%%%%%%%%%%%%%%%%%%%%%%%%%%%%%%%%%%%%%%%
\begin{landscape}
\begin{table}[h]   %$$$$
\small
\renewcommand{\arraystretch}{1.4}
\centering
%\resizebox{\dimexpr\textwidth-0.1cm\relax}{!}{ % Reduce the table width by 2 cm
\resizebox{\dimexpr\linewidth-0.5cm\relax}{!}{ % Adjust table width to 2 cm shorter
\begin{tabular}{cccc|c|ccccccccccccc}
\toprule\toprule
\bf{} & $M_{\rm tot}$ & $T_{\rm SF}$ & SFR & gwIMF & $M_{\rm pop}$ & $M_{\rm BH+NS}$ & $M_{\rm WD}$ & $L_{\rm bol}$ & $L_{\rm V}$ & $M_{\rm V}$ & $M_{\rm pop}/L_{\rm V}$ & $L_{\rm K}$ & $M_{\rm K}$ & $M_{\rm pop}/L_{\rm K}$ & $M_{\rm B}$ & $M_{\rm R}$ & $M_{\rm I}$\\ 

\bf{} &($M_{\odot}$) & (Gyr) & ({$M_{\odot}$}/yr) &  {} & ($M_{\odot}$) & ($M_{\odot}$) & ($M_{\odot}$) & ($L_{\odot}$) & ($L_{\odot}$) & (mag)
 & ($M_{\odot}/L_{\odot}$) & ($L_{\odot}$) & (mag) &  ($M_{\odot}/L_{\odot}$)&(mag)&(mag)&(mag) \\[1.4ex]

\bf{No.} & (1) & (2) & (3) &  (4) & (5) & (6) & (7) & (8) & (9) &
(10) & (11) & (12) & (13) & (14) & (15) & (16) & (17) \\
\midrule
 %%%%%%%%%%%%%%%%%%%%%%%%%%%%%%%%%%%%%%%%%%%%%%%%%%%%%%%%%%%% 1
\multirow{2}{*}{\textbf{1}} & \multirow{2}{*}{1.0 $\times10^6$} & \multirow{2}{*}{0.10}  &  \multirow{2}{*}{1.0 $\times10^{-2}$} & 
 IGIMF & 5.72 $\times10^5$ & 8.68 $\times10^4$ & 1.86 $\times10^5$ & 4.52 $\times10^5$ & 3.63 $\times10^{5}$ & $-$9.09 & 1.58 & 6.29 $\times10^5$ & $-$9.33 & 0.91 & $-$8.61 & $-$9.36 & $-$9.56 \\[0.3ex]
&  &  &  &   
CanIMF & 6.35 $\times10^5$ & 1.49 $\times10^5$ & 1.01 $\times10^5$ & 3.21 $\times10^5$ & 2.58 $\times10^5$ & $-$8.72 & 2.47 & 4.47 $\times10^5$ & $-$8.96 & 1.42 & $-$8.23&$-$8.99&$-$9.19 \\[0.3ex]
\hline
 %%%%%%%%%%%%%%%%%%%%%%%%%%%%%%%%%%%%%%%%%%%%%%%%%%%%%%%%%%%% 2
\multirow{2}{*}{\textbf{2}} & \multirow{2}{*}{1.0 $\times10^6$} & \multirow{2}{*}{0.50}  &  \multirow{2}{*}{2.0 $\times10^{-3}$} & 
 IGIMF & 5.87 $\times10^5$ & 6.87 $\times10^4$ & 1.99 $\times10^5$ & 4.84 $\times10^5$ & 3.88 $\times10^{5}$ & $-$9.16 & 1.51 & 6.73 $\times10^5$ & $-$9.40 & 0.87 & $-$8.68 & $-$9.43 & $-$9.63 \\[0.3ex]
&  &  &  &   
CanIMF & 6.35 $\times10^5$ & 1.49 $\times10^5$ & 1.01 $\times10^5$ & 3.21 $\times10^5$ & 2.58 $\times10^5$ & $-$8.72 & 2.47 & 4.47 $\times10^5$ & $-$8.96 & 1.42 & $-$8.23&$-$8.99&$-$9.19 \\[0.3ex]
\hline
%%%%%%%%%%%%%%%%%%%%%%%%%%%%%%%%%%%%%%%%%%%%%%%%%%%%%%%%%%%% 3
\multirow{2}{*}{\textbf{3}} & \multirow{2}{*}{1.0 $\times10^6$} & \multirow{2}{*}{13.00}  &  \multirow{2}{*}{8.0 $\times10^{-5}$} & 
 IGIMF & 6.68 $\times10^5$ & 4.79 $\times10^4$ & 1.65 $\times10^5$ & 1.17 $\times10^6$ & 9.65 $\times10^{5}$ & $-$10.15 & 0.69 & 1.40 $\times10^6$ & $-$10.19 & 0.48 & $-$9.77 & $-$10.36 & $-$10.53 \\[0.3ex]
&  &  &  &   
CanIMF & 6.56 $\times10^5$ & 1.48 $\times10^5$ & 7.45 $\times10^4$ & 5.78 $\times10^5$ & 4.75 $\times10^{5}$ & $-$9.38 & 1.38 & 6.94 $\times10^5$ & $-$9.43 & 0.94 & $-$8.99&$-$9.60&$-$9.77 \\[0.3ex]
\hline
%%%%%%%%%%%%%%%%%%%%%%%%%%%%%%%%%%%%%%%%%%%%%%%%%%%%%%%%%%%% 4
\multirow{2}{*}{\textbf{4}} & \multirow{2}{*}{1.0 $\times10^7$} & \multirow{2}{*}{0.10}  &  \multirow{2}{*}{1.0 $\times10^{-1}$} & 
 IGIMF & 5.52 $\times10^6$ & 1.27 $\times10^6$ & 1.63 $\times10^6$ & 3.89 $\times10^6$ & 3.14 $\times10^{6}$ & $-$11.43 & 1.76 & 5.56 $\times10^6$ & $-$11.69 & 0.99 & $-$10.93 & $-$11.70 & $-$11.90 \\[0.3ex]
&  &  &  &   
CanIMF & 6.34 $\times10^6$ & 1.47 $\times10^6$ & 1.01 $\times10^6$ & 3.16 $\times10^6$ & 2.54 $\times10^{6}$ & $-$11.20 & 2.49 & 4.51 $\times10^6$ & $-$11.47 & 1.41 & $-$10.69 & $-$11.48 & $-$11.68 \\[0.3ex]
\hline
%%%%%%%%%%%%%%%%%%%%%%%%%%%%%%%%%%%%%%%%%%%%%%%%%%%%%%%%%%%% 5
\multirow{2}{*}{\textbf{5}} & \multirow{2}{*}{1.0 $\times10^8$} & \multirow{2}{*}{0.10}  &  \multirow{2}{*}{1.0 $\times10^{0}$} & 
 IGIMF & 5.53 $\times10^7$ & 2.18 $\times10^7$ & 1.26 $\times10^7$ & 2.85 $\times10^7$ & 2.29 $\times10^{7}$ & $-$13.59 & 2.41 & 4.25 $\times10^7$ & $-$13.90 & 1.30 & $-$13.01 & $-$13.88 & $-$14.08 \\[0.3ex]
&  &  &  &   
CanIMF & 6.48 $\times10^7$ & 1.61 $\times10^7$ & 9.95 $\times10^6$ & 2.97 $\times10^7$ & 2.37 $\times10^{7}$ & $-$13.63 & 2.74 & 4.41 $\times10^7$ & $-$13.94 & 1.47 & $-$13.04 & $-$13.92 & $-$14.13 \\[0.3ex]
\hline
%%%%%%%%%%%%%%%%%%%%%%%%%%%%%%%%%%%%%%%%%%%%%%%%%%%%%%%%%%%% 6
\multirow{2}{*}{\textbf{6}} & \multirow{2}{*}{1.0 $\times10^9$} & \multirow{2}{*}{0.10}  &  \multirow{2}{*}{1.0 $\times10^{1}$} & 
 IGIMF & 5.17 $\times10^8$ & 2.94 $\times10^8$ & 7.93 $\times10^7$ & 1.76 $\times10^8$ & 1.32 $\times10^{8}$ & $-$15.49 & 3.93 & 3.01 $\times10^8$ & $-$16.03 & 1.72 & $-$14.81 & $-$15.82 & $-$16.06 \\[0.3ex]
&  &  &  &   
CanIMF & 6.34 $\times10^8$ & 1.44 $\times10^8$ & 9.58 $\times10^7$ & 2.80 $\times10^8$ & 2.09 $\times10^{8}$ & $-$15.99 & 3.04 & 4.76 $\times10^8$ & $-$16.53 & 1.33 & $-$15.31 & $-$16.33 & $-$16.57 \\[0.3ex]
\hline
%%%%%%%%%%%%%%%%%%%%%%%%%%%%%%%%%%%%%%%%%%%%%%%%%%%%%%%%%%%% 7
\multirow{2}{*}{\textbf{7}} & \multirow{2}{*}{1.0 $\times10^{10}$} & \multirow{2}{*}{0.01}  &  \multirow{2}{*}{1.0 $\times10^{3}$} & 
 IGIMF & 3.65 $\times10^9$ & 3.08 $\times10^9$ & 1.76 $\times10^8$ & 3.71 $\times10^8$ & 2.44 $\times10^{8}$ & $-$16.16 & 14.97 & 7.40 $\times10^8$ & $-$17.00 & 4.93 & $-$15.38 & $-$16.55 & $-$16.88 \\[0.3ex]
&  &  &  &   
CanIMF & 6.12 $\times10^9$ & 1.19 $\times10^9$ & 8.87 $\times10^8$ & 2.61 $\times10^9$ & 1.77 $\times10^{9}$ & $-$18.31 & 3.46 & 5.03 $\times10^9$ & $-$19.08 & 1.22 & $-$17.55 & $-$18.70 & $-$19.00 \\[0.3ex]
\hline
%%%%%%%%%%%%%%%%%%%%%%%%%%%%%%%%%%%%%%%%%%%%%%%%%%%%%%%%%%%% 8
\multirow{2}{*}{\textbf{8}} & \multirow{2}{*}{1.0 $\times10^{10}$} & \multirow{2}{*}{0.10}  &  \multirow{2}{*}{1.0 $\times10^{2}$} & 
 IGIMF & 3.97 $\times10^9$ & 2.71 $\times10^9$ & 3.60 $\times10^8$ & 8.28 $\times10^8$ & 5.45 $\times10^{8}$ & $-$17.03 & 7.29& 1.65 $\times10^9$ & $-$17.88 & 2.40 & $-$16.25 & $-$17.43 & $-$17.75 \\[0.3ex]
&  &  &  &   
CanIMF & 6.12 $\times10^9$ & 1.19 $\times10^9$ & 8.87 $\times10^8$ & 2.61 $\times10^9$ & 1.77 $\times10^{9}$ & $-$18.31 & 3.46 & 5.03 $\times10^9$ & $-$19.08 & 1.22 & $-$17.55 & $-$18.70 & $-$19.00 \\[0.3ex]
\hline
%%%%%%%%%%%%%%%%%%%%%%%%%%%%%%%%%%%%%%%%%%%%%%%%%%%%%%%%%%%% 9
\multirow{2}{*}{\textbf{9}} & \multirow{2}{*}{1.0 $\times10^{10}$} & \multirow{2}{*}{0.50}  &  \multirow{2}{*}{2.0 $\times10^{1}$} & 
 IGIMF & 4.40 $\times10^9$ & 2.25 $\times10^9$ & 5.93 $\times10^8$ & 1.44 $\times10^9$ & 9.46 $\times10^{8}$ & $-$17.63 & 4.65 & 2.87 $\times10^9$ & $-$18.47 & 1.53 & $-$16.85 & $-$18.03 & $-$18.35 \\[0.3ex]
&  &  &  &   
CanIMF & 6.12 $\times10^9$ & 1.19 $\times10^9$ & 8.87 $\times10^8$ & 2.61 $\times10^9$ & 1.77 $\times10^{9}$ & $-$18.31 & 3.46 & 5.03 $\times10^9$ & $-$19.08 & 1.22 & $-$17.55 & $-$18.70 & $-$19.00 \\[0.3ex]
\hline
%%%%%%%%%%%%%%%%%%%%%%%%%%%%%%%%%%%%%%%%%%%%%%%%%%%%%%%%%%%% 10
\multirow{2}{*}{\textbf{10}} & \multirow{2}{*}{1.0 $\times10^{10}$} & \multirow{2}{*}{1.00}  &  \multirow{2}{*}{1.0 $\times10^{1}$} & 
 IGIMF & 4.63 $\times10^9$ & 2.03 $\times10^9$ & 7.09 $\times10^8$ & 1.75 $\times10^9$ & 1.15 $\times10^{9}$ & $-$17.84 & 4.01 & 3.50 $\times10^9$ & $-$18.69 & 1.32 & $-$17.07 & $-$18.24 & $-$18.56 \\[0.3ex]
&  &  &  &   
CanIMF & 6.12 $\times10^9$ & 1.19 $\times10^9$ & 8.87 $\times10^8$ & 2.61 $\times10^9$ & 1.77 $\times10^{9}$ & $-$18.31 & 3.46 & 5.03 $\times10^9$ & $-$19.08 & 1.22 & $-$17.55 & $-$18.70 & $-$19.00 \\[0.3ex]
\hline
%%%%%%%%%%%%%%%%%%%%%%%%%%%%%%%%%%%%%%%%%%%%%%%%%%%%%%%%%%%% 11
\multirow{2}{*}{\textbf{11}} & \multirow{2}{*}{1.0 $\times10^{10}$} & \multirow{2}{*}{3.00}  &  \multirow{2}{*}{3.0 $\times10^{0}$} & 
 IGIMF & 5.01 $\times10^9$ & 1.67 $\times10^9$ & 8.72 $\times10^8$ & 2.34 $\times10^9$ & 1.55 $\times10^{9}$ & $-$18.16 & 3.24 & 4.65 $\times10^9$ & $-$19.00 & 1.08 & $-$17.39 & $-$18.56 & $-$18.88 \\[0.3ex]
&  &  &  &   
CanIMF & 6.13 $\times10^9$ & 1.18 $\times10^9$ & 8.66 $\times10^8$ & 2.72 $\times10^9$ & 1.85 $\times10^{9}$ & $-$18.36 & 3.31 & 5.20 $\times10^9$ & $-$19.12 & 1.18 & $-$17.61 & $-$18.74 & $-$19.04 \\[0.3ex]
\hline
%%%%%%%%%%%%%%%%%%%%%%%%%%%%%%%%%%%%%%%%%%%%%%%%%%%%%%%%%%%% 12
\multirow{2}{*}{\textbf{12}} & \multirow{2}{*}{1.0 $\times10^{10}$} & \multirow{2}{*}{6.00}  &  \multirow{2}{*}{1.7 $\times10^{0}$} & 
 IGIMF & 5.28 $\times10^9$ & 1.48 $\times10^9$ & 9.17 $\times10^8$ & 2.97 $\times10^9$ & 1.98 $\times10^{9}$ & $-$18.43 & 2.66 & 5.81 $\times10^9$ & $-$19.24 & 0.91 & $-$17.68 & $-$18.82 & $-$19.13 \\[0.3ex]
&  &  &  &   
CanIMF & 6.17 $\times10^9$ & 1.18 $\times10^9$ & 8.15 $\times10^8$ & 2.97 $\times10^9$ & 2.05 $\times10^{9}$ & $-$18.47 & 3.01 & 5.60 $\times10^9$ & $-$19.20 & 1.10 & $-$17.73 & $-$18.84 & $-$19.14 \\[0.3ex]
\hline
%%%%%%%%%%%%%%%%%%%%%%%%%%%%%%%%%%%%%%%%%%%%%%%%%%%%%%%%%%%% 13
\multirow{2}{*}{\textbf{13}} & \multirow{2}{*}{1.0 $\times10^{10}$} & \multirow{2}{*}{10.00}  &  \multirow{2}{*}{1.0 $\times10^{0}$} & 
 IGIMF & 5.51 $\times10^9$ & 1.36 $\times10^9$ & 8.81 $\times10^8$ & 3.97 $\times10^9$ & 2.73 $\times10^{9}$ & $-$18.78 & 2.02 & 7.56 $\times10^9$ & $-$19.53 & 0.73 & $-$18.07 & $-$19.14 & $-$19.44 \\[0.3ex]
&  &  &  &   
CanIMF & 6.24 $\times10^9$ & 1.18 $\times10^9$ & 7.35 $\times10^8$ & 3.59 $\times10^9$ & 2.54 $\times10^{9}$ & $-$18.70 & 2.46 & 6.57 $\times10^9$ & $-$19.37 & 0.95 & $-$18.01 & $-$19.06 & $-$19.34 \\[0.3ex]
\hline
%%%%%%%%%%%%%%%%%%%%%%%%%%%%%%%%%%%%%%%%%%%%%%%%%%%%%%%%%%%% 14
\multirow{2}{*}{\textbf{14}} & \multirow{2}{*}{1.0 $\times10^{10}$} & \multirow{2}{*}{13.00}  &  \multirow{2}{*}{8.0 $\times10^{-1}$} & 
 IGIMF & 5.73 $\times10^9$ & 1.29 $\times10^9$ & 8.03 $\times10^8$ & 6.02 $\times10^9$ & 4.24 $\times10^{9}$ & $-$19.26 & 1.35 & 1.06 $\times10^{10}$ & $-$19.89 & 0.54 & $-$18.65 & $-$19.58 & $-$19.85 \\[0.3ex]
&  &  &  &   
CanIMF & 6.33 $\times10^9$ & 1.18 $\times10^9$ & 6.47 $\times10^8$ & 5.05 $\times10^9$ & 3.65 $\times10^{9}$ & $-$19.10 & 1.73 & 8.57 $\times10^9$ & $-$19.66 & 0.74 & $-$18.50 & $-$19.41 & $-$19.66 \\[0.3ex]
\hline
\bottomrule
\end{tabular}
}% End of resizebox   %$$$$
\caption{\justifying Present-day properties of 14 simulated DGs, each evolved for 13 Gyr under two different gwIMF prescriptions: the IGIMF and the canIMF. 
Columns: (1) The total stellar mass formed during the lifetime of the galaxy; 
(2) Star formation timescale, star formation starting 13 Gyr ago in all cases; 
(3) Star-formation rate; 
(4) gwIMF model; 
(5) Present-day stellar-population mass (stellar + remnant);
(6) Total mass of black holes and neutron stars; 
(7) Total mass of white dwarfs; 
(8) Bolometric luminosity; 
(9) $V$-band luminosity; 
(10) $V$-band absolute magnitude; 
(11) $V$-band mass-to-light ratio; 
(12) $K$-band luminosity; 
(13) $K$-band absolute magnitude; 
(14) $K$-band mass-to-light ratio; 
(15) $B$-band absolute magnitude; 
(16) $R$-band absolute magnitude; 
(17) $I$-band absolute magnitude.}  
\label{tab2}
\end{table}
\end{landscape}

%%%%%%%%%%%%%%%%%%%%%%%%%%%%%%%%%%%%%%%%%%%%%%%%%%%%%

\clearpage
\small
\renewcommand{\arraystretch}{1.4}
\onecolumn
\begin{longtable}{c@{\hspace{0.5em}}c@{\hspace{0.9em}}c@{\hspace{0.9em}}c@{\hspace{0.5em}}c@{\hspace{0.4em}}|ccc|ccc}
\caption{\justifying Properties of the observed DGs. Column (1): galaxy name, ordered by increasing blue-band luminosity ($L_{\rm B}$). Columns (2)–(4): photometric data: (2) $V-$band magnitude; (3) $B-$band magnitude; (4) $(B-V)$ colour index. Column (5): reference for the photometric data. Columns (6)–(8): results derived using the canIMF: (6) $V-$band stellar-population mass-to-light ratio; (7) $B-$band stellar-population mass-to-light ratio; (8) total stellar-population mass (stars + remnants). Columns (9)–(11): results derived using the IGIMF theory for the same quantities.} \label{tab4} \\
\toprule
\multicolumn{5}{c}{} & \multicolumn{3}{c}{\textbf{CanIMF}} & \multicolumn{3}{c}{\textbf{IGIMF}}\\
\cmidrule(rl){6-8} \cmidrule(rl){9-11}
\bf{Name} & \bf{$M_{\rm V}$} & \bf{$M_{\rm B}$} & \bf{$B-V$} & \bf{Refs}\textsuperscript{\textcolor{blue}{$\star$}} & 
\bf{$M_{\rm pop}/L_{\rm V}$} & \bf{$M_{\rm pop}/L_{\rm B}$} & \bf{$M_{\rm pop}$} &  
\bf{$M_{\rm pop}/L_{\rm V}$} & \bf{$M_{\rm pop}/L_{\rm B}$} & \bf{$M_{\rm pop}$}   \\
{} & (mag) & (mag) & (mag) & {} & 
($M_{\odot}/L_{\odot}$) & ($M_{\odot}/L_{\odot}$) & ($M_{\odot}$) &  
($M_{\odot}/L_{\odot}$) & ($M_{\odot}/L_{\odot}$) & ($M_{\odot}$)   \\
(1) & (2) & (3) &  (4) & (5) & (6) & (7) & (8) & (9) & (10) & (11)  \\
\midrule
\endfirsthead

% ادامه هدر برای صفحات بعد
\toprule
\multicolumn{5}{c}{} & \multicolumn{3}{c}{\textbf{CanIMF}} & \multicolumn{3}{c}{\textbf{IGIMF}}\\
\cmidrule(rl){6-8} \cmidrule(rl){9-11}
\bf{Name} & \bf{$M_{\rm V}$} & \bf{$M_{\rm B}$} & \bf{$B-V$} & \bf{Refs}\textsuperscript{\textcolor{blue}{$\star$}} & 
\bf{$M_{\rm pop}/L_{\rm V}$} & \bf{$M_{\rm pop}/L_{\rm B}$} & \bf{$M_{\rm pop}$} &  
\bf{$M_{\rm pop}/L_{\rm V}$} & \bf{$M_{\rm pop}/L_{\rm B}$} & \bf{$M_{\rm pop}$}   \\
{} & (mag) & (mag) & (mag) & {} & 
($M_{\odot}/L_{\odot}$) & ($M_{\odot}/L_{\odot}$) & ($M_{\odot}$) &  
($M_{\odot}/L_{\odot}$) & ($M_{\odot}/L_{\odot}$) & ($M_{\odot}$)   \\
(1) & (2) & (3) &  (4) & (5) & (6) & (7) & (8) & (9) & (10) & (11)  \\
\midrule
\endhead

\midrule
\multicolumn{11}{r}{Table continued on the next page.} \\
\midrule
\endfoot

\bottomrule
\endlastfoot

%%%%%%%%%%%%%%%%%%%%%%%%%%%%%%%%%%%%%%%%%%%%%%%%% Ursa Minor
Ursa Minor & -8.90 & -7.60 & 1.30 & 1,2,3 & 
$12.19~^{+2.13}_{-1.81}$ & $22.18~^{+5.11}_{-4.15}$ &  $3.72~^{+0.65}_{-0.55}\times10^6$ &

$28.58~^{+18.85}_{-11.36}$ & $52.00~^{+36.31}_{-21.38}$ &  $8.71~^{+5.74}_{-3.46}\times10^6$  
   \\

%%%%%%%%%%%%%%%%%%%%%%%%%%%%%%%%%%%%%%%%%%%%%%%%% Draco
Draco & -8.80 & -7.80 & 1.00 & 3,4 & 
$4.90~^{+0.86}_{-0.73}$ & $6.76~^{+1.56}_{-1.27}$ &  $1.36~^{+0.24}_{-0.20}\times10^6$ &

$6.61~^{+4.36}_{-2.63}$ & $9.12~^{+6.37}_{-3.75}$ &  $1.84~^{+1.21}_{-0.73}\times10^6$  
   \\

%%%%%%%%%%%%%%%%%%%%%%%%%%%%%%%%%%%%%%%%%%%%%%%%% Carina
Carina & -9.30 & -8.60 & 0.70 & 1,3 & 
$1.97~^{+0.51}_{-0.40}$ & $2.06~^{+0.53}_{-0.42}$ &  $8.67~^{+2.24}_{-1.78}\times10^5$ &

$1.53~^{+0.63}_{-0.45}$ & $1.60~^{+0.66}_{-0.47}$ &  $6.73~^{+2.78}_{-1.97}\times10^5$ 
  \\

%%%%%%%%%%%%%%%%%%%%%%%%%%%%%%%%%%%%%%%%%%%%%%%%% Sextans
Sextans & -9.50 & -8.80 & 0.70 & 3 & 
$1.97~^{+0.51}_{-0.40}$ & $2.06~^{+0.53}_{-0.42}$ &  $1.04~^{+0.27}_{-0.21}\times10^6$ &

$1.53~^{+0.63}_{-0.45}$ & $1.60~^{+0.66}_{-0.47}$ &  $8.09~^{+3.34}_{-2.36}\times10^5$  
   \\

%%%%%%%%%%%%%%%%%%%%%%%%%%%%%%%%%%%%%%%%%%%%%%%%% Tucana
Tucana & -9.60 & -8.90 & 0.70 & 3,5 & 
$1.97~^{+0.51}_{-0.40}$ & $2.06~^{+0.53}_{-0.42}$ &  $1.14~^{+0.30}_{-0.24}\times10^6$ &

$1.53~^{+0.63}_{-0.45}$ & $1.60~^{+0.66}_{-0.47}$ &  $8.87~^{+3.66}_{-2.59}\times10^5$ 
  \\

%%%%%%%%%%%%%%%%%%%%%%%%%%%%%%%%%%%%%%%%%%%%%%%%% Leo II
Leo II & -9.60 & -9.00 & 0.60 & 1,3 & 
$1.45~^{+0.46}_{-0.35}$ & $1.39~^{+0.48}_{-0.36}$ &  $8.43~^{+2.68}_{-2.04}\times10^5$ &

$0.94~^{+0.30}_{-0.23}$ & $0.90~^{+0.31}_{-0.23}$ &  $5.45~^{+1.73}_{-1.31}\times10^5$  
   \\

%%%%%%%%%%%%%%%%%%%%%%%%%%%%%%%%%%%%%%%%%%%%%%%%% Phoenix
Phoenix & -10.10 & -9.50 & 0.60 & 6,7 & 
$1.45~^{+0.46}_{-0.35}$ & $1.39~^{+0.48}_{-0.36}$ &  $1.34~^{+0.43}_{-0.32}\times10^6$ &

$0.94~^{+0.30}_{-0.23}$ & $0.90~^{+0.31}_{-0.23}$ &  $8.63~^{+2.75}_{-2.08}\times10^5$  
   \\

%%%%%%%%%%%%%%%%%%%%%%%%%%%%%%%%%%%%%%%%%%%%%%%%% And III
And III & -10.30 & -9.70 & 0.60 & 3,8 & 
$1.45~^{+0.46}_{-0.35}$ & $1.39~^{+0.48}_{-0.36}$ &  $1.61~^{+0.51}_{-0.39}\times10^6$ &

$0.94~^{+0.30}_{-0.23}$ & $0.90~^{+0.31}_{-0.23}$ &  $1.04~^{+0.33}_{-0.25}\times10^6$  
   \\

%%%%%%%%%%%%%%%%%%%%%%%%%%%%%%%%%%%%%%%%%%%%%%%%% LGS3
LGS 3 & -10.35 & -9.90 & 0.45 & 3,9 & 
$0.92~^{+0.19}_{-0.15}$ & $0.77~^{+0.15}_{-0.13}$ &  $1.07~^{+0.22}_{-0.18}\times10^6$ &

$0.52~^{+0.11}_{-0.09}$ & $0.43~^{+0.10}_{-0.08}$ &  $6.04~^{+1.22}_{-1.02}\times10^5$  
  \\

%%%%%%%%%%%%%%%%%%%%%%%%%%%%%%%%%%%%%%%%%%%%%%%%% DDO210
DDO 210 & -10.00 & -9.90 & 0.10 & 3 & 
$0.32~^{+0.17}_{-0.11}$ & $0.19~^{+0.11}_{-0.07}$ &  $2.67~^{+1.46}_{-0.94}\times10^5$ &

$0.22~^{+0.11}_{-0.07}$ & $0.13~^{+0.06}_{-0.04}$ &  $1.86~^{+0.89}_{-0.60}\times10^5$  
   \\

%%%%%%%%%%%%%%%%%%%%%%%%%%%%%%%%%%%%%%%%%%%%%%%%% Antlia
Antlia & -10.80 & -10.20 & 0.60 & 3,10 & 
$1.45~^{+0.46}_{-0.35}$ & $1.39~^{+0.48}_{-0.36}$ &  $2.55~^{+0.81}_{-0.61}\times10^6$ &

$0.94~^{+0.30}_{-0.23}$ & $0.90~^{+0.31}_{-0.23}$ &  $1.64~^{+0.52}_{-0.40}\times10^6$  
   \\

%%%%%%%%%%%%%%%%%%%%%%%%%%%%%%%%%%%%%%%%%%%%%%%%% Sculptor
Sculptor & -11.10 & -10.40 & 0.70 & 1,3 & 
$1.97~^{+0.51}_{-0.40}$ & $2.06~^{+0.53}_{-0.42}$ &  $4.55~^{+1.18}_{-0.94}\times10^6$ &

$1.53~^{+0.63}_{-0.45}$ & $1.60~^{+0.66}_{-0.47}$ &  $3.53~^{+1.46}_{-1.03}\times10^6$  
  \\

%%%%%%%%%%%%%%%%%%%%%%%%%%%%%%%%%%%%%%%%%%%%%%%%% And II
And II & -11.10 & -10.50 & 0.60 & 3 & 
$1.45~^{+0.46}_{-0.35}$ & $1.39~^{+0.48}_{-0.36}$ &  $3.36~^{+1.07}_{-0.81}\times10^6$ &

$0.94~^{+0.30}_{-0.23}$ & $0.90~^{+0.31}_{-0.23}$ &  $2.17~^{+0.69}_{-0.52}\times10^6$  
   \\

%%%%%%%%%%%%%%%%%%%%%%%%%%%%%%%%%%%%%%%%%%%%%%%%% Leo I
Leo I & -11.90& -11.10 & 0.80 & 3 & 
$2.67~^{+0.54}_{-0.45}$ & $3.06~^{+0.71}_{-0.57}$ &  $1.29~^{+0.26}_{-0.22}\times10^7$ &

$2.49~^{+1.64}_{-0.99}$ & $2.86~^{+2.00}_{-1.17}$ &  $1.20~^{+0.79}_{-0.48}\times10^7$  
  \\

%%%%%%%%%%%%%%%%%%%%%%%%%%%%%%%%%%%%%%%%%%%%%%%%% GR 8
GR 8 & -11.60 & -11.20 & 0.40 & 3 & 
$0.79~^{+0.16}_{-0.13}$ & $0.63~^{+0.13}_{-0.11}$ &  $2.90~^{+0.59}_{-0.49}\times10^6$ &

$0.46~^{+0.11}_{-0.09}$ & $0.37~^{+0.08}_{-0.07}$ &  $1.69~^{+0.39}_{-0.32}\times10^6$  
  \\

%%%%%%%%%%%%%%%%%%%%%%%%%%%%%%%%%%%%%%%%%%%%%%%%% And I
And I & -11.80 & -11.20 & 0.60 & 3,8 & 
$1.45~^{+0.46}_{-0.35}$ & $1.39~^{+0.48}_{-0.36}$ &  $6.40~^{+2.04}_{-1.54}\times10^6$ &

$0.94~^{+0.30}_{-0.23}$ & $0.90~^{+0.31}_{-0.23}$ &  $4.13~^{+1.31}_{-1.00}\times10^6$  
   \\

%%%%%%%%%%%%%%%%%%%%%%%%%%%%%%%%%%%%%%%%%%%%%%%%% Leo A
Leo A & -11.40 & -11.30 & 0.10 & 3,11 & 
$0.32~^{+0.17}_{-0.11}$ & $0.19~^{+0.11}_{-0.07}$ &  $9.68~^{+5.31}_{-3.43}\times10^5$ &

$0.22~^{+0.11}_{-0.07}$ & $0.13~^{+0.06}_{-0.04}$ &  $6.76~^{+3.24}_{-2.19}\times10^5$  
   \\

%%%%%%%%%%%%%%%%%%%%%%%%%%%%%%%%%%%%%%%%%%%%%%%%% EGB 0427+63
EGB 0427+63 & -12.60 & -11.60 & 1.00 & 3 & 
$4.90~^{+0.99}_{-0.82}$ & $6.76~^{+1.56}_{-1.27}$ &  $4.51~^{+0.91}_{-0.76}\times10^7$ &

$6.61~^{+4.36}_{-2.63}$ & $9.12~^{+6.37}_{-3.75}$ &  $6.08~^{+4.01}_{-2.42}\times10^7$  
   \\
%%%%%%%%%%%%%%%%%%%%%%%%%%%%%%%%%%%%%%%%%%%%%%%%% SagDIG
SagDIG & -11.97 & -11.62 & 0.35 & 12 & 
$0.68~^{+0.16}_{-0.13}$ & $0.52~^{+0.12}_{-0.10}$ &  $3.50~^{+0.81}_{-0.65}\times10^6$ &

$0.41~^{+0.13}_{-0.10}$ & $0.31~^{+0.11}_{-0.08}$ &  $2.10~^{+0.67}_{-0.51}\times10^6$  
  \\

  %%%%%%%%%%%%%%%%%%%%%%%%%%%%%%%%%%%%%%%%%%%%%%%%% Pegasus
Pegasus & -12.90 & -12.30 & 0.60 & 3,13 & 
$1.45~^{+0.46}_{-0.35}$ & $1.39~^{+0.48}_{-0.36}$ &  $1.76~^{+0.56}_{-0.43}\times10^7$ &

$0.94~^{+0.30}_{-0.23}$ & $0.90~^{+0.31}_{-0.23}$ &  $1.14~^{+0.36}_{-0.27}\times10^7$  
  \\
%%%%%%%%%%%%%%%%%%%%%%%%%%%%%%%%%%%%%%%%%%%%%%%%% UKS2323-32
UKS 2323-32 & -13.14 & -12.58 & 0.56 & 14 & 
$1.29~^{+0.41}_{-0.31}$ & $1.18~^{+0.41}_{-0.31}$ &  $1.95~^{+0.62}_{-0.47}\times10^7$ &

$0.77~^{+0.25}_{-0.19}$ & $0.71~^{+0.25}_{-0.18}$ &  $1.17~^{+0.37}_{-0.28}\times10^7$  
  \\

%%%%%%%%%%%%%%%%%%%%%%%%%%%%%%%%%%%%%%%%%%%%%%%%% Fornax
Fornax & -13.20 & -12.60 & 0.60 & 1,2,3 & 
$1.45~^{+0.46}_{-0.35}$ & $1.39~^{+0.48}_{-0.36}$ &  $2.32~^{+0.74}_{-0.56}\times10^7$ &

$0.94~^{+0.30}_{-0.23}$ & $0.90~^{+0.31}_{-0.23}$ &  $1.50~^{+0.48}_{-0.36}\times10^7$  
   \\

%%%%%%%%%%%%%%%%%%%%%%%%%%%%%%%%%%%%%%%%%%%%%%%%% Sagittarius
Sagittarius & -13.30 & -12.80 & 0.50 & 3,15 & 
$1.07~^{+0.34}_{-0.26}$ & $0.93~^{+0.19}_{-0.16}$ &  $1.88~^{+0.60}_{-0.45}\times10^7$ &

$0.59~^{+0.19}_{-0.14}$ & $0.51~^{+0.12}_{-0.10}$ &  $1.03~^{+0.33}_{-0.25}\times10^7$  
  \\

%%%%%%%%%%%%%%%%%%%%%%%%%%%%%%%%%%%%%%%%%%%%%%%%% Sextans B
Sextans B & -14.20 & -13.80 & 0.40 & 3,7,10 & 
$0.79~^{+0.16}_{-0.13}$ & $0.63~^{+0.13}_{-0.11}$ &  $3.18~^{+0.64}_{-0.53}\times10^7$ &

$0.46~^{+0.11}_{-0.09}$ & $0.37~^{+0.08}_{-0.07}$ &  $1.85~^{+0.43}_{-0.35}\times10^7$ 
   \\

%%%%%%%%%%%%%%%%%%%%%%%%%%%%%%%%%%%%%%%%%%%%%%%%% WLM
WLM & -14.50 & -13.90 & 0.60 & 3,7 & 
$1.45~^{+0.46}_{-0.35}$ & $1.39~^{+0.48}_{-0.36}$ &  $7.69~^{+2.45}_{-1.86}\times10^7$ &

$0.94~^{+0.30}_{-0.23}$ & $0.90~^{+0.31}_{-0.23}$ &  $4.97~^{+1.58}_{-1.20}\times10^7$  
  \\

%%%%%%%%%%%%%%%%%%%%%%%%%%%%%%%%%%%%%%%%%%%%%%%%% D631-7
D631-7 & -14.50 & -14.09 & 0.41 & 16,17 & 
$0.82~^{+0.16}_{-0.14}$ & $0.65~^{+0.13}_{-0.11}$ &  $4.32~^{+0.87}_{-0.73}\times10^7$ &

$0.47~^{+0.11}_{-0.09}$ & $0.38~^{+0.09}_{-0.07}$ &  $2.50~^{+0.58}_{-0.47}\times10^7$  
   \\

%%%%%%%%%%%%%%%%%%%%%%%%%%%%%%%%%%%%%%%%%%%%%%%%% D572-5
D572-5 & -14.56 & -14.12 & 0.44 & 16,17 & 
$0.89~^{+0.18}_{-0.15}$ & $0.74~^{+0.15}_{-0.12}$ &  $5.00~^{+1.01}_{-0.84}\times10^7$ &

$0.51~^{+0.12}_{-0.10}$ & $0.42~^{+0.10}_{-0.08}$ &  $2.85~^{+0.66}_{-0.53}\times10^7$  
   \\

%%%%%%%%%%%%%%%%%%%%%%%%%%%%%%%%%%%%%%%%%%%%%%%%% DDO 154
DDO 154 & -14.45 & -14.13 & 0.32 & 18,19,20 & 
$0.62~^{+0.14}_{-0.12}$ & $0.46~^{+0.11}_{-0.09}$ &  $3.14~^{+0.72}_{-0.59}\times10^7$ &

$0.38~^{+0.12}_{-0.09}$ & $0.28~^{+0.10}_{-0.07}$ &  $1.92~^{+0.61}_{-0.46}\times10^7$  
   \\

%%%%%%%%%%%%%%%%%%%%%%%%%%%%%%%%%%%%%%%%%%%%%%%%% D568-2
D568-2 & -14.60 & -14.15 & 0.45 & 18 & 
$0.92~^{+0.19}_{-0.15}$ & $0.77~^{+0.15}_{-0.13}$ &  $5.35~^{+1.08}_{-0.90}\times10^7$ &

$0.52~^{+0.12}_{-0.10}$ & $0.43~^{+0.10}_{-0.08}$ &  $3.03~^{+0.70}_{-0.57}\times10^7$  
  \\

%%%%%%%%%%%%%%%%%%%%%%%%%%%%%%%%%%%%%%%%%%%%%%%%% IC 1613
IC 1613 & -14.70 & -14.20 & 0.50 & 3 & 
$1.07~^{+0.34}_{-0.26}$ & $0.93~^{+0.19}_{-0.16}$ &  $6.82~^{+2.17}_{-1.65}\times10^7$ &

$0.59~^{+0.19}_{-0.14}$ & $0.51~^{+0.12}_{-0.10}$ &  $3.75~^{+1.19}_{-0.91}\times10^7$  
   \\

%%%%%%%%%%%%%%%%%%%%%%%%%%%%%%%%%%%%%%%%%%%%%%%%% Sextans A
Sextans A & -14.60 & -14.20 & 0.40 & 3 & 
$0.79~^{+0.16}_{-0.13}$ & $0.63~^{+0.13}_{-0.11}$ &  $4.59~^{+0.93}_{-0.77}\times10^7$ &

$0.46~^{+0.11}_{-0.09}$ & $0.37~^{+0.08}_{-0.07}$ &  $2.68~^{+0.62}_{-0.50}\times10^7$  
   \\

%%%%%%%%%%%%%%%%%%%%%%%%%%%%%%%%%%%%%%%%%%%%%%%%% IC 5152
IC 5152 & -14.80 & -14.50 & 0.30 & 3,20 & 
$0.58~^{+0.13}_{-0.11}$ & $0.42~^{+0.10}_{-0.08}$ &  $4.07~^{+0.94}_{-0.76}\times10^7$ &

$0.36~^{+0.12}_{-0.09}$ & $0.26~^{+0.09}_{-0.07}$ &  $2.52~^{+0.80}_{-0.61}\times10^7$  
  \\
%%%%%%%%%%%%%%%%%%%%%%%%%%%%%%%%%%%%%%%%%%%%%%%%% F415-3
F415-3\textsuperscript{\textcolor{blue}{$+$}} & -15.20 & -14.58 & 0.62 & 21 & 
$1.54~^{+0.40}_{-0.32}$ & $1.50~^{+0.39}_{-0.31}$ &  $1.56~^{+0.40}_{-0.32}\times10^8$ &

$1.03~^{+0.33}_{-0.25}$ & $1.01~^{+0.35}_{-0.26}$ &  $1.04~^{+0.33}_{-0.25}\times10^8$ 
   \\

%%%%%%%%%%%%%%%%%%%%%%%%%%%%%%%%%%%%%%%%%%%%%%%%% NGC 6822
NGC 6822 & -15.20 & -14.70 & 0.50 & 3,20,22 & 
$1.07~^{+0.34}_{-0.26}$ & $ 0.93~^{+0.19}_{-0.16}$ &  $1.08~^{+0.34}_{-0.26}\times10^8$ &

$0.59~^{+0.19}_{-0.14}$ & $0.51~^{+0.12}_{-0.10}$ &  $5.94~^{+1.89}_{-1.43}\times10^7$  
   \\

%%%%%%%%%%%%%%%%%%%%%%%%%%%%%%%%%%%%%%%%%%%%%%%%% NGC 185
NGC 185 & -15.50 & -14.70 & 0.80 & 3 & 
$2.67~^{+0.54}_{-0.45}$ & $3.06~^{+0.71}_{-0.57}$ &  $3.55~^{+0.72}_{-0.60}\times10^8$ &

$2.49~^{+1.64}_{-0.99}$ & $2.86~^{+2.00}_{-1.17}$ &  $3.31~^{+2.18}_{-1.32}\times10^8$  
   \\

%%%%%%%%%%%%%%%%%%%%%%%%%%%%%%%%%%%%%%%%%%%%%%%%% NGC 147
NGC 147 & -15.50 & -14.80 & 0.70 & 3 & 
$1.97~^{+0.51}_{-0.40}$ & $2.06~^{+0.53}_{-0.42}$ &  $2.62~^{+0.68}_{-0.54}\times10^8$ &

$1.53~^{+0.63}_{-0.45}$ & $1.60~^{+0.66}_{-0.47}$ &  $2.03~^{+0.84}_{-0.59}\times10^8$  
   \\

%%%%%%%%%%%%%%%%%%%%%%%%%%%%%%%%%%%%%%%%%%%%%%%%% F611-1
F611-1\textsuperscript{\textcolor{blue}{$+$}} & -15.40 & -14.83 & 0.57 & 21 & 
$1.33^{+0.42}_{-0.32}$ & $1.23~^{+0.43}_{-0.32}$ &  $1.61~^{+0.51}_{-0.39}\times10^8$ &

$0.81~^{+0.26}_{-0.20}$ & $0.75~^{+0.26}_{-0.19}$ &  $9.83~^{+3.13}_{-2.37}\times10^7$  
   \\

%%%%%%%%%%%%%%%%%%%%%%%%%%%%%%%%%%%%%%%%%%%%%%%%% IC 10
IC 10 & -15.70 & -15.20 & 0.50 & 3 & 
$1.07~^{+0.34}_{-0.26}$ & $0.93~^{+0.19}_{-0.16}$ &  $1.71~^{+0.55}_{-0.41}\times10^8$ &

$0.59~^{+0.19}_{-0.14}$ & $0.51~^{+0.12}_{-0.10}$ &  $9.42~^{+3.00}_{-2.27}\times10^7$  
   \\

%%%%%%%%%%%%%%%%%%%%%%%%%%%%%%%%%%%%%%%%%%%%%%%%% NGC 3109
NGC 3109 & -15.70 & -15.20 & 0.50 & 3 & 
$1.07~^{+0.34}_{-0.26}$ & $0.93~^{+0.19}_{-0.16}$ &  $1.71~^{+0.55}_{-0.41}\times10^8$ &

$0.59~^{+0.19}_{-0.14}$ & $0.51~^{+0.12}_{-0.10}$ &  $9.42~^{+3.00}_{-2.27}\times10^7$   
   \\

%%%%%%%%%%%%%%%%%%%%%%%%%%%%%%%%%%%%%%%%%%%%%%%%% DDO 168
DDO 168 & -15.70 & -15.38 & 0.32 & 18 & 
$0.62~^{+0.14}_{-0.12}$ & $0.46~^{+0.11}_{-0.09}$ &  $9.92~^{+2.28}_{-1.86}\times10^7$ &

$0.38~^{+0.12}_{-0.09}$ & $0.28~^{+0.10}_{-0.07}$ &  $6.07~^{+1.93}_{-1.47}\times10^7$  
   \\

%%%%%%%%%%%%%%%%%%%%%%%%%%%%%%%%%%%%%%%%%%%%%%%%% F565-V2
F565-V2\textsuperscript{\textcolor{blue}{$+$}} & -16.20 & -15.76 & 0.44 & 21 & 
$0.89~^{+0.18}_{-0.15}$ & $0.74~^{+0.15}_{-0.12}$ &  $2.26~^{+0.46}_{-0.38}\times10^8$ &

$0.51~^{+0.12}_{-0.10}$ & $0.42~^{+0.10}_{-0.08}$ &  $1.29~^{+0.30}_{-0.24}\times10^8$  
   \\

%%%%%%%%%%%%%%%%%%%%%%%%%%%%%%%%%%%%%%%%%%%%%%%%% M32
M32 & -16.70 & -15.80 & 0.90 & 3 & 
$3.61~^{+0.73}_{-0.61}$ & $4.55~^{+1.05}_{-0.85}$ &  $1.45~^{+0.29}_{-0.24}\times10^9$ &

$4.06~^{+2.67}_{-1.61}$ & $5.11~^{+3.56}_{-2.10}$ &  $1.63~^{+1.07}_{-0.65}\times10^9$  
   \\

%%%%%%%%%%%%%%%%%%%%%%%%%%%%%%%%%%%%%%%%%%%%%%%%% D500-2
D500-2 & -16.38 & -15.86 & 0.52 & 16 & 
$1.14~^{+0.36}_{-0.27}$ & $1.01~^{+0.35}_{-0.26}$ &  $3.41~^{+1.08}_{-0.82}\times10^8$ &

$0.63~^{+0.20}_{-0.15}$ & $0.56~^{+0.20}_{-0.15}$ &  $1.90~^{+0.60}_{-0.46}\times10^8$  
   \\

%%%%%%%%%%%%%%%%%%%%%%%%%%%%%%%%%%%%%%%%%%%%%%%%% NGC 205
NGC 205 & -16.60 & -16.00 & 0.60 & 3,20 & 
$1.45~^{+0.46}_{-0.35}$ & $1.39~^{+0.48}_{-0.36}$ &  $5.32~^{+1.69}_{-1.28}\times10^8$ &

$0.94~^{+0.30}_{-0.23}$ & $0.90~^{+0.31}_{-0.23}$ &  $3.44~^{+1.09}_{-0.83}\times10^8$  
   \\

%%%%%%%%%%%%%%%%%%%%%%%%%%%%%%%%%%%%%%%%%%%%%%%%% NGC 2366
NGC 2366 & -16.82 & -16.28 & 0.54 & 20 & 
$1.21~^{+0.39}_{-0.29}$ & $1.09~^{+0.38}_{-0.28}$ &  $5.43~^{+1.73}_{-1.31}\times10^8$ &

$0.70~^{+0.22}_{-0.17}$ & $0.63~^{+0.22}_{-0.16}$ &  $3.14~^{+1.00}_{-0.76}\times10^8$  
   \\

%%%%%%%%%%%%%%%%%%%%%%%%%%%%%%%%%%%%%%%%%%%%%%%%% D723-5
D723-5 & -16.90 & -16.35& 0.55 & 18 & 
$1.25~^{+0.40}_{-0.30}$ & $1.14~^{+0.40}_{-0.29}$ &  $6.03~^{+1.92}_{-1.45}\times10^8$ &

$0.73~^{+0.23}_{-0.18}$ & $0.67~^{+0.23}_{-0.17}$ &  $3.55~^{+1.13}_{-0.86}\times10^8$  
   \\

%%%%%%%%%%%%%%%%%%%%%%%%%%%%%%%%%%%%%%%%%%%%%%%%% F563-V1
F563-V1\textsuperscript{\textcolor{blue}{$+$}} & -17.20 & -16.97 & 0.23 & 21 & 
$0.47~^{+0.11}_{-0.09}$ & $0.32~^{+0.19}_{-0.12}$ &  $3.00~^{+0.69}_{-0.56}\times10^8$ &

$0.30~^{+0.14}_{-0.09}$ & $0.21~^{+0.11}_{-0.07}$ &  $1.94~^{+0.86}_{-0.60}\times10^8$  
   \\

%%%%%%%%%%%%%%%%%%%%%%%%%%%%%%%%%%%%%%%%%%%%%%%%% NGC 2976
NGC 2976 & -17.80 & -17.25 & 0.55 & 20,23 & 
$1.25~^{+0.40}_{-0.30}$ & $1.14~^{+0.40}_{-0.29}$ &  $1.38~^{+0.44}_{-0.33}\times10^9$ &

$0.73~^{+0.23}_{-0.18}$ & $0.67~^{+0.23}_{-0.17}$ &  $8.13~^{+2.59}_{-1.96}\times10^8$  
   \\

%%%%%%%%%%%%%%%%%%%%%%%%%%%%%%%%%%%%%%%%%%%%%%%%% IC 2574
IC 2574 & -17.70 & -17.28 & 0.42& 20,21 & 
$0.84~^{+0.17}_{-0.14}$ & $0.68~^{+0.14}_{-0.11}$ &  $8.48~^{+1.72}_{-1.43}\times10^8$ &

$0.48~^{+0.11}_{-0.09}$ & $0.39~^{+0.09}_{-0.07}$ &  $4.89~^{+1.13}_{-0.92}\times10^8$  
   \\

%%%%%%%%%%%%%%%%%%%%%%%%%%%%%%%%%%%%%%%%%%%%%%%%% F563-1
F563-1\textsuperscript{\textcolor{blue}{$+$}} & -17.80 & -17.40 & 0.40 & 21 & 
$0.79~^{+0.16}_{-0.13}$ & $0.63~^{+0.13}_{-0.11}$ &  $8.75~^{+1.77}_{-1.47}\times10^8$ &

$0.46~^{+0.11}_{-0.09}$ & $0.37~^{+0.08}_{-0.07}$ &  $5.11~^{+1.18}_{-0.96}\times10^8$  
   \\

%%%%%%%%%%%%%%%%%%%%%%%%%%%%%%%%%%%%%%%%%%%%%%%%% F561-1
F561-1\textsuperscript{\textcolor{blue}{$+$}} & -18.30 & -17.61 & 0.69 & 18,21 & 
$1.91~^{+0.49}_{-0.39}$ & $1.98~^{+0.51}_{-0.41}$ &  $3.35~^{+0.87}_{-0.69}\times10^9$ &

$1.45~^{+0.60}_{-0.42}$ & $1.51~^{+0.62}_{-0.44}$ &  $2.55~^{+1.05}_{-0.75}\times10^9$  
   \\

%%%%%%%%%%%%%%%%%%%%%%%%%%%%%%%%%%%%%%%%%%%%%%%%% F574-2
F574-2\textsuperscript{\textcolor{blue}{$+$}} & -18.30 & -17.72 & 0.58 & 21 & 
$1.37~^{+0.43}_{-0.33}$ & $1.28~^{+0.45}_{-0.33}$ &  $2.40~^{+0.76}_{-0.58}\times10^9$ &

$0.85~^{+0.27}_{-0.21}$ & $0.80~^{+0.28}_{-0.21}$ &  $1.49~^{+0.47}_{-0.36}\times10^9$  
   \\

%%%%%%%%%%%%%%%%%%%%%%%%%%%%%%%%%%%%%%%%%%%%%%%%% F568-V1
F568-V1\textsuperscript{\textcolor{blue}{$+$}} & -18.60 & -18.13 & 0.47 & 21,24 & 
$0.98~^{+0.20}_{-0.16}$ & $0.83~^{+0.17}_{-0.14}$ &  $2.26~^{+0.46}_{-0.38}\times10^9$ &

$0.55~^{+0.13}_{-0.10}$ & $0.46~^{+0.11}_{-0.09}$ &  $1.27~^{+0.29}_{-0.24}\times10^9$  
   \\

%%%%%%%%%%%%%%%%%%%%%%%%%%%%%%%%%%%%%%%%%%%%%%%%% F577-V1
F577-V1\textsuperscript{\textcolor{blue}{$+$}} & -18.70 & -18.20 & 0.50 & 18,21 & 
$1.07~^{+0.34}_{-0.26}$ & $0.93~^{+0.19}_{-0.16}$ &  $2.72~^{+0.86}_{-0.66}\times10^9$ &

$0.59~^{+0.19}_{-0.14}$ & $0.51~^{+0.12}_{-0.10}$ &  $1.49~^{+0.48}_{-0.36}\times10^9$  
  \\

%%%%%%%%%%%%%%%%%%%%%%%%%%%%%%%%%%%%%%%%%%%%%%%%% UGC 5005
UGC 5005 & -18.70 & -18.35 & 0.35 & 21 & 
$0.68~^{+0.16}_{-0.13}$ & $0.52~^{+0.12}_{-0.10}$ &  $1.72~^{+0.40}_{-0.32}\times10^9$ &

$0.41~^{+0.13}_{-0.10}$ & $0.31~^{+0.11}_{-0.08}$ &  $1.04~^{+0.33}_{-0.25}\times10^9$  
  \\

%%%%%%%%%%%%%%%%%%%%%%%%%%%%%%%%%%%%%%%%%%%%%%%%% F568-1
F568-1\textsuperscript{\textcolor{blue}{$+$}} & -18.90 & -18.38 & 0.52 & 21,24 & 
$1.14~^{+0.36}_{-0.27}$ & $1.01~^{+0.35}_{-0.26}$ &  $3.47~^{+1.10}_{-0.84}\times10^9$ &

$0.63~^{+0.20}_{-0.15}$ & $0.56~^{+0.20}_{-0.15}$ &  $1.93~^{+0.62}_{-0.47}\times10^9$  
  \\

%%%%%%%%%%%%%%%%%%%%%%%%%%%%%%%%%%%%%%%%%%%%%%%%% F574-1
F574-1\textsuperscript{\textcolor{blue}{$+$}} & -19.10 & -18.59 & 0.51 & 21 & 
$1.10~^{+0.35}_{-0.27}$ & $0.97~^{+0.34}_{-0.25}$ &  $4.05~^{+1.29}_{-0.98}\times10^9$ &

$0.60~^{+0.19}_{-0.15}$ & $0.53~^{+0.19}_{-0.14}$ &  $2.21~^{+0.70}_{-0.53}\times10^9$  
  \\

%%%%%%%%%%%%%%%%%%%%%%%%%%%%%%%%%%%%%%%%%%%%%%%%% UGC 128
UGC 128 & -19.30 & -18.67 & 0.63 & 24 & 
$1.59~^{+0.41}_{-0.33}$ & $1.56~^{+0.40}_{-0.32}$ &  $7.01~^{+1.81}_{-1.44}\times10^9$ &

$1.09~^{+0.45}_{-0.32}$ & $1.07~^{+0.37}_{-0.28}$ &  $4.78~^{+1.97}_{-1.40}\times10^9$ 

\end{longtable}
\normalsize

\noindent ${\textcolor{blue}{+}}$:
 These galaxies are classified as low-surface-brightness (LSB) systems. Their inclusion in the present sample is justified by their B-band magnitudes, which place them near the characteristic luminosity range of DGs, and the absence of a well-defined boundary separating DGs from their regular counterparts.
 
\noindent $^{\textcolor{blue}{\star}}$References:
1~\cite{irwin1995structural};
2~\cite{caldwell1992dwarf};
   3~\cite{mateo1998dwarf};
   4~\cite{martin2008comprehensive};
   5~\cite{saviane1996ccd};
   6~\cite{martinez1999stellar};
   7~\cite{karachentsev2013updated};
   8~\cite{mcconnachie2006structural};
   9~\cite{lee1995vi};
   10~\cite{sharina2008photometric};
   11~\cite{tolstoy1998wide};
   12~\cite{lee2000stellar};
   13~\cite{aparicio1997star};
   14~\cite{lee1999stellar};
   15~\cite{majewski2003two};
   16~\cite{trachternach2009baryonic};
   17~\cite{mcgaugh2014color};
   18~\cite{schombert2011stellar};
   19~\cite{dale2007ultraviolet};
   20~\cite{devaucouleurs1991catalogue};
   21~\cite{mcgaugh1993structural};
   22~\cite{mcconnachie2012observed};
   23~\cite{munoz2009radial};
   24~\cite{de1995surface}.
\twocolumn

%%%%%%%%%%%%%%%%%%%%%%%%%%%%%%%%%%%%%%%%%%%%%%%%%%%%%

\end{document}